\documentclass{aa}  

\usepackage{graphicx}
\usepackage{txfonts}
\usepackage{multirow}
\usepackage{xcolor}
\usepackage{ulem}
\usepackage{comment}
\usepackage{natbib}
\usepackage{amssymb}
\usepackage{scrextend}
\usepackage{hyperref}
\hypersetup{
    colorlinks=true,
    linkcolor=blue,
    filecolor=magenta,      
    urlcolor=blue,
    citecolor=blue,   
    } 
\usepackage{caption}
\usepackage{subfigure}
\usepackage{soul}
\usepackage{url}
\usepackage{lipsum}
\usepackage{subcaption}  % necessary for continued figures 
\usepackage{lscape} % to rotate a single page table, example in appendix. For landscape tables, see the longtable examples.
\usepackage{placeins}  % useful with \FloatBarrier, to keep onecolumn floats from drifting to the next section
\usepackage{amsmath}
\usepackage{longtable}
\usepackage{array}

\begin{document}

   \title{Multiband deep radio survey of stellar objects in the Sco OB1 field}

\titlerunning{Stellar objects in Sco OB1 field}
\authorrunning{Benaglia et al.}

\author{P. Benaglia\inst{1},
        A. Saha\inst{2},
        A. Tej\inst{3},
        N. L. Maza\inst{4},
        J. M. Paredes\inst{5},
        M. De Becker\inst{6},
 \and B. Marcote\inst{7,8}%\fnmsep\thanks{If needed}
}

\institute{Instituto Argentino de Radioastronomía (CONICET--CICPBA--UNLP), C.C No 5. 1894 Villa Elisa, Argentina\\
 \email{paula@iar-conicet.gov.ar}
     \and Kavli Institute for Astronomy and Astrophysics, Peking University, Beijing 100871, People's Republic of China
     \and  Indian Institute of Space Science and Technology, Thiruvananthapuram 695 547, Kerala, India 
     \and  Observatorio Astronómico Félix Aguilar (OAFA), FCEFyN -- Universidad Nacional de San Juan, Benavidez, 8175 (O), San Juan, Argentina 
     \and Departament de Física Quàntica i Astrofísica, Institut de Ciències del Cosmos (ICCUB), Universitat de Barcelona, IEEC-UB, Martí i Franquès 1, 08028 Barcelona, Spain
     \and Space Sciences, Technologies and Astrophysics Research (STAR) Institute, University of Liège, Quartier Agora, 19c, Allée du 6 Août, B5c, 4000 Sart Tilman, Belgium 
     \and Joint Institute for VLBI ERIC, Oude Hoogeveensedijk 4, 7991 PD, Dwingeloo, The Netherlands
    \and
    ASTRON, Netherlands Institute for Radio Astronomy, Oude Hoogeveensedijk 4, 7991 PD, Dwingeloo, The Netherlands
 }

\date{Received / Accepted}

% \abstract{}{}{}{}{}
% 5 {} token are mandatory
 
  \abstract
   {Large radio surveys are an ideal tool for studying stellar populations at different stages of evolution. When conducted across multiple frequency bands, they enable the study of radiation mechanisms in the radio sources. They are particularly rare at low frequencies, where non-thermal emission is expected to be detectable and related processes can be studied.
}
   {Our goals are to produce a catalogue of radio sources towards the Sco OB1 association in the low-frequency bands and conduct a detailed investigation of specific types of sources, with special focus on stellar objects that could potentially be high-energy sources.
} 
   {We used the Giant Metrewave Radio Telescope at the 323-MHz and 608-MHz bands. The images obtained were supplemented with publicly available images from the Australian Square Kilometre Array Pathfinder from 887.5~MHz to 1655~MHz. We searched for radio emission at the coordinates of certain groups of stellar objects, evaluating the possibility of physical associations.
}
   {We compiled a catalogue of sources that exhibited a S/N of 5$\sigma$ or above at 323 MHz and 608 MHz, with 274 and 97 sources, respectively; 62 sources were detected in both bands. The majority shows no counterparts in the SIMBAD database. We identified three radio sources potentially associated with young stellar object candidates (YSOs), pulsars and Wolf-Rayet stars with indications of non-thermal emission. Some 323-MHz sources showed inter-day variability. We provide detection limits for 54 early-type stars in the field.
}
   {Our study reveals that most stellar sources remain undetected below the mJy level. This could be due to the dominance of thermal emitters, which are expected to be much fainter at sub-gigahertz bands. Nevertheless, the discovery of three YSO {candidates}, two of which exhibit non-thermal radio emission, underscores the significance of large-field studies in MHz bands and warrants further research to characterise the nature of their radio emission.}


   \maketitle
   \nolinenumbers

%%%%%%%%%%%%%%%%%%%%%%%%%%%%%%%%%%%%%%%%%%%%%%%%%%%%%%%%%%%%%%
\section{Introduction}

Large area radio surveys to probe stellar populations at various evolutionary stages are few in the literature. One of the first studies was conducted by \citet{setia2003b} who surveyed a 4-square-degree stellar-rich region of the Cygnus OB2 association with the Westerbork Synthesis Radio Telescope at two frequencies: 1400~MHz and 325~MHz. With 5$\sigma$ flux density limits of 2~mJy and $10 - 15$~mJy, respectively, 
210 discrete sources were detected. Of these, 98 were detected at both frequencies. 
A similar survey was conducted by \citet{umana2015} over a 4 square degree area centred at $l = 344.25^\circ$, $b = 0.66^\circ$, with the Australia Telescope Compact Array (ATCA) at the band (1.4--3.1)~GHz, achieving an angular resolution of approximately 10$''$ and a root mean square (rms) noise level of 30~$\mu$Jy. In this study, 614 point-like sources were detected, of which only 34 were found to have a stellar classification. This prompted them to hypothesise that a significant fraction of the detected 614 sources possibly represented a reddened stellar Galactic population. In a later study, \citet{umana2021} reported results obtained with the Australian Square Kilometre Array Pathfinder (ASKAP) at 912 MHz, aiming at the same pointing centre. The median rms was measured to be 0.541~mJy~beam$^{-1}$, and a number of the detected sources were identified as supernova remnants, planetary nebulae, and HII regions. Very recently, \citet{driessen2024} compiled a catalogue of 839 radio stars, from cool dwarfs to Wolf-Rayet (WR) stars, that includes detections from ASKAP data. They found 24 objects in the category of WR systems and luminous radio stars.
 
Towards the efforts of building a radio database of stellar objects with such surveys, \citet{benaglia2020catalog} observed a 20 square degree region at the centre of the Cygnus core, which included Cyg OB2, at 325~MHz and 610 MHz using the legacy Giant Metrewave Radio Telescope \citep[GMRT; see also][]{ishwara2019}. They detected approximately 3000 and 1000 sources,  above a 7-rms level of 0.5~mJy~beam$^{-1}$ and 0.2~mJy~beam$^{-1}$, respectively, at 325~MHz and 610~MHz. The results of this radio survey that includes protoplanetary disk-like sources, young stellar objects (YSOs) and massive early-type stars in the Cygnus core are presented in \citet{isequilla2019,isequilla2020} and \citet{benaglia2020}. 

These comprehensive stellar source catalogues enable us to decipher radiation mechanism and the nature of the radio sources. Thermal Bremsstrahlung (free-free) radiation is primarily expected from { HII regions \citep[in particular, the more compact ones are point-like at arcsec resolution, e.g.][]{churchwell2002}}, single stellar winds of early hot stars \citep{PF1975,WB1975}, shells of planetary nebulae \citep{Hajduk2018}, novae \citep{Hjellming1979}, symbiotic stars \citep{Seaquist1984}, and jets from pre-main sequence stars \citep{Anglada2018}. Synchrotron radiation produced by relativistic electrons in the presence of a magnetic field is also observed in colliding winds of massive binaries, jets from massive YSO sources and any other binaries that undergo accretion and/or ejection processes \citep[e.g.][]{pacwbcatalog,Carrasco2010,ainsworth2014,Cheriyan2026}. A crucial parameter to identify the likely radiation mechanism is the spectral index $\alpha$ determined from flux densities ($S$) measured in at least two frequency bands ($S_\nu \propto \nu^\alpha$). Theoretical and observational studies have demonstrated the significance of radio band information in anchoring SED models across the electromagnetic spectrum. This assertion is notably exemplified in several studies on YSOs, massive early-type stellar systems featuring colliding wind regions, and microquasars \citep[see][]{araudo2007,delpalacio2021,boschramon2016}.

The importance of low-frequency radio observation has been highlighted in \citet{isequilla2019,isequilla2020}, \citet{benaglia2020} and \citet{marcote2015}, among others. Absorption effects (e.g. synchrotron self-absorption, free-free absorption) at low frequencies have been shown to have a significant impact on the spectrum below a certain turnover frequency \citep[e.g.][]{benaglia2019WR11,saha2023, blanco2024, saha2026}. The identification of this latter frequency, which is typically around 1~GHz or below, provides information on the physical conditions of the plasma. {Depending on the emitting source, properties such as emission measure, electron density, temperature, optical depth, spatial geometry, wind ionisation and mass-loss rate can be estimated, and in some cases, information on the magnetic field can be obtained.} This makes low-frequency radio surveys with facilities like GMRT very important to build the radio catalogues of stellar rich Galactic regions. 

\citet[][see their Table\,1]{umana2015} showed that the region encompassing the {Scorpius} constellation contains a minimum of eight open clusters and associations, including the extended Sco~OB1. The dominant cluster, NGC~6231, located at a distance of 1.6 kpc, reveals a high concentration of OB stars at its core; its age is 3--5 Myr, as determined \citet{perry1990}. The cluster also contains a significant binary fraction, as evidenced by radial velocity measurements conducted by \citet{sana2008}. Additionally, it harbours thousands of low-mass pre-main-sequence stars and spectroscopically peculiar stars \citep{Kuhn2017}. Despite that the region has been extensively studied, high-resolution observations at low radio frequencies are very limited. Similar to the Cygnus survey at MHz bands, we conducted a large area radio survey of the stellar-rich region encompassing the stellar association Sco~OB1 and the cluster NGC~6231 with the GMRT.

The primary objective of the current study is twofold: (1) to produce a catalogue of radio sources and (2) to conduct a detailed investigation of specific types of sources, with a particular focus on stellar objects that could, in principle, be high-energy sources. 
This paper is organised as follows. Section\,\ref{sec:obs} details the processes of data collation and reduction. In Sect.\,\ref{sec:known}, the search criterion for known sources in the field is presented. The topics addressed in Sect.\,\ref{sec:res} are the construction of the catalogue of radio sources and the results of the correlation between sources detected in this work and already known sources. The discussion of the main results is presented in Sect.\,\ref{sec:disc}, and the conclusions are given in Sect.\,\ref{sec:concl}.
 
%%%%%%%%%%%%%%%%%%%%%%%%%%%%%%%%%%%%%%%%%%%%%%%%%%%%%%%%%%%%%%
\section{Observational data}\label{sec:obs}

In this study, we utilised radio data obtained through dedicated observations with the GMRT, in conjunction with public images built from data acquired using other radio interferometers. 

%_________________________________________________________
%       GMRT and ASKAP images info
%---------------------------------------------------------
\begin{table*}[h!]
\caption{Main parameters of the GMRT and the ASKAP images.}
\label{table:imagesinfo}  
\centering        
\begin{tabular}{l r r r r r r}      
\hline\hline               
Instrument & Central frequency  & Bandwidth & Image size & Cell size  & Synthesised beam & Central rms \\
           &   [MHz]      &   [MHz]   & [px$^2$]   & [$''$]   & [$''$,$''$, deg]  &  [mJy\,beam$^{-1}$]\\  
\hline                      
GMRT  & 322.96 & 32.8 & 3582$^2$ & 1.9 & 19.04, 6.25, $+$4.7 & 0.2 \\    
GMRT  & 607.79 & 32.9 & 3600$^2$  & 1.0 & 11.08, 3.44, $-$0.6 & 0.09 \\
ASKAP & 887.5  &  288 & 2882$^2$ & 2.5 & 25.0, 25.0, 0.0     & 0.6 \\
ASKAP & 1367.5 &  144 & 3601$^2$  & 2.0 & 10.2, 8.7, $+$32.0  & 0.2 \\
ASKAP & 1655.5 &  $\sim$200 & 4801$^2$  & 1.5 & 10.9, 8.4, $+$70.9  & 0.2\\
\hline                                  
\end{tabular}
\end{table*}

\subsection{GMRT observations and data reduction} 

Radio continuum observations of the Sco~OB1 association were carried out using the upgraded GMRT in Pune, India. The GMRT features a hybrid Y-shaped array configuration comprising 30 antennas, each with a diameter of 45 m. Of these, 12 antennas are randomly distributed within a compact central region of about 1 square km, while the remaining 18 are arranged along three arms in a roughly uniform manner. This hybrid layout, with baselines extending from 100 m to 25 km, allows for probing radio emission over a wide range of spatial scales, from compact to extended structures. A general description of the GMRT system is provided in \citet{swarup1991}, while details of the upgraded system can be found in \citet{gupta2017}. Dedicated observations were performed in Bands 3 and 4 using the GMRT Wide-band Backend (GWB), which offers a bandwidth of 200 MHz and was configured with 2048 and 4096 spectral channels, respectively; proposal code:  42\_032. In addition, data from the legacy GMRT Software Backend (GSB), with a bandwidth of 32 MHz, were also available for this observing run. 

The observations were undertaken in 2022 on 12, 18 and 19 August, with Band 3 undertaking 5, 4 and 5 hours of observation time, respectively, and Band 4 conducting 4 hours of observation on 20 August. 
The pointing centre was RA (J2000) = $16^{\rm h}~53^{\rm m}~48.70^{\rm s}$, Dec (J2000) = $-41^{\circ}53\arcmin18.0\arcsec$.
The flux calibrator was 3C~286   % backup: 3C468.1 
and the phase calibrator was 1714--252. 

A comprehensive data reduction was carried out using the CAsa Pipeline-cum-Toolkit for Upgraded Giant Metrewave Radio Telescope data REduction\footnote{\url{https://github.com/ruta-k/CAPTURE-CASA6}} \citep[CAPTURE,][]{kale2021} and Source Peeling and Atmospheric Modelling\footnote{\url{https://www.intema.nl/doku.php?id=huibintema:spam:pipeline}} (SPAM) pipelines for the GWB and GSB datasets, respectively. The pipelines are tuned to the respective datasets. The CAPTURE images exhibited persistent artefacts, likely arising from insufficient correction of rapid ionospheric fluctuations during the standard self-calibration process, which ultimately made them unsuitable for further analysis. Hence, for the analysis presented in this work, we utilised the GSB data only. 
The SPAM pipeline includes direction-dependent self-calibration to correct mainly for ionospheric dispersive delay, significantly improving image fidelity. However, it  slightly favours discrete (compact) sources over extended emission. The details of the framework of SPAM pipeline can be found in \citet{intema2017}. Apart from mapping data of individual days for exploring inter-day variability, a Band-3 image was also produced by combining the $uv$ data sets. The primary-beam-corrected images are used for the scientific analysis presented in this work.
Table\,\ref{table:imagesinfo} presents the band centres, bandwidth, synthesised beam, and central rms.  
Additionally, we generated a second Band-4 image by convolving the full-resolution image with the same beam as the Band-3 image using the task imsmooth of the Common Astronomy Software Application (CASA) package \citep{casateam2022}.
The use of this image will be explained in the next sections.

\subsection{Complementary data}\label{complimentarydata}

We made use of the Rapid Australian Square Kilometre Array Pathfinder survey (RACS), which consists of images at three  bands, referred to as RACS-low, RACS-mid, and RACS-high\footnote{\url{https://research.csiro.au/racs/home/survey/}}, \citep{mcconnell2020}. We downloaded image cutouts centred at 887.5~MHz, 1367.5~MHz and 1655.5~MHz of a square region in which the field of view corresponding to GMRT Band~3 is inscribed. See Table~\ref{table:imagesinfo} for details of the images.

In what follows, we will usually denote the bands by their central frequency: GMRT Bands 3 and 4 as 323-MHz and 608-MHz bands; ASKAP RACS-low, -mid and -high bands as 887-MHz, 1367-MHz and 1655-MHz bands.

%%%%%%%%%%%%%%%%%%%%%%%%%%%%%%%%%%%%%%%%%%%%%%%%%%%%%%%%%%%%%%

\section{Known sources in the field}\label{sec:known}

The stellar association of Sco~OB1 and the open cluster NGC~6231 are very rich in stars at different stages of evolution. We used the Simbad astronomical database \citep{simbad2000} to gather information about its sources that lie in the region of the sky under study. We performed a search within a circle of 55$'$ radius, the size of the primary beam of the 323-MHz image. The search yielded
{8694} objects of many different kinds. In line with the objectives of our research, we focused in three main groups: {WR and} early-type stars, young stellar objects, and pulsars.

Table~\ref{tab:typesofstars} provides a comprehensive list of the various types of stars found through the Simbad search. The table includes the number of objects of each type, thereby offering a quantitative representation of the distribution of stars across different categories. The collection {of the types of stars} is made up of 8138 objects. In the context of stellar research, one of our primary interests lies in those that exhibit strong winds. This typically includes spectral types WR, O, B0-B2, and Be. We also included those with no further information on spectral type as OB and B. In the field under study there is one nova candidate. The list of WR stars was checked for completeness against the Galactic Wolf-Rayet Catalogue\footnote{\url{http://pacrowther.staff.shef.ac.uk/WRcat/}}. Likewise, in the case of the O-type stars' list, we consulted the Galactic O-star catalog\footnote{\url{https://gosc.cab.inta-csic.es/galactic-o-star-catalog}} \citep{goscatalog}.
Table~\ref{table:earlytypestars} presents the names of the stars, their categories (type assigned by SIMBAD), and their spectral types.

% ___________________
% Simbad sources per type
%------------------- 
\begin{table}[h!]
\caption{Different types of stars %and pulsars 
in the FoV of the 323-MHz band, retrieved from the SIMBAD database.}     
\label{tab:typesofstars} 
\centering                       
\begin{tabular}{l l r}      
\hline\hline               
Type of source & Symbol & Number \\          
\hline                      
Stars                      & *      & 1172   \\  
Double or multiple stars   & **     & 12     \\
AGB stars                  & AB     & 13     \\
Beta Cephei variables      & bC*    & 8      \\
Brown and white dwarfs     & BD*/WD  & 8      \\
Be stars                   & Be*    & 5      \\
Classical Cepheids         & cC*    & 9      \\
Delta Scutum variables     & dS*    & 12     \\
Eclipsing binaries         & EB*    & 689    \\
Ellipsoidal variables      & El     & 7      \\
Emission-line stars        & Em*    & 5      \\
Gamma-doradus variables    & gD*    & 9      \\
Long period variables      & LP     & 2568   \\
Mira variables             & Mi*    & 128    \\
Novae                      & No     &  1     \\
OH/IR stars                & OH*    &  4     \\
High proper motion stars   & PM*    &  18    \\
Pulsars                    & Psr    &  6     \\
Pulsating variables        & Pu*    &  9     \\
RR Lyrae variables         & RR*   &  121   \\
Blue and yellow supergiants& s*b/s*y  &  8     \\
Spectroscopic binaries     & SB*    &  62    \\
Variable stars             & V*     &  99    \\
Wolf-Rayet stars           & WR*    &  3     \\
Type II Cepheids           & WV*    &  4     \\
Young Stellar Objects      & Y*O    & 3158  \\           
\hline                                   
\end{tabular}
\tablefoot{The fields Type of source and Symbol, in columns 1 and 2, represent the object type exactly as it is provided in the Simbad database (see \url{https://simbad.cds.unistra.fr/guide/otypes.htx}). The type-of-source sets do not overlap; e.g., the group of double or multiple stars do not contain any eclipsing binary. The third column of the table also includes the candidates.}
\end{table}

The results of the SIMBAD search provided 260 YSOs and 2898 YSO candidates. The vast majority of them were classified by \citet{Kuhn2017}.

Six pulsars are located in the (circular) GMRT observed fields. The list of pulsars was reviewed to ensure its completeness, with reference made to the Parkes Observatory pulsar data archive \citep{toomey2025}. 
We extended the pulsar search in the mentioned archive to cover the part of the (square) ASKAP images that does not overlap the GMRT Band-3 FoV. 
In doing so, we added three more pulsars. 

In addition to the groups previously referenced, the Simbad search yielded 237 X-ray sources and candidates. It is noteworthy that there is an additional X-ray source, classified as a hard X-ray transient \citep{atel2007,umana2015}, that is tagged as a gamma-ray source, IGR~J16558--4150. With the exception of this final item, the analysis of the X-ray source information will be conducted in a future paper.

%%%%%%%%%%%%%%%%%%%%%%%%%%%%%%%%%%%%%%%%%%%%%%%%%%%%%%%%%%%%%%

\section{Results}\label{sec:res}

\subsection{The catalogue of GMRT sources}\label{sec:catalogbuilding}

We used the GMRT full-resolution images at 323~MHz and 608~MHz to build the catalogue of sources. The routines of the  Python Blob Detection and Source Finder\footnote{\url{https://pybdsf.readthedocs.io/en/latest/}} \citep[PyBDSF,][]{pybdsf2015} helped us identify sources in the images. The tool works with a basic unit called an island. The algorithm identifies islands of contiguous source emission that are fitted with (multiple) Gaussian functions, which are then checked for acceptance. The final discrete sources are groups of Gaussians within a given island.

We set a detection threshold of 5$\sigma$ above the local mean rms noise level, which was calculated by the programme. We run the source finder for each GMRT band image. PyBDSF provided two lists of sources, 
290 at 323~MHz and 103 at 608~MHz.

We conducted a thorough inspection of the sources found using PyBDSF against the images. Following a rigorous process of evaluation, we determined that a number of the initial candidates were not suitable and were discarded. We identified three reasons for rejections: PyBDSF sources (i) at the same level of noise right outside the box used by the PyBDSF routine to calculate the rms (i.e. due to background fluctuation), (ii) at the level of the sidelobes of a slightly resolved strong source and (iii) those corresponding to ill-imaging of extended emission that could not be adequately reproduced due to the limited $uv$ coverage for medium to large-scale features. There is not an increase of false detection rate at the edge of the images.

\begin{figure}[h]
\centering
\includegraphics[width=8cm]{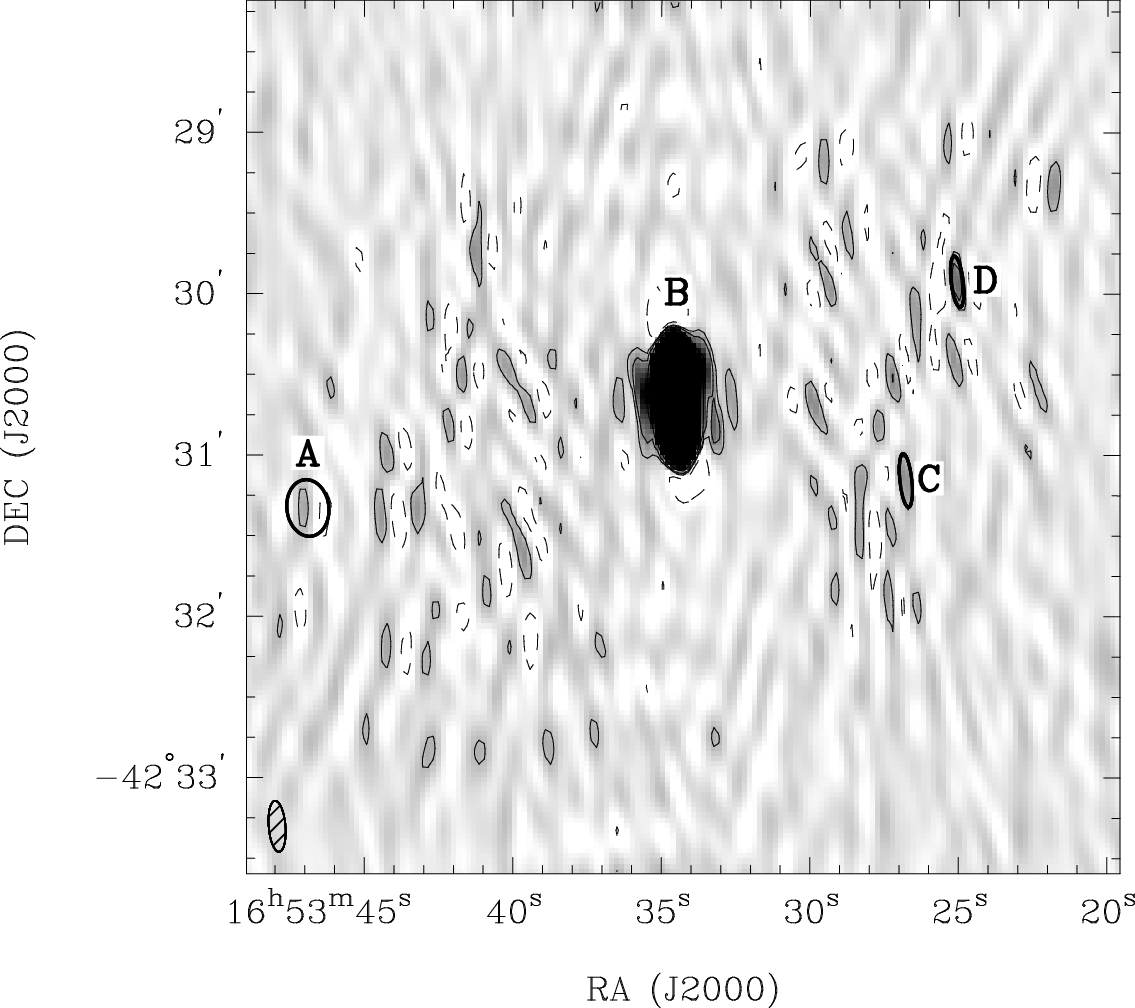}
\caption{Examples of sources found with the PyBDSF tool, in the 323-MHz image. The grey-scale interval is [-1, 5]~mJy~beam$^{-1}$, forcing saturation in order to better appreciate the noise. The contour levels are --2, 2, 4 and 10~mJy~beam$^{-1}$. The ellipse labelled as B corresponds to the only one that remain as a catalogue source (see text).}
\label{fig:pybdsfbadfit}
\end{figure}

Figure~\ref{fig:pybdsfbadfit} presents examples of rejected sources. It portrays the field in 323~MHz around a bright source B, with an integrated flux density of 2.8~mJy, and diffuse emission in its surroundings at angular scales that could not be properly imaged. In the figure, the ellipses tagged as A, C and D are examples of false sources, since their emission is consistent with the overall prevailing noise level, and cannot be accurately represented by a Gaussian function. 
At 323~MHz, 12 of the sources (4\%) were discarded due to the reasons of source at the level of sidelobes of a resolved source (6 sources, or 50\% of the 12), due to the background fluctuation (4 sources, or 33\% of the 12) and due to ill-imaged extended emission (2 sources, or 17\% of the 12). Of the remaining 278 sources (290 -- 12), seven of them were gathered in 3 composite sources.
At the 608-MHz band, 3 of the sources were discarded as such (3\%, one for each reason mentioned above) and 4  of them (4\%)  were gathered in one composite source (see Sect.~\ref{sec:composite-sources}).

%______________________________________
%           Figure: bad fits
%----------------------------------

After the analysis, the number of confirmed sources found at 323 and 608~MHz were 274 and 97, respectively, resulting in mostly discrete objects. 
Sixty two, out of 97, were detected at both frequencies.
{The false detection rate is 5.5\% at 323~MHz and 3.0\% at 608~MHz. These values are $\sim$2.5 times lower than those found using the same search engine and the same GMRT observing bands by \citet{benaglia2020catalog} towards the Cygnus constellation core (14.8\% and 7.5\% respectively).}

Table~\ref{table:catalog323} and Table~\ref{table:catalog608} present the primary characteristics of the catalogued sources at the two observed bands.
We used the format GMRT~Jhhmmss.s--ddmmss.s for naming the sources, where the lowercase letters represent the J2000 equatorial coordinates.
The tables list a sample of 5 rows; 
the full lists will be published as on-line material.  For each of the sources, we determined whether they were discrete. 
In the last column of the on-line tables, we identified the non-discrete cases as follows. A resolved source  (R) is a source (slightly) larger than the synthesised beam, for which some structure could be resolved but that could be fitted with one Gaussian component. A composite source (C) is a source with various maxima, whose total flux cannot be reproduced by Gaussian components. 
The sources marked as double (DB) or related (SR) present emission contour(s) encompassing more than one component and/or a shape resembling hot spots, such as those of active galaxies. The information regarding related sources is given in Table~\ref{tab:related-sources}.
For the composite sources, we provide the integrated flux density value as a measurement above the 3-rms level, along with the centre and dimensions of an ellipse that encompasses their emission. The entries with no remarks are assumed to be discrete. 

\begin{table*}[h!]
\tiny{
\caption{Detected sources at 323\,MHz (sample records).}
\label{table:catalog323}  
\centering        
\begin{tabular}{l r r r r r r r l}      
\hline\hline               
ID [GMRT+]        & RA$_{\rm J2000}$     &  Dec$_{\rm J2000}$      &$S_{\rm int}$    & $S_{\rm peak}$    & $\theta_1$     & $\theta_2$    & $PA$ & Flag \\   
       &   [h,m,s]            &   [deg,$'$,$''$]        & [mJy]          & [mJy\,beam$^{-1}$] & [$''$]    & [$''$]        & [deg] & \\  
\hline                      
GMRT~J165607.2--414913.1  & 16:56:07.24$\pm$0.01  & --41:49:13.15$\pm$1.13  & 2.68$\pm$0.41  & 2.21$\pm$0.18  & 10.02  & 3.60  & 3.3  & \\  
GMRT~J165607.9--410759.8  & 16:56:07.94$\pm$0.02  & --41:07:59.80$\pm$1.15  & 4.06$\pm$0.76  & 3.57$\pm$0.36  & 9.02  & 3.75  & 10.0  &  SR \\ 
GMRT~J165607.9--413004.5  & 16:56:07.97$\pm$0.02  & --41:30:04.57$\pm$0.87  & 4.50$\pm$0.49  & 3.40$\pm$0.20  & 10.86  & 3.63  & 13.6  & \\  
GMRT~J165609.1--414326.9  & 16:56:09.13$\pm$0.02  & --41:43:26.93$\pm$1.14  & 2.25$\pm$0.38  & 2.03$\pm$0.18  & 9.57  & 3.45  & 10.1  & \\  
GMRT~J165609.7--412301.4  & 16:56:09.74$\pm$0.01  & --41:23:01.44$\pm$0.14  & 199.85$\pm$2.04  & 58.36$\pm$0.29  & 13.61  & 10.69  & 122.0  &  R, DB \\   
\hline          
\end{tabular}
\tablefoot{Column 1 gives the source ID; Columns 2 to 8 list the centre coordinates, integrated flux density  ($S_{\rm int}$), peak flux density ($S_{\rm peak}$), semi-major axis ($\theta_1$), semi-minor axis ($\theta_2$), and position angle ($PA$) of the ellipses provided by PyBDSF (see Sect.~\ref{sec:catalogbuilding}). Column 9 shows flags in the case of resolved source (R), double source (DB), source with relation to other source(s) (SR), and composite source (C), see text. Full table available at the CDS.}}
\end{table*}

%___________________________________________________
%       Detected sources at 608 MHz (sample records). 
%----------------------------------------------------

\begin{table*}[h!]
\tiny{
\caption{Detected sources at 608\,MHz (sample records).}
\label{table:catalog608}  
\centering        
\begin{tabular}{l r r r r r r r l}      
\hline\hline               
ID [GMRT+] & RA$_{\rm J2000}$ &  Dec$_{\rm J2000}$ & $S_{\rm int}$ & $S_{\rm peak}$  & $\theta_1$ & $\theta_2$ & $PA$ & Flag\\   
&   [h,m,s]        &   [deg,$'$,$''$]   & [mJy]      & [mJy\,beam$^{-1}$]  & [$''$] & [$''$] & [deg] & \\  
\hline                      
GMRT~J165214.1--420101.3 & 16:52:14.11$\pm$0.01 & --42:01:01.39$\pm$0.04 & 23.63$\pm$0.24 & 21.05$\pm$0.11 & 5.60 & 1.91 & 0.24 & \\  
GMRT~J165218.1--421123.6 & 16:52:18.12$\pm$0.01 & --42:11:23.63$\pm$0.05 & 19.55$\pm$0.76 & 8.92$\pm$0.21 & 5.86 & 3.11 & 179.08 & SR  \\  
GMRT~J165218.9--421133.0 & 16:52:18.90$\pm$0.01 & --42:11:33.09$\pm$0.32 & 19.28$\pm$1.06 & 4.50$\pm$0.20 & 7.73 & 5.29 & 175.52 & SR  \\  
GMRT~J165219.7--414947.2 & 16:52:19.71$\pm$0.50 & --41:49:47.24$\pm$7.50 & 570.00$\pm$2.00 & 145.15$\pm$0.12 & 30.00 & 6.00 & 0.00 & C \\  
GMRT~J165220.2--420752.7 & 16:52:20.29$\pm$0.01 & --42:07:52.77$\pm$0.26 & 4.51$\pm$0.29 & 4.19$\pm$0.13 & 5.59 & 1.84 & 1.27 & \\  
\hline    
\end{tabular}
\tablefoot{Column 1 gives the source ID; Columns 2 to 8 list the centre coordinates, integrated flux density  ($S_{\rm int}$), peak flux density ($S_{\rm peak}$), semi-major axis ($\theta_1$), semi-minor axis ($\theta_2$), and position angle ($PA$) of the ellipses provided by PyBDSF (see Sect.~\ref{sec:catalogbuilding}). Column 9 shows flags in the case of resolved source (R), double source (DB), source with relation to other source(s) (SR), and composite source (C), see text. Full table available at the CDS.}}
\end{table*}

\subsection{Source correlations with three particular groups of sources}

\subsubsection{YSOs}\label{sec:results-ysos}

One of the objectives of this research is to reveal how the behaviour of YSOs manifests at low radio frequencies, especially in the bands where observations with the GMRT were conducted. Our primary material to address this topic consists of the list of $260 + 2898$ objects (YSO + YSO candidates) and the lists of sources at 323~MHz and 608~MHz that form the catalogue (Sect.~\ref{sec:catalogbuilding}). Hereafter, both YSOs and candidates will be referred to simply as YSOs.

To carry out the search for radio emission possibly related to YSOs, we built a file containing the ID and coordinates of the ellipse centre of all catalogue sources for the two GMRT bands. Over a circular area with a radius equal to twice the major axis of the synthesised beam of each image, we run a SIMBAD database search restricted to YSO, to find those with coordinates that matched the circular areas. We checked that this area covered the discrete and resolved sources. For the composite sources, we ran individual searches to cover the complete source extension. We ended up with eighteen cases of matching positions (see Table~\ref{tab:firstselected-yso}).

\begin{table*}[!h]
\tiny{
\caption{YSOs and YSO candidates positionally coincident with the catalogued sources.}         
\label{tab:firstselected-yso} 
\centering                       
\begin{tabular}{l l l r l l l}      
\hline\hline               
Radio source ID & SIMBAD YSO name & $\theta$ [$''$] & $D$ [kpc] & Ref. & Detection bands$^a$ & $Rel$\\          
\hline
GMRT J165333.6--414502.3 & 2MASS~J16533353--4145117  & 9.5  & -- & 1 & B3, A1, A2 & $2 \times 10^{-65}$\\  
GMRT J165341.6--415144.8 & 2MASS~J16534235--4151327 & 14.3  & 1.61 & 1 & B3, A1, A2, A3 & $4 \times 10^{-29}$ \\  
GMRT J165344.3--414701.3 & CXOU~J165343.9--414701 & 3.8  & 1.54 & 1 & B3, A2, A3 & $2 \times 10^{-5}$\\  
GMRT J165404.3--411510.8 & Gaia~DR3~5969559788986594048 & 8.3 & 1.55 & 2 & B3 & $5 \times 10^{-17}$\\  
GMRT J165406.0--415037.9 & CXOU~J165406.1--415042 & 4.8 & -- & 1 & B3, B4, A2 & $3 \times 10^{-4}$ \\  
GMRT J165406.0--415037.9 & CXOU~J165405.6--415031  & 8.1  & 1.35 & 1 & B3, B4, A2 & $3 \times 10^{-14}$ \\  
GMRT J165409.7--415323.7 & 2MASS~J16540953--4153151  & 9.0 & 1.84  & 1 & B3 & $3 \times 10^{-10}$\\ 
GMRT J165416.3--415242.8 & 2MASS~J16541639--4152424 & 0.4 & -- & 1 & B3 & 0.988\\  
GMRT J165419.4--411931.9 & Gaia~DR3~5966556202410432128 & 3.9 & 1.61 & 2 & B3 & 0.782\\  
GMRT J165419.4--411931.9 & VPHAS~J165419.7--411935.7 & 4.8 & -- & 3 & B3 & 0.031\\  
GMRT J165425.6--414550.0 & 2MASS~J16542604--4145543 & 6.6  & 1.37 & 1 & B3 & $8 \times 10^{-28}$\\  
GMRT J165427.5--414610.2 & CXOU~J165427.6--414612 &  2.8 & -- & 1 & B3, B4, A1, A2, A3 & 0.001\\  
GMRT J165429.6--414923.2 & 2MASS~J16543000--4149261 & 5.1 & 1.31 & 1 & B3, B4, A1, A2, A3 & $5 \times 10^{-21}$\\  
GMRT J165429.6--414923.2 & NGC~6231~221  & 7.1  & 1.38 & 1 & B3, B4, A1, A2, A3 & $3 \times 10^{-50}$ \\  
GMRT J165439.5--414955.5 & 2MASS~J16543980--4149436 & 12.3 & 2.85 & 1 & B3, B4, A2 & $4 \times 10^{-12}$\\ 
GMRT J165442.6--420415.7 & CD--41~11061  & 11.2 & 1.65 & 2 & B4, A2, A3 & $<\times 10^{-70}$\\  
GMRT J165540.6--413838.7 & UCAC4~242--106494  & 8.8 & 1.61 & 2 & B3, A1, A2 & $9 \times 10^{-20}$\\ 
GMRT J165742.5--420632.7 & SPICY~44797 & 2.8 & -- & 4 & B3, A1, A2, A3 & 0.994\\  
\hline                                   
\end{tabular}
\tablefoot{$\theta$: Separation between radio source centre and YSO position. $D$: YSO distance, derived if parallax information is available. Ref.: reference.
$a$: Emission detected in the 323-MHz (B3), 608-MHz (B4), 887-MHz (A1), 1367-MHz (A2) and  1655-MHz (A3) images.
$Rel$ provides a quantitative assessment of the reliability of the cross-identification (see Sect.~\ref{sec:lrmethod}).}}
\tablebib{
(1)~\citet{Kuhn2017}; (2) \citet{mendigutia2022}; (3) \citet{damiani2016}; (4) \citet{Kuhn2021}.
}
\end{table*}

Most of the sources listed in Table~\ref{tab:firstselected-yso} have more than one SIMBAD identifier since they appear in different catalogues compiled from infrared, X-ray, or multi-wavelength surveys of the Sco~OB1 region. Instead of describing each object individually, we briefly summarise the origin of these identifications according to the catalogues in which they appear.

A significant fraction of the objects corresponds to near-infrared sources from the Two Micron All Sky Survey \citep[2MASS,][]{skrutskie2006}. 
These sources are classified as candidate young stellar objects or pre-main-sequence stars in multi-wavelength studies of the Sco~OB1 region. Their identification is mainly based on infrared photometry and their spatial association with the young stellar population of NGC~6231 and the surrounding star-forming environment.

One object is listed in the Spitzer/IRAC Candidate YSO Catalog for the Inner Galactic Midplane \citep[SPICY,][]{Kuhn2021}, which compiles infrared-excess sources identified using \textit{Spitzer} observations: SPICY~44797. It is classified as a YSO candidate based on its infrared colours and spectral energy distribution derived from IRAC photometry.

Another group corresponds to X-ray sources detected with \textit{Chandra}, such as CXOU~J165427.6$-$414612 or CXOU~J165406.1$-$415042. These sources were identified in the X-ray studies of the NGC~6231 cluster and surrounding regions. Their X-ray emission, together with infrared counterparts, supports their interpretation as young pre-main-sequence stars associated with the stellar population of Sco~OB1.
Additional identifiers appearing in Table~\ref{tab:firstselected-yso} correspond to sources detected in large optical or infrared surveys of the Galactic plane. In particular, several counterparts are associated with objects from the VST Photometric H$\alpha$ Survey of the Southern Galactic Plane and Bulge \citep[VPHAS+,][]{drew2014}, which provides deep optical photometry in the southern Galactic plane. VPHAS+ data have been widely used to identify young stellar populations and emission-line objects in star-forming regions, including the Sco~OB1 complex.

Some sources are also matched with objects listed in the Gaia catalogues. Gaia astrometry has been extensively used to identify members of young clusters through their proper motions and parallaxes, allowing a more reliable determination of cluster membership in regions such as NGC~6231 and the surrounding Sco~OB1 association. The presence of Gaia counterparts, therefore, provides additional support for the interpretation of these objects as members of the young stellar population projected toward the region.

These different identifiers illustrate the multi-wavelength nature of the YSO population projected towards the field, where infrared, optical, and X-ray surveys contribute complementary information to identify young stellar object candidates.

Many of the YSO candidates listed in Table~\ref{tab:firstselected-yso} were also reported in the comprehensive studies of the NGC~6231 stellar population carried out by \citet{Kuhn2017,Kuhn2021}, where X-ray detections and deep near-infrared photometry were combined to construct an extensive census of the young stellar population in the cluster.
 
Table~\ref{tab:firstselected-yso} lists YSOs candidates for radio sources, although this candidacy is based solely on positional coincidence. To gather evidence about how many of these correlations were spurious, we applied the Likelihood Ratio method (see~Appendix~\ref{sec:lrmethod}). Its parameter $Rel$ provides a quantitative assessment of the reliability of the cross-identification. In this context, larger values of $R$ correspond to a higher probability that the radio detection is genuinely associated with the YSO rather than resulting from a chance positional coincidence.

In the application of the method, the surface density $\rho$ was evaluated in circular regions centred on the position of each radio source. We checked the consistency of our results by selecting two values for the angular radius of individual areas, i.e. $5'$ and $10'$ (adopted value), without noticing significant differences in our results. We verified that our main conclusions are robust against reasonable variations of the  fraction represented by $Q$ over more than an order of magnitude. Only a small subset of the radio sources exhibit high reliabilities ($Rel \gtrsim 0.8$), indicating statistically significant associations with YSOs, while the vast majority of candidate matches are consistent with chance alignments.
Table~\ref{tab:firstselected-yso}, last column, shows the $Rel$ values for the aforementioned 18 YSOs. When the source was detected both at 323~MHz and 608~MHz, we quote the maximum $Rel$ value. 

Based on this method, we could not identify any valid YSO counterpart to 608-MHz sources. For 323-MHz sources, we found two high-certainty counterparts and a third potential one, as summarised in Table\,\ref{tab:LR-yso}. This number of cross-identified sources is in agreement with our self-consistent $\hat{Q}$ value of about 0.01, leading to an expected true number of sources $N_\mathrm{true}=\hat{Q}\,N_\mathrm{radio}$=2.78.

\begin{table*}[t!]
\caption{Results of the likelihood-ratio analysis for the cross-identification with YSOs.}            
\label{tab:LR-yso} 
\centering                       
\begin{tabular}{l l c c c c c}      
\hline\hline               
Radio source ID & YSO SIMBAD name &  $r$ & $\sigma$ & $\rho$ & $LR$ & $Rel$\\ 
\hline                      
GMRT J165416.3--415242.8 & 2MASS~J16541639--4152424 &    0.39 & 1.08 & 3.8\,$\times$\,10$^{-3}$ & 33.71 & 0.988 \\  
GMRT J165419.4--411931.9 & Gaia DR 35966556202410432128 &   3.79 & 1.14 & 1.1\,$\times$\,10$^{-4}$ & 4.36 & 0.782 \\  
GMRT J165742.5--420632.7 & SPICY 44797 &   2.77 & 1.17 & 4.2\,$\times$\,10$^{-5}$ & 167.03 & 0.994 \\  
\hline                                   
\end{tabular}
\tablefoot{The last column presents the reliability of a candidate to be a true counterpart. The definitions of all variables are given in Appendix\,\ref{sec:lrmethod}.}
\end{table*}

\subsubsection{Early-type stars, WR and nova candidate}
\label{resultsonstars}

Massive early-type stars and their descendants constitute a second group of interest. This is attributable to two factors: firstly, the existence of a rich population of the NGC~6231 cluster in the heart of Sco~OB1, and secondly, the fact that, in the presence of strong winds, low-frequency radiation could be of synchrotron origin. The group is augmented by the addition of the object VVV~NV017, which is the sole nova (candidate) provided by the SIMBAD search results. The 58 members of the group are enumerated with their spectral classification in Table~\ref{table:earlytypestars}.

The emission from these objects is expected to be relatively weak in most cases, close to or below the mJy level \citep[see for instance][]{benaglia2001,benaglia2007,benaglia2020,blanco2024}. The number of members in this second group remained much smaller than that of YSOs. We thus adopted a different approach for the detection process in comparison to the one used with YSOs. The radio emission was sought down to 3 times the local rms in the GMRT images at full resolution at each stellar position. The search was complemented by an inspection of the ASKAP images at the three bands.  

Table~\ref{tab:starsandplsrs} presents the detection results. Figure~\ref{fig:figure1-table6} displays the radio sources associated with the detections. The flux density of the latter was obtained by performing a Gaussian fit on the radio source, as is standard practice. For the SIMBAD sources that were detected in at least one band, we also provide upper limits, expressed as $<$~3~rms, for the bands without detection.

\paragraph{HD~151932 / WR~78.} The spectral classification of this star is  WN7n \citep{smith1996}; studies aimed at finding evidence of multiplicity have so far been unsuccessful. Its Gaia DR3 parallax yields a distance of 1.8~kpc. Following \citet{malasan2024}, we adopt a mass loss rate of $2.5\times10^{-5}$~M$_{\odot}$~yr$^{-1}$. According to \citet{arthur2025}, it is not a runaway star. \citet{setia2003a} claimed detection at 2.4, 4.8, and 8.64~GHz, and spectral index values of $\alpha_{4.8-8.64} = 0.31$ and 0.41, ---since it was observed in two different dates--- and $\alpha_{2.4-4.8} = -0.09\pm0.1$. The individual flux density values are not quoted. These features led to its inclusion in the Particle-Accelerating Colliding-Wind Binaries (PACWB) catalogue \citep{pacwbcatalog}. \citet{umana2015} published a flux density at 2100~MHz of 0.85$\pm$0.05~mJy~beam$^{-1}$. Both groups observed with the ATCA. Very recently, \citet{driessen2024}, within the results of the Sydney Radio Star Catalogue (SRSC) at 943.5~MHz, reported integrated flux density values of HD~151932 ranging from $0.2\pm0.1$ to $0.6\pm0.1$~mJy. In this work, we found a 608-MHz emitting source in the surroundings of the star position. Since the star is 1$''$ away from the radio source, and given the high accuracy in the stellar coordinates, we refrained from considering it a valid counterpart. The upper limit we found in the 887.5~MHz image is consistent with the lower values provided by the SRCS. In the 1367-MHz and 1655-MHz images, there is a radio source overlapping the star position (see Fig.~\ref{fig:figure1-table6}). As Table\,\ref{tab:starsandplsrs} shows, the detections are at 6 and $\sim$4 $\sigma$ levels, and the closeness in frequency of the bands of the  detections yield large error in the derivation of a spectral index. Notwithstanding, it can be appreciated that the flux density decreases with frequency. 

\paragraph{HD~152246.} This object is a triple system, with an A component classified as O9~IV, and a tighter spectroscopic binary Ba+Bb system \citep{nasseri2014}. We found a radio source superposed on the stellar position only in the 1655~MHz image. However, since the stellar system lies on the outskirts of the ASKAP radio source, the region shows diffuse --probably ill-imaged-- emission, and the source shape did not mimic the beam, we find a physical association unlikely (see Fig.~\ref{fig:figure1-table6}). 

\paragraph{HD~152270 / WR~79.} This WC7+O5-8 system was studied, among others, by \citet{hill2000}. The authors presented evidence of profile variations of the C{\sc iii} $\lambda$5696 line that were orbital phase-locked, proposing that they could be an effect of colliding winds. \citet{setia2003a} communicated detection on three dates using pre-CABB ATCA data centred at 2.4, 4.8, and 8.64~GHz. The corresponding spectral indices provided are: $\alpha_{4.8-8.64}=0.41\pm0.08$, $0.07\pm0.08$, and $0.65\pm0.09$ for data taken in March 2000, October 2000, and July 2001, respectively; and $\alpha_{2.4-4.8}=0.77\pm0.06$ and $0.21\pm0.08$ for the October 2000 and July 2001 dates. The latter index value and its significant variation between the last two epochs strongly indicate a composite spectrum that harbours a non-thermal contribution, with a variation attributable to a varying effect of free-free absorption as a function of orbital phase \citep{pacwbcatalog,debecker2017}. \citet{umana2015} detected the source as discrete at 2100~MHz (ID \#311), and quoted $S = 0.58\pm0.04$~mJy, from data between 1.4~MHz and 3.1~MHz. The SRSC reports emission at 943.5~MHz, with an integrated flux of $S_{\rm 943.5MHz} =0.1\pm0.2$~mJy, consistent with the upper limit reported here for the 887-MHz band. We found a radio source in the 1655-MHz image, positionally coincident with the massive binary but slightly offset, at a level of 3~rms, with integrated flux density of $0.9\pm0.3$, consistent with that of \citet{umana2015}; we note that the bandwidth of the former is part of the lower end of that of the latter.

\paragraph{HD~152686.} \citet{pantaleoni2021} provided three alternate spectral types for this star: B0.5V, B0V, and B1/2IB. The Gaia DR3 parallax value yields a distance of $\sim$1.5~kpc. The star is outside the FoV of the 608-MHz image, and in the outskirts of the 323-MHz source GMRT-J165642.4-422148.7, which is double with GMRT-J165637.6-422139.7. In regards to images built with data from the ASKAP bands, the star is in the outskirts (887-MHz band) or just outside the limits (1367-MHz and 1665-MHz bands) of the mentioned double radio source.
The flux density of the double source is $S_{\rm 323MHz} =  192\pm$3~mJy. The source is potentially an AGN. It is clear that the double source dominates the emission. We can estimate the expected flux density from the thermal wind of HD~152686. Following the expressions given in \citet{blanco2024}, for instance, and adopting  the  parameters given in \citet{leitherer1995} for the B1I star HD~80077, we obtain $S_{\rm 1655MHz}^{\rm thermal} < 0.1$~mJy. This value remains below the rms of the images in all bands analysed here, and thus we conclude that the star remains undetected.

\paragraph{VVV~NV017.} \citet{saito2016} discovered this source from the VISTA Variables in the Via Lactea survey \citep[VVV,][]{VVV2011}, with a light curve consistent with the behaviour of a nova outburst. The reported coordinates are 
RA (J2000) = $16^{\rm h}~51^{\rm m}~44.54^{\rm s}$, Dec (J2000) = -41$^{\circ}48\arcmin58.4\arcsec$.
The object was tagged as a nova candidate, which {suffered from} a decrement in $K_s$-band brightness of 3.6~mag along the 2010-2013 time lapse. We found a radio source in the 887-MHz image superposed on the nova candidate and measured $S_{\rm 887MHz} =  9.4\pm0.8$~mJy; see Fig.~\ref{fig:figure1-table6}. The time lapse between the date at which the decrement in $K_s$-band started and the ASKAP-RACS-low observations took place is of the order of 10~yr.  Following the work by \citet{obrien2015} (and their Fig. 3), ten years since the explosion would imply an expected level of emission of few $\mu$Jy.
We find unlikely that there is an association between the nova candidate and the source detected at 887~MHz.

For the members of the second group that were not detected in the GMRT or ASKAP images, we provide the rms of the 1655~MHz image, in Table~\ref{table:earlytypestars}. The value was computed over a square of $\sim$1~arcmin size centred at the position of the star. The chosen image band offers good sensitivity, angular resolution, and covers a frequency range where thermal emission is expected to be the largest if compared with the other four observation bands.

\subsubsection{Pulsars and gamma-ray source}

There are six pulsars in the largest FoV observed with the GMRT, named PSR~J1650--4126, PSR~J1652--42,  PSR~J1653--4105, PSR~J1654--4140, PSR~J1654--4245 and SCORPIO1~091.
Three additional ones lay in the extra area of the ASKAP (squared) cutouts and are named PSR~J1649--4230, PSR~J1651--4246 and PSR~J1653-4249. Six of the nine pulsars were detected at one or more frequency bands. The non-detections correspond to PSR~J1649--4230,  PSR~J1652--42, and PSR~J1654--4245. 

%____________________________________ 
%   Stellar-psr-nova correlations and fluxes
%------------------------------------- 
\begin{table*}[h!]
\caption{Flux densities $S_\nu$ measured in the position of early-type stars, pulsars and nova candidate.}
\label{tab:starsandplsrs}  
\centering        
\begin{tabular}{l l  c c c c c l}      
\hline\hline      
SIMBAD        & Type or  & $S_{\rm 323MHz}$ & $S_{\rm 608MHz}$ & $S_{\rm 887MHz}$ &  $S_{\rm 1367MHz}$ & $S_{\rm 1665MHz}$ & Relevant\\
source          & sp. type & \multicolumn{5}{c}{[mJy]} & reference\\
\hline     
HD 151932/WR 78 & WN7h &  $<$0.6    &  $<$0.3  &  $<$2.1     &  1.2$\pm$0.2   & 0.75$\pm$0.20 & 1 \\     
HD 152246       & O9IV     &  $<$1.5    & --- &   $<$1.5     &   $<$0.60    & 1.5$\pm$0.1  & 2 \\  
HD 152270/WR 79 & WC7+O5-8& $<$0.6  & $<$0.3 &  $<$1.8     &   $<$0.75    &  0.9$\pm$0.3    &  1 \\
HD 152686  & B1/2Ib   & blend & --- & blend    &  $<$0.6 &  $<$0.9 & 3 \\ 
VVV NV017       & Nova?    & $<$0.9  & $$<0.5 $$ &  9.4$\pm$0.8 & $<$0.6 & $<$0.6  & 4 \\ 
PSR J1650--4126 & PSR      & 2.5$\pm$0.5 & --- &  $<$1.5  & $<$0.6   &  $<$0.6   & 5 \\
PSR J1651--4246 & PSR      & ---   & --- & 55.1$\pm$0.7    & 20.1$\pm$0.6     & 13.0$\pm$0.3   & 6  \\
PSR J1653--4105 & PSR      & 3.0$\pm$0.5 & --- & $<$1.5   & 0.9$\pm$0.3  &  $<$0.6      & 7 \\ 
PSR J1653--4249 & PSR      &  ---  & --- & 2.0$\pm$0.2   &  1.75$\pm$0.30  &  1.2$\pm$0.2 & 8    \\
PSR J1654--4140 & PSR      & 17.2$\pm$0.6 & 5.3$\pm$0.2$^a$  &  1.98$\pm$0.3   & 0.9$\pm$0.2 & $<$0.6 & 9\\  
SCORPIO1 091    & PSR      & $<$1.5      & --- &  $<$1.8  &  1.1$\pm$0.2 &  0.7$\pm$0.2 & 10 \\
\hline                                  
\end{tabular}
\tablefoot{---: out of the FoV. blend: blended with a strong and extended source in the line of sight. PSR: pulsar. $a$: Derived from the image with equal synthesised beam as that of the 323-MHz band.}
\tablebib{
(1)~\citet{setia2003a}; (2) \citet{nasseri2014}; (3) \citet{mowlavi2023}; (4) \citet{saito2016}; (5) \citet{Keith2009}; (6) \citet{Lower2020}; (7) \citet{cameron2020}; (8) \citet{Manchester2001}; (9) \citet{Kramer2003}; (10)  \citet{umana2015}.
}
\end{table*}

Table~\ref{tab:starsandplsrs} presents the results of the detections and upper limits, with the same criteria applied to early-type stars. Figures~\ref{fig:figure1-table6} and \ref{fig:figure2-table6} show the radio sources associated with the detections. The flux density measurements were carried out as described in Sect.~\ref{resultsonstars}. For all  detections, the measured flux densities decrease with observing frequency. The main characteristics of the detected pulsars are given below. 
 
\paragraph{PSR J1650$-$4126.}  
This pulsar is listed among the Parkes Multibeam Pulsar Survey discoveries.
Its position is 
RA (J2000) = $16^{\rm h}~50^{\rm m}~13.174^{\rm s}$, Dec (J2000) = -41$^{\circ}26\arcmin33.8\arcsec$
The spin period is $P = 0.308917678787(3)$~s, with $\dot{P} = 0.0198(4)\times 10^{-15}\,\mathrm{s\,s^{-1}}$, and dispersion measure 
${DM}=251.5(5)$~$\rm {pc\,cm^{-3}}$ \citep{Kramer2003}.
It was detected by \citet{riggi2021}, with $S_{\rm 912MHz} = 0.71\pm0.28$~mJy, which is consistent with the upper limit given in Table~\ref{tab:starsandplsrs}. We detected the pulsar at 323~MHz, with a flux density of $2.5\pm0.5$~mJy. The resulting spectral index
(assuming the source did not display any variability between the two observation epochs) is $\alpha_{323}^{912}=-1.2\pm0.4$.

\paragraph{PSR J1651$-$4246 (B1648$-$42).}
This pulsar is included in the UTMOST pulsar timing programme presented by \citet{Lower2020}. Its position is
RA (J2000) = $16^{\rm h}51^{\rm m}48.797^{\rm s}$ and
Dec (J2000) = $-42^{\circ}46'09.97''$.
The measured spin period is $P = 1.18472094037$ s, with a period derivative
$\dot{P} = 6.662 \times 10^{-15}\,\mathrm{s\,s^{-1}}$ and ${DM} = 148\,\mathrm{pc\,cm^{-3}}$.
The pulsar is classified as an isolated system. It lies off the FoVs of 323-MHz and 608-MHz bands, and it was detected from 887~MHz to 1655~MHz, resulting in $\alpha=-2.3\pm0.2$.
 
\paragraph{PSR J1653$-$4105.} 
This pulsar is listed in the ATNF Pulsar Catalogue \citep{manchester2005}. Its  position is RA (J2000) = $16^{\rm h}53^{\rm m}25.374^{\rm s}$ and Dec = $-41^{\circ}05'25.6''$. The spin period is $P \approx 0.499$~s and the dispersion measure is $DM = 419.4$~pc cm$^{-3}$. 
We detected the source at 323~MHz and 1367~MHz with flux densities of $3.0 \pm 0.5$~mJy and $0.9\pm0.3$~mJy, (see Table~\ref{tab:starsandplsrs}), thus $\alpha = -0.83\pm0.26$, suggesting a steep radio spectrum. 

\paragraph{PSR J1653$-$4249.}
The position is RA = $16^{\rm h}53^{\rm m}40.22^{\rm s}$ and
Dec = $-42^{\circ}49'03''$; its timing parameters are $P = 0.61255824122(5)$~s, $\dot{P}=4.81(3)\times 10^{-15}$~s\,s$^{-1}$, and ${DM}=416.1(11)$~pc cm$^{-3}$ \citep{Manchester2001}.
The pulsar was detected in the ASKAP images. 

\paragraph{PSR J1654$-$4140.} 
This pulsar is also included in the Parkes Multibeam sample, with position
RA J(2000) = $16^{\rm h}54^{\rm m}23.5^{\rm s}$ and Dec (J2000) = $-41^{\circ}40'24''$.
Its measured spin parameters are $P=1.27394512577(12)$~s,
$\dot{P}=0.13(8)\times 10^{-15}$~s\,s$^{-1}$, and
$\mathrm{DM}=307(3)$~pc cm$^{-3}$ \citep{Kramer2003}. This pulsar was detected from 323~MHz to 1367~MHz, and the flux density upper limit at 1655~MHz is below the value at 1367~MHz. This means that the flux density peaks at the lowest frequency, which reveals the lack of a spectral turnover. 
The spectral index between 323~MHz and 608~MHz is $\alpha =-1.9\pm0.1$.

\paragraph{SCORPIO1~091.}  
This source was identified as a compact radio object in the SCORPIO survey \citep{umana2015}. It is classified as a pulsar in the SIMBAD database; however, no timing parameter such as spin period or dispersion measure are reported in the literature. We detect weak radio emission at 1367~MHz and 1665~MHz, with flux densities of $1.1 \pm 0.2$ mJy and $0.7 \pm 0.2$ mJy, respectively ($\alpha \approx -2.4$), while only upper limits are obtained at lower frequencies (see Table~\ref{tab:starsandplsrs}).\\

\begin{figure}[h!]
\centering
\includegraphics[width=8cm]{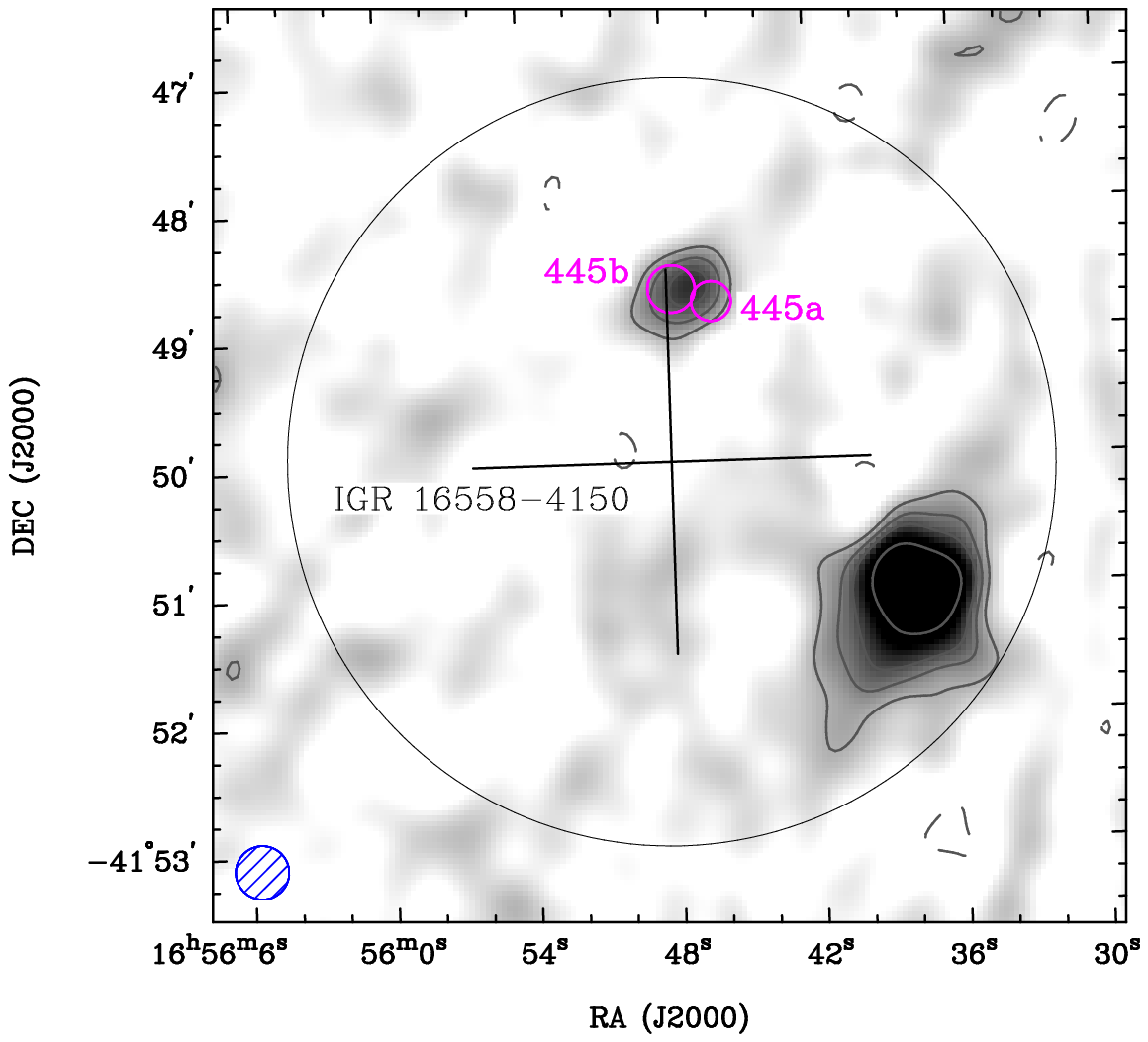}
       \caption{Continuum emission at 887~MHz at the position of IGR~J16558--4150. Grey scale of  [--0.1, 5]~mJy~beam$^{-1}$. Contour levels at --1.5, 1.5, 2.5, 3.5, 6 and 10~mJy~beam$^{-1}$.
       The cross marks the position of the gamma-ray source according to \citet{atel2007} and the large circle that of \citet{telezhinsky2010}. The magenta circles represent the sources SCORPIO1- reported by \citet{umana2015} at 2100~MHz. The synthesised beam is shown in the bottom left corner.
       }
          \label{fig:igr-source}
 \end{figure}

We conclude this Section with the report of the results on the only object with SIMBAD type as gamma-ray source, IGR~J16558--4150.  \citet{atel2007} published its detection as new hard X-ray transient detected by the INTEGRAL satellite, with a 3~arcmin accuracy \citep[see also][]{telezhinsky2010}. We found no emission in any radio band in a circle of 1$'$ radius, {above the 3-rms level}. However, there is emission inside the circle of 3$'$ radius, towards northern declinations, 
at the ASKAP bands. There is a clear source at 887~MHz (see Fig.\,\ref{fig:igr-source}), and some peaks and shredded emission in the other bands. The source flux density is $S_{\rm 887MHz} = 9.1\pm2.1$~mJy. 
\citet{umana2015} reported two sources superposed to the region of interest (IDs SCORPIO1\,445a and SCORPIO1\,445b); the sum of their flux densities yields $S_{\rm 2100MHz} = 3.5\pm0.4$~mJy.  
The spectral index value between 887 and 2100~MHz results in $\alpha  = -1.1\pm0.3$.
The correlation between the measured radio emission and the INTEGRAL source, as yet unclassified, remains a possibility, given the substantial position error of the INTEGRAL source. 
The radio source to the south-west in Fig.\,\ref{fig:igr-source} corresponds to the composite source of the catalogue identified as GMRT J165538.3-415047.0, described in Sect.\,\ref{sec:composite-sources} and portrayed in Fig.\,\ref{figure-composites}, left panel.

%____________________________________ 
%     Image of INTEGRAL source
%------------------------------------
 
% ------------------------------------------------------------------

\subsection{Correlation with other sources}
\label{othersimbadsources}

{To investigate the nature of the catalogued GMRT sources, we searched for counterparts, both radio and non-radio, in public catalogues and then for information on the nature of these counterparts. The cross-match with 17 catalogues and the computation of the reliability ($Rel$) of each association are described in Appendix~\ref{app:nature}. 
We considered as counterparts the associations with $Rel \ge 0.8$ and searched SIMBAD around them and around each GMRT 323-MHz and 608-MHz catalogue source (within the ellipses that define its extension), and NED for the sources without a non-radio counterpart (Appendix~B.4), excluding the sources considered in the previous subsections. The results are given in Table~\ref{tab:counterparts-nature} (see also Appendix~\ref{app:B5}). For each entry of Table~\ref{tab:counterparts-nature} and whenever possible, we calculated three radio spectral indices by using pairs of flux densities from images with similar angular resolutions.  
Specifically, between the 323-MHz image and the 608-MHz image reconvolved to the 323-MHz beam ($\alpha_2$), between the 1367-MHz and 1655-MHz bands ($\alpha_3$), and between the 887-MHz band and the 150-MHz band corresponding to the TIFR GMRT Sky Survey Alternative Data Release 1 (TGSS-ADR1, Intema et al. 2017)\footnote{\url{https://tgssadr.strw.leidenuniv.nl/}}, $\alpha_1$ ($\theta = 25''$). 
When available, we report $\alpha_{\rm SCORPIO}$ \citep{cavallaro2018}, in-band spectral index of the SCORPIO project sources \citep{umana2015} derived along the band 1.1~GHz to 3.1~GHz.}

In what follows we present the sources of Table~\ref{tab:counterparts-nature} individually, with the exception of GMRT~J165538.3$-$415047.0, which is composite and will be discussed in the next subsection.
We also provide an on-line table (B.3) with the complete list of objects with $Rel \geq 0.8$ obtained using the pipeline described in Appendix~\ref{app:nature}, whether or not they have a SIMBAD source type.

There are three planetary nebulae among the sources emitting at GMRT bands. 
PN~H~1$-$3 corresponds to GMRT~J165331.3--423922.4, with $S_{\rm 323 MHz}= 40.16\pm1.69$~mJy, and it is also detected in the ASKAP bands that provide $\alpha_3 = 0.06\pm0.18$.  
PN~G343.5+01.2 correlates with catalogue sources GMRT~J165355.2--414359.8 (at 323~MHz) and GMRT~J165355.2--414400.9 (at 608~MHz) and ASKAP sources. \citet{ingallinera2019} slightly resolved the source by means of 2100~MHz data taken with the ATCA and provided $S_{\rm 2100MHz}=14.2\pm0.4$~mJy. We found $\alpha_2=-0.17\pm0.08$ and $\alpha_3=-0.31\pm0.03$; {$\alpha_{\rm SCORPIO}=-0.07\pm0.06$.}
PN~H~1--5 corresponds in coordinates to the source GMRT~J165723.5--413756.4 and is also visible in the ASKAP bands, which allows us to derive $\alpha_3 = 0.83\pm0.03$. {Its SCORPIO index is $\alpha_{\rm SCORPIO}=0.51\pm0.02$.}

The source GMRT~J165002.9--421123.7 presents $S_{323\,\mathrm{MHz}} = 4.31 \pm 0.91$~mJy and has a counterpart in the SMGPS, G342.6956$+$1.5430, {with $S_{\rm int}=1.36\pm0.11$~mJy, although no detection at the 1367-MHz image, with local rms of 0.2~mJy~beam$^{-1}$. The SIMBAD search showed that} long period binary candidate 2MASS~J16500307--4211255 lies within the source and has a very high radial velocity of $-121.25 \pm 4.59$~km~s$^{-1}$. {However, this 2MASS source yielded a low $Rel$ value, which makes the association with the 323-MHz source unlikely.} 

GMRT~J165155.2$-$413629.4, known as PNM~1651--4136, is the counterpart of the 608-MHz source GMRT~J165155.2--413630.1, TGSSADR~J165155.2--413630 and sources in the three ASKAP bands. This allows us to derive 
$\alpha_1=-0.76\pm0.11$, $\alpha_2=-0.79\pm0.01$ and $\alpha_3=-0.73\pm0.01$, typical values for a radio non-thermal source. {Additionally,  $\alpha_{\rm SCORPIO}=-0.88\pm0.02$.}

GMRT~J165219.7$-$414947.6  is the radio source known as PNM~1652--4149, coincident with TGSSADR~J165219.7$-$414948. It is resolved and tagged as composite in the 608~MHz band, as GMRT~J165219.7$-$414947.2. It is  detected at the three ASKAP bands. The derived indices, $\alpha_1=-0.79\pm0.11$, $\alpha_2=-0.91\pm0.01$, and $\alpha_3=-0.82\pm0.03$, imply a likely non-thermal source. 

GMRT~J165245.4--421120.0 is a powerful known radio source, PNM~J1652--4211, with counterparts GMRT~J165245.4--421114.6 at 608~MHz, TGSSADR~J165245.4--421118 and in the three ASKAP bands, unresolved in all bands. The spectral indices are $\alpha_1=-0.53\pm0.11$, $\alpha_2=-0.52\pm0.02$,  $\alpha_3=-0.97\pm0.05$, complemented with $\alpha_{\rm SCORPIO}=-0.40\pm0.10$, typical of non-thermal emission. 

GMRT~J165254.7$-$415417.5 is located in the central part of the dark nebula DOBASHI~6817. \citet{dobashi2011} reported this 112$''$-radius source as a relatively dense region or cloud core that would lead to star formation. {Its additional detections at 608~MHz, -- as GMRT~J165254.8--415416.0--, at 1367~MHz and at 1655~MHz allow to derive $\alpha_2=-1.08\pm0.10$, $\alpha_3=-0.56\pm0.42$; besides, $\alpha_{\rm SCORPIO}=-1.61\pm0.27$.}

GMRT~J165300.5--420559.6, with an integrated flux density of $61.74\pm0.67$~mJy, overlaps GMRT~J165300.7--420559.2  (608~MHz), presents emission in the ASKAP bands, and shares coordinates with the object HIGALBM~G343.1149+01.17. This sub-millimetre source is identified by \citet{elia2017} as a compact, galactic clump of 13~M$_\odot$. Spectral indices resulted in $\alpha_2=-0.77\pm0.02$ and $\alpha_3=-0.52\pm0.26$. The reported $\alpha_{\rm SCORPIO}=-1.01\pm0.06$.

GMRT~J165302.6$-$414508.8 is detected at 608~MHz with an integrated flux density of  $3.31 \pm 0.18$~mJy, and not at 323~MHz (local rms value is 0.3~mJy~beam$^{-1}$). It is also detected in the three ASKAP bands. It lies within the point source IRAS~16495$-$4140 \citep{irascat1988}, classified in SIMBAD as a mid-infrared source. The IRAS object is not a counterpart with $Rel \ge 0.8$, so the association is a positional coincidence, which has to be confirmed. We derived a spectral index between the ASKAP flux densities at the higher bands of $\alpha_3=0.18\pm0.13$, complemented with the reported $\alpha_{\rm SCORPIO}=0.36\pm0.03$; both values indicate a thermal source.

The pair GMRT~J165323.7--424533.6/GMRT~J165325.0--424529.4 appears with a relevant common envelope, and two maxima with integrated flux densities of $230.05\pm2.78$~mJy and $24.40\pm0.94$~mJy. The stronger one overlaps ASKAP sources and TGSS-ADR~J165323.6--424533. For this, we derived $\alpha_1=0.33\pm0.11$ and $\alpha_3=0.34\pm0.04$, which could be indicative of an optically thick emission zone, with a density distribution that is different from a regular stellar wind. The SIMBAD search pointed at GPSR~342.653+0.706, a 20-cm source \citep[][their table 4]{zoone1990}.

GMRT~J165339.7--421705.4 coincides with the radio source PMN~J1653--4217, detected also as TGSSADR~J165339.8--421701 and in the three ASKAP bands. At 608~MHz it is resolved in two components or sources, GMRT~J165339.5$-$421704.7 and  GMRT J165340.8$–$421705.5 west (W) and east (E) in right ascension. The spectral indices resulted in $\alpha_1=-0.50\pm0.11$, $\alpha_2=-0.33\pm0.01$, $\alpha_3=-0.80\pm0.08$, indicative of dominant non-thermal emission. In deriving $\alpha_2$, the flux densities of the two 608-MHz components were added. For the west component, $\alpha_{\rm SCORPIO}=-0.53\pm0.09$.

GMRT~J165339.9--414212.8, with a flux density  $S_{\rm 323MHz}=16.19\pm0.35$~mJy, is also detected at 608~MHz and the three ASKAP bands, with $\alpha_2=-1.1\pm0.1$  and $\alpha_3=-0.2\pm0.1$, while $\alpha_{\rm SCORPIO}=-1.40\pm0.18$. The SIMBAD search showed that the star Gaia~DR3~5966523320138781440 lies in the periphery of them; its parallax implies a distance of 1~kpc. 
Considering that the lack of star spectral type most probably means a low mass star, that the GMRT flux densities are much higher than those of radio stars and that the LR method yielded a $Rel$ below 0.8 (catalog IX, Appendix~\ref{app:nature}),  we find the physical association between the radio source and the star unlikely.

The source XMMU~J165342.0--415141 is on the outskirts of GMRT~J165341.6--415144.8 (323~MHz) and GMRT~J165341.7--415145.3 (608~MHz). It has been detected by Chandra \citep{damiani2016} as a low-mass pre-main sequence object belonging to NGC~6231. In addition, it is an 887.5~MHz source, and it overlaps two 1367~MHz sources and two 1655~MHz sources -- towards north (N) and south (S) declinations — most probably because the larger synthesised beam at lower frequencies precludes the corresponding sources from being resolved. The X-ray source lies in the northern component of the ASKAP sources. The radio spectral indices derived are $\alpha_2=-0.92\pm0.03$, $\alpha_3^{\rm N}=-0.46\pm0.59$ and $\alpha_3^{\rm S}=-0.63\pm0.55$. Given the negative spectral indices, the double source status, and the fact that the X-ray source is on the outskirts of the radio source, we favour the scenario of two objects, probably unrelated, in the line of sight, where the radio emission comes from the double source. This is supported by the $Rel < 0.8$ found for the X-ray source.

GMRT J165439.9$-$421036.5 is detected only at 608~MHz, with
$S_{608} = 2.64 \pm 0.58$~mJy, and has counterparts with Rel~$\geq 0.8$
in 2MASS (2MASS J16544001$-$4210354), SCORPIO ($\alpha_{\rm SCORPIO}=-0.18\pm0.74$), and the SMGPS ($S = 0.77\pm0.03$~mJy~beam$^{-1}$).
The star Gaia DR3 5966495518799654272 lies $4.7''$ from the radio source;
it is classified in SIMBAD only as a star, without spectral type. It is
not a counterpart with $Rel~\geq 0.8$, and no physical association with
the radio source can be established.

GMRT~J165506.3--415115.1 is detected at 323~MHz and 608~MHz at the mJy level, with a spectral index $\alpha_2 = -1.18\pm0.40$. The long period variable 2MASS~J16550629--415113 is superposed. Other counterparts with $Rel \ge 0.8$ are from the SMGPS ($S = 0.98\pm0.02$~mJy) and SCORPIO ($\alpha_{\rm SCORPIO}=-1.15\pm0.36$). The non-thermal spectral index works against an association with a star whose spectral type could not be determined.

Following the SIMBAD search, GMRT~J165528.7--421725.8 overlaps in the plane of the sky with an eclipsing binary star, Gaia~DR3~5966444258377475840, although the L-R method yielded $Rel < 0.8$ for the association. The 323-MHz source is superposed also to a 1367-MHz and a SCORPIO sources. The flux densities result in $S_{\rm 323MHz}=2.1\pm0.38$~mJy and $S_{\rm 1367MHz}=1.18\pm0.35$~mJy. 
The very negative SCORPIO index ($\alpha_{\rm SCORPIO}=-1.26\pm0.38$) pinpoints to non-thermal emission. The stellar parallax implies a distance compatible with that of NGC~6231, but the star is two radii away from the cluster centre. Its radial velocity of $80.26\pm6.94$~km~s$^{-1}$ supports a runaway status. Further work is needed to determine if, for instance, the radio emission could come from material related to the star, such as stellar bow shock. 

GMRT~J165601.7$-$422003.7 corresponds to a known radio source, PMN~J1656--4219, detected at various bands, including the three ASKAP and the 150-MHz bands (TGSSADR~J175601.8--422000). We derived spectral indices of $\alpha_1 = -0.51\pm0.12$ and $\alpha_3 = -0.40\pm0.03$, {while $\alpha_{\rm SCORPIO}=-0.46\pm0.02$, all of which} favours a non-thermal contribution in the radio emission.

GMRT~J165654.4$-$412822.7 is an IRAS point source \citep{irascat1988} and shows emission in the three ASKAP bands. The spectral index is $\alpha_3 = -0.19\pm0.23$. Although the IRAS source is tagged as a star, the 323-MHz source flux density ($8.57\pm0.66$~mJy) seems  unusually high for a normal star. 

GMRT~J165658.1$-$421000.8 is identified as a compact extragalactic VLBI calibration source \citep[PMN~J1657-4209][]{petrov2019}. It is detected in the ASKAP images and 
as TGSSADR~J165658.2--420958 at 150~MHz.
The spectral indices are $\alpha_1 = -0.47\pm0.11$,  $\alpha_3 = -0.36\pm0.13$ and $\alpha_{\rm SCORPIO}=-0.46\pm0.02$.

GMRT~J165659.7--412538.1 overlaps a sub-millimetre source, HIGALBM~G344.1057$+$01.0203, and weak sources in the ASKAP  bands. This allowed us to compute $\alpha_3 =0.7\pm1.9$.
\citet{elia2017} identified the sub-millimetre source as a starless core of 20~M$_\odot$, at a distance of 2~kpc.

GMRT~J165738.2--412053.9 is detected at 323~MHz, with $S_{323} = 5.05 \pm 0.93$~mJy, and has counterparts the 1367-MHz and 1655-MHz bands, providing $\alpha_3 = ~0.06\pm0.75$. The star Gaia~DR3~5966590596499646208 lies within the source; it is classified in SIMBAD only as a star, without spectral type. It is not a counterpart with ${Rel} \ge 0.8$, and no physical association with the radio source can be established. The spectral index is indicative of optically thin thermal emission.

\subsection{Composite sources}\label{sec:composite-sources}

There are four sources that we tagged as composite in the catalogue built from the GMRT observations, three discovered at 323~MHz and one at 608~MHz. Each one is presented below; their images are provided in the Appendix.

\paragraph{GMRT~J165216.9--410703.3.} This source presents four maxima, named, in increasing RA, M1, M2, M3 and M4 (see Fig.~\ref{figure-composites}).
It is positionally coincident with ASKAP sources: one at 887~MHz  (encompassing M1 and M2), two at 1367~MHz (one onto M1 and another onto M2) and one at 1655~MHz (onto M1), precluding any accurate spectral index determination.
A search for SIMBAD sources yielded no coincident astronomical objects. The total integrated flux density resulted in $S_{\rm 323MHz} = 34\pm2$~mJy.
 
\paragraph{GMRT~J165219.7--414947.2.} This is a composite source in the 608-MHz band and was included in Fig.~\ref{figure-composites} for completeness. The images at the rest of the bands show a discrete source. It was described in the previous subsection along with the 323-MHz source GMRT~J165219.7--414947.6.

\paragraph{GMRT~J165242.5--421422.4.} This source shows a more complex structure than the other composite sources and a counterpart in the 887~MHz image. Total flux densities are 
$S_{\rm 323MH} = 21.0\pm1.0$~mJy and $S_{\rm 887MHz} = 13.9\pm2.8$~mJy. There are no SIMBAD objects found overlapping the source extension.

\paragraph{GMRT~J165538.3--415047.0.} This 323~MHz source presents four maxima; in increasing RA, labelled as M1, M2, M3 and M4. The total flux density derived above the $3\sigma$ local contour is $S_{\rm 323MHz} = 16.0\pm1.0$~mJy. The whole composite source is also revealed in the ASKAP 887-MHz image, with  $S_{\rm 887MHz} = 45.5\pm3.7$~mJy. M1 and M3 are detected at 1367 and 1655~MHz. 
For the individual components, we obtained 
$S_{\rm 323MHz}^{\rm M1} = 1.5\pm0.4$~mJy; $S_{\rm 1367MHz}^{\rm M1} = 2.9\pm0.6$~mJy and $S_{\rm 1655MHz}^{\rm M1} = 3.2\pm0.8$~mJy; 
$S_{\rm 323MHz}^{\rm M3} = 3.9\pm0.6$~mJy; $S_{\rm 1367MHz}^{\rm M3} = 7.3\pm1.2$~mJy and $S_{\rm 1655MHz}^{\rm M3} = 1.6\pm0.4$~mJy; 
$S_{\rm 323MHz}^{\rm M4} = 5.2\pm0.7$~mJy.  
At the very position of this composite source, \citet{jayasinghe2019} reported a bubble at infrared wavelengths in the frame of a citizen science project, which in principle could be related to the composite radio source. Onto the north-west part of GMRT~J165538.3--415047.0, there is also a sub-millimeter source, HIGALBM~G343.6122+00.9607 \citep{elia2017}, but the superposition is marginal. The SCORPIO team reported $\alpha_{\rm SCORPIO}=-0.33\pm0.34$, over an area of $\sim 1'$ in size.

%%%%%%%%%%%%%%%%%%%%%%%%%%%%%%%%%%%%%%%%%%%%%%%%%%%%%%%%%%%%%%

\section{Discussion}\label{sec:disc}

\subsection{On the correlation of radio sources with YSOs}

Section~\ref{sec:results-ysos} showed that the likelihood-ratio analysis isolated three particularly robust radio–YSO associations in the Sco~OB1 field.   
These sources present the highest values of the reliability parameter, with $Rel=0.994$, $0.988$, and $0.782$, and therefore constitute the most promising cases for genuine low-frequency radio emission associated with young stellar objects in the surveyed region. For the rest of the eighteen YSOs, one showed $Rel=0.03$ and the rest showed $Rel < 0.001$.

The YSO associated with the radio source GMRT~J165742.5--420632.7, is the most secure case in our sample. In Table~\ref{tab:firstselected-yso}, this source is identified with SPICY~44797, a candidate YSO from the SPICY catalogue of \citet{Kuhn2021}. The SPICY catalogue is based on \textit{Spitzer}/IRAC photometry supplemented with near-infrared data, and its candidate YSOs are characterised through quantities such as infrared class, spectral index, local environment, and variability indicators. Thus, the positional coincidence found here links the GMRT radio source to an object that was independently selected on the basis of infrared-excess properties consistent with a young stellar source. In this context, the radio detection is naturally interpreted as being related to processes commonly found in YSOs, such as thermal free--free emission from ionised winds or jets, or non-thermal emission associated with magnetic activity.
From the Spitzer colours, $\alpha_{\rm IR}= -1.24$; \citet{Kuhn2021} tags SPICY~44797 as a flat SED YSO, in between Class I and II objects, for which $0.3 \leq \alpha < -0.3$. SPICY~44797 is detected also in the three ASKAP bands (see Table~\ref{tab:3yso-fluxes}). At cm frequencies, $\alpha_3 = 0.2\pm0.9$, also a flat behaviour.
 
The YSO associated with GMRT~J165416.3--415242.8, is linked in Table~\ref{tab:firstselected-yso} to 2MASS~J16541639$-$4152424 and is tagged as a CXOVVV object from \citet{Kuhn2017}. This is an important point, because the catalogue of \citet{Kuhn2017} represents a large and homogeneous census of 2148 probable members of NGC~6231 built from archival \textit{Chandra} observations, deep VVV near-infrared photometry, and public optical catalogues. Their catalogue provides, for each probable member, X-ray and infrared information together with inferred stellar properties and indicators of infrared excess. Therefore, the association of our radio source with a CXOVVV object gives stronger support to its interpretation as a bona fide pre-main-sequence member of the NGC~6231 population, rather than as a random field contaminant. The radio emission detected at metre wavelengths may then trace either magnetic activity or ionised circumstellar material in this young stellar system. It is also detected in the 608~MHz band, yielding $\alpha_2 = -1.62\pm0.29$.

The third case corresponds to the YSO identified as 
Gaia~DR3~5966556202410432128 \citep{mendigutia2022} that overlays the source GMRT~J165419.4--411931.9. This case appears less firmly characterised than the two previous cases, although its reliability remains significant. 
\citet{mendigutia2022} used Gaia astrometry and near-infrared photometry to identify cluster members in NGC~6231 in the context of disk-fraction studies. In that sense, the study suggests that the counterpart of GMRT~J165419.4--411931.9 is plausibly related to the young cluster population, but the current evidence is not as direct as in the SPICY and CXOVVV cases above. For this reason, Gaia~DR3~5966556202410432128 should be regarded as a promising but less secure radio–YSO association pending confirmation from higher-resolution or multi-frequency observations. GMRT~J165419.4--411931.9 is the only radio source detected exclusively at 323 MHz, unlike the other two high-$Rel$ counterparts.

\begin{figure}[h!]
\centering
\includegraphics[width=8cm]{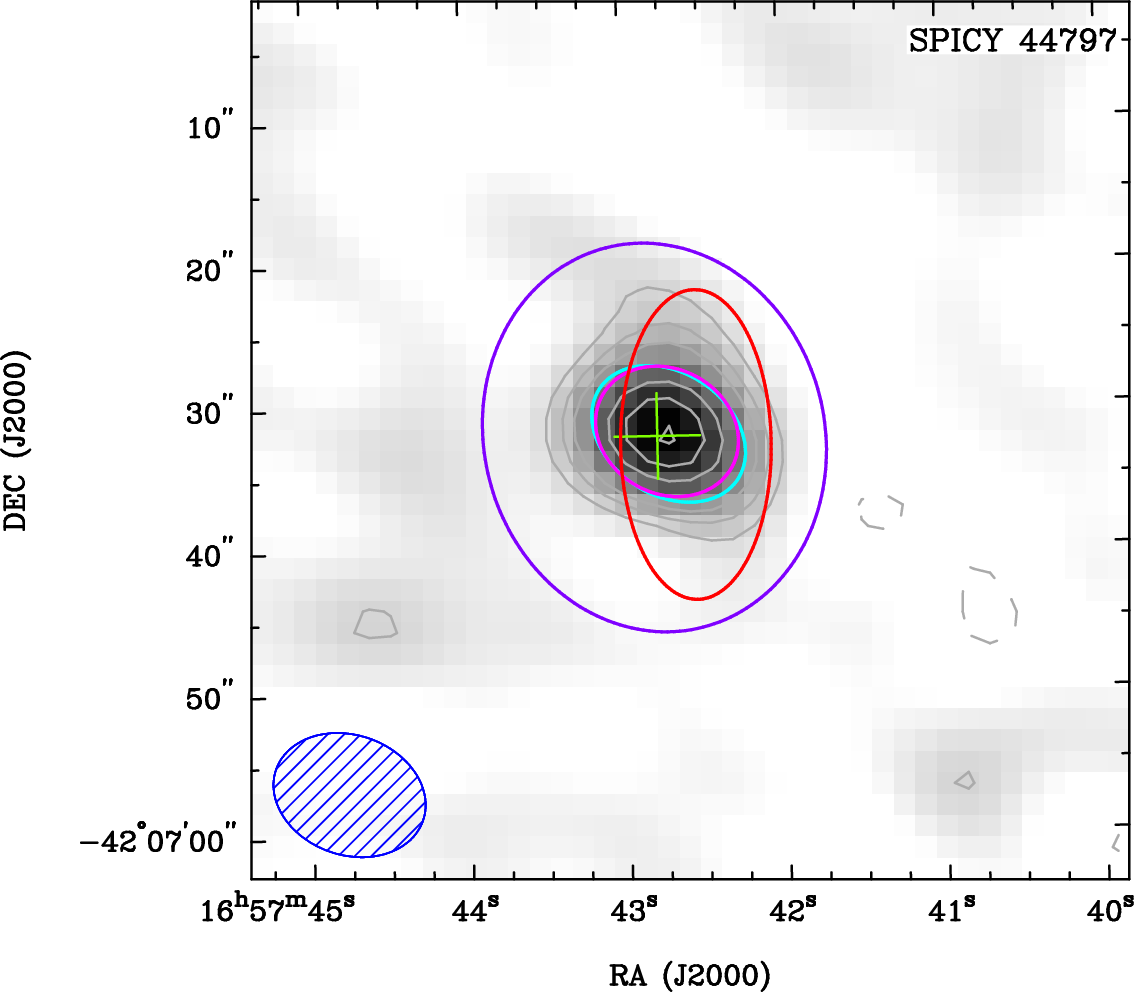}
       \caption{Continuum emission at 1655~MHz positionally coincident with the YSO SPICY~44797 (green cross). Grey scale of [--0.1, 3]~mJy~beam$^{-1}$; contour levels, in grey, at --0.5, 0.4, 0.7, 1, 2, 2.5 and 3~mJy~beam$^{-1}$. The ellipses represent the Gaussian fit of all radio sources detected, at 323~MHz (red), 887~MHz (violet), 1367~MHz (cyan) and 1665~MHz (magenta). The synthesised beam is shown in the bottom left corner.}
          \label{spicy-at-radiobands}
 \end{figure}

Table~~\ref{tab:3yso-fluxes} shows the flux densities of the radio sources at the position 
of the three YSOs with higher $Rel$. The non-detections lead to upper limits of the order of 3 times the nominal rms at each band, which are listed in Table~\ref{table:imagesinfo}.
The radio sources linked to the three discussed YSOs are (almost) discrete, filling at most 110\% of the synthesised beam. Figure~\ref{spicy-at-radiobands} displays the radio emission around SPICY~44797. 
SPICY~44797 and 2MASS~J16541639$-$4152424 have no measured distance, and  the one of Gaia~DR3~5966556202410432128 agrees with that of NGC~6231. If we assume the three objects are members of the cluster, the radio luminosity at 323~MHz released by the sources is in the range $3 -4.5 \times 10^{27}$~erg~s$^{-1}$. These values are typical of massive young stellar objects \citep[see][and references therein]{ainsworth2016,Anglada2018,kavak2021}.

%_____________________________________________________________
%                images of SPICY at radio bands
%-------------------------------------------------------------
 
%____________________________________ 
%   Stellar-psr-nova correlations and fluxes
%------------------------------------- 
\begin{table}[h!]
\caption{Flux densities of the radio sources in the position of the YSOs from Table~\ref{tab:LR-yso}.}
\label{tab:3yso-fluxes}  
\centering        
\begin{tabular}{l r r}     
\hline\hline      
YSO SIMBAD name &  Band  & Flux density \\
                &  [MHz] &    [mJy]  \\
\hline
SPICY~44797     &  323   & 4.15$\pm$0.22 \\
                &  887   & 3.66$\pm$1.12 \\
                & 1367   & 3.04$\pm$0.42 \\
                & 1655   & 3.05$\pm$0.34 \\
2MASS J16541639–4152424       & 323 &  2.56$\pm$0.37 \\
                              & 608$^a$ &  0.92$\pm$0.10 \\
Gaia DR 35966556202410432128  & 323 & 3.39$\pm$0.44  \\
\hline                                  
\end{tabular}
\tablefoot{$a$: This value was derived from the image with the same synthesised beam as that of the 323~MHz band. The other YSOs were out of the 608~MHz FoV.}
\end{table}

Overall, the literature support is stronger for SPICY~44797 and 2MASS~J16541639$-$4152424 since both are tied to catalogues specifically designed to identify young stellar populations through infrared-excess and/or X-ray plus near-infrared criteria. The case of Gaia DR3~5966556202410432128 remains suggestive and is consistent with cluster membership, but it would benefit from additional observational confirmation. 

Radio emission from YSOs at low frequencies has been studied in only a handful of cases. Thermal free-free emission from ionised jets dominates at centimetre wavelengths, with spectral indices typically in the 
range $-0.1 \lesssim \alpha \lesssim 1$ and radio 
luminosities empirically correlated with both the bolometric luminosity and the outflow momentum rate of the driving source \citep{Anglada2018}. At sub-gigahertz frequencies, non-thermal synchrotron emission from relativistic electrons accelerated at jet shocks can become significant, as demonstrated by the detection of a bow shock in the DG Tau jet 
at 325~MHz and 610~MHz with $\alpha \approx -0.9$
\citep{ainsworth2014}. Systematic surveys at these frequencies yield consistently low YSO detection rates: \citet{ainsworth2016} found no additional YSO detections beyond their primary targets in a GMRT survey of the Taurus Molecular Cloud at 323 and 608 MHz, attributing this to the weakness of the radio flux densities, intrinsic variability, and the spectral decline of thermal emission towards lower frequencies. The three statistically secure radio–YSO associations identified here from a field of over 3000 candidates are thus consistent with this general picture, and comparable in number to the detections reported in analogous low-frequency surveys of star-forming regions.

\subsection{On the detected WR and early-type stars}

The presumably single star WR~78 has been observed from 323~MHz to 8.64~GHz, and several detections are provided in the literature. However, these were achieved using very different instruments, most with very low signal-to-noise ratios, some at the same band but at different epochs, yielding different results. These facts precluded any serious spectral analysis.

A similar situation is met for the binary system of WR~79, for which orbital phase flux variations can further complicate the interpretation of the measured flux densities.

The general results on early-type stars and systems show that they are detected in the higher frequency bands analysed in this work. Upper limits at lower frequencies show that their flux densities are weaker. This can be expected for single stars with thermal winds, and for systems with components close enough to bury the non-thermal emission of a putative wind collision region inside the thermal wind of the primary.

\subsection{On the detected pulsars}

The detection of the six pulsars took place at very different frequencies. Some were detected in only one band (at the lowest and the highest frequencies), while others were detected in up to four bands. In all cases, the detection along the  bands is consistent with non-thermal emission, as expected.
For PSR~J1654--4140, the flux densities decreased from 323~MHz to 1665~MHz, indication that the turnover will be at a frequency lower than 323~MHz. This would imply that it is not a young pulsar, which are characterised to peak around the GHz.
No pulsar wind nebula was detected.

\subsection{On the variability of 323-MHz  catalogued sources}

We used the PyBDSF tool to search for sources in the 323~MHz images from each of the three observation days, employing the identical criteria that were applied during the catalogue construction process (see Sect. \ref{sec:catalogbuilding}). 
Following the meticulous examination of the resulting sources and the subsequent elimination of any sources that did not conform to the required specifications, we overlapped the sources found on the three days. 
Subsequently, we evaluated the positional agreement among the fitted Gaussians, and identified the cases where the source was detected over the three days, which then constituted the working sample of 134 sources. The searching area was that of the 323~MHz FoV, of 2.7~deg$^2$.

It is important to acknowledge that the images captured over the course of three days are not anticipated to possess equivalent rms, consequently resulting in flux density error values that bear a similarity. In addition to variability, the atmosphere and the observation instrumental parameters do not necessarily have to be or perform identically on every single night. Indeed, as evidenced by the images, a (slight) discrepancy in the local rms values is present here and there. In order to incorporate the effect of flux density error ($\sigma$) on the measurements in the variability assessment, we used a Z-score. This methodology facilitates the calculation of the flux density discrepancy between any two specified days, $i$ and $j$, subsequently normalising it to the quadratic sum of the individual errors in the flux densities \citep{tasseroul2026}. The method tests the extent to which the observed difference in flux densities between images from data collected over two days could be attributed to errors in flux density measurement.

Let us define a variable $Z$ such as
\begin{equation}
Z = \frac{|S_i - S_j|}{\sqrt{(\sigma_i)^2 + (\sigma_j)^2}},
\label{eq-zvalue}
\end{equation}

\noindent where the subscripts $i$ and $j$ run through the three possible combinations of observing days. The absolute value on the numerator was included because in this calculations we were interested only in the variation, regardless its sign.

We considered three different cases for Z:
\begin{itemize}
    \item $Z \leq 1$: the flux density difference between data from days $i$ and $j$ is negligible, or of the order of their errors. Consequently, the sources in this group are considered non-variable.
    \item $Z \geq 5$: The sources that fulfill this inequality are considered to be putative variables. The flux density discrepancy between pairs of days is five times or more significant than the nominal error.
    \item $1 < Z < 5$: the variability of a source for which this interval is verified is considered as doubtful.
\end{itemize}

In the adoption of the Z that limits the division between putative and doubtful variability, we used the equivalent value of 5~sigma-level, as set when executing the PyBDSF routine for source detection. Table~\ref{table:band3variability} lists the sources that showed $Z \geq 5$ at least in the comparison of one pair of days, and the maximum flux-density ratio between a pair of days, $Max(S_i/S_j)$. Three of them have been identified as non-thermal sources, after the correlation with positionally coincident objects found through the search of the SIMBAD database; see Sect.\,\ref{othersimbadsources}.

Table~\ref{table:band3variability} lists 17 323-MHz sources. 
If we use $Z \geq 3$ instead of 5 as the limiting case, we obtain 33 cases with indication of variability.
The proximity of the celestial field under consideration to the Galactic plane ($b_{\rm centre} = 1.2\deg$), precluded a discrimination between Galactic and extragalactic origin of the variable sources, as has been attempted in other studies \citep[e.g.][]{sarbadhicary2021}.

%___________________________________________________
%       Possible variable sources in Band 3 
%----------------------------------------------------
\begin{table}[h!]
\caption{Sources with indication of inter-day flux density variability in the 323-MHz band.}
\label{table:band3variability}  
\centering        
\begin{tabular}{l r r r r r}      
\hline\hline    
ID [GMRT + ] & \multicolumn{3}{c}{$Z$ score} & $Max$ \\ %12Aug ID & 18Aug ID & 19Aug ID & ; b3 ID
 & 12--18 &  18--19 &   12--19 & ($S_i/S_j$) \\ 
\hline 
J165058.2--415227.3  &  21.4   & 21.7   &  0.1 &  5.93 \\  
J165058.9--415103.5  &  20.0   & 22.3   &  1.3 &  6.46 \\ 
J165116.0--412047.6  &   1.9   &  3.5   &  6.8 &  2.38 \\  
J165120.3--423853.0  &  22.2   & 29.4   &  8.6 &  2.97 \\ 
J165122.3--423859.5  &  31.1   & 28.7   &  3.7 &  4.13 \\  
J165219.7--414947.6$^a$ & 25.5 &  9.0   & 33.4 &  1.09 \\  
J165247.9--422025.8  &   5.3   &  1.1   &  4.5 &  1.15 \\  
J165307.8--422804.2  &   5.3   &  2.2   &  3.5 &  1.21 \\  
J165334.4--423039.0  &  89.3   & 17.4   & 48.0 &  1.13 \\  
J165359.4--422020.9  &  19.9   &  8.4   &  9.9 &  1.12 \\  
J165450.9--420547.5  &  12.6   &  5.2   &  7.7 &  1.18 \\  
J165527.3--422047.5  &   6.6   &  4.3   &  2.9 &  1.21 \\  
J165547.5--412404.1  &   6.3   &  0.7   &  4.3 &  4.60 \\  
J165601.7--422003.7$^a$ & 15.6 & 15.1   &  0.8 &  1.14 \\  
J165605.9--420550.4  &   4.2   &  0.6   &  5.6 &  1.60 \\  
J165628.5--420215.8  &   4.9   &  5.3   &  0.0 &  1.29 \\  
\hline                                  
\end{tabular}
\tablefoot{$Z$ score values were computed from flux densities measured in two observing dates (see text): 12--18 stands for 2022 Aug 12 and 18, 18--19 stands for 2022 Aug 18 and 19, and 12--19 stands for 2022 Aug 12 and 19. $a$: NT source (see Table\,\ref{tab:counterparts-nature}). }
\end{table}

\subsection{On the distribution of spectral indices of GMRT sources}

\begin{figure}[h!]
 \centering
    \includegraphics[width=8cm]{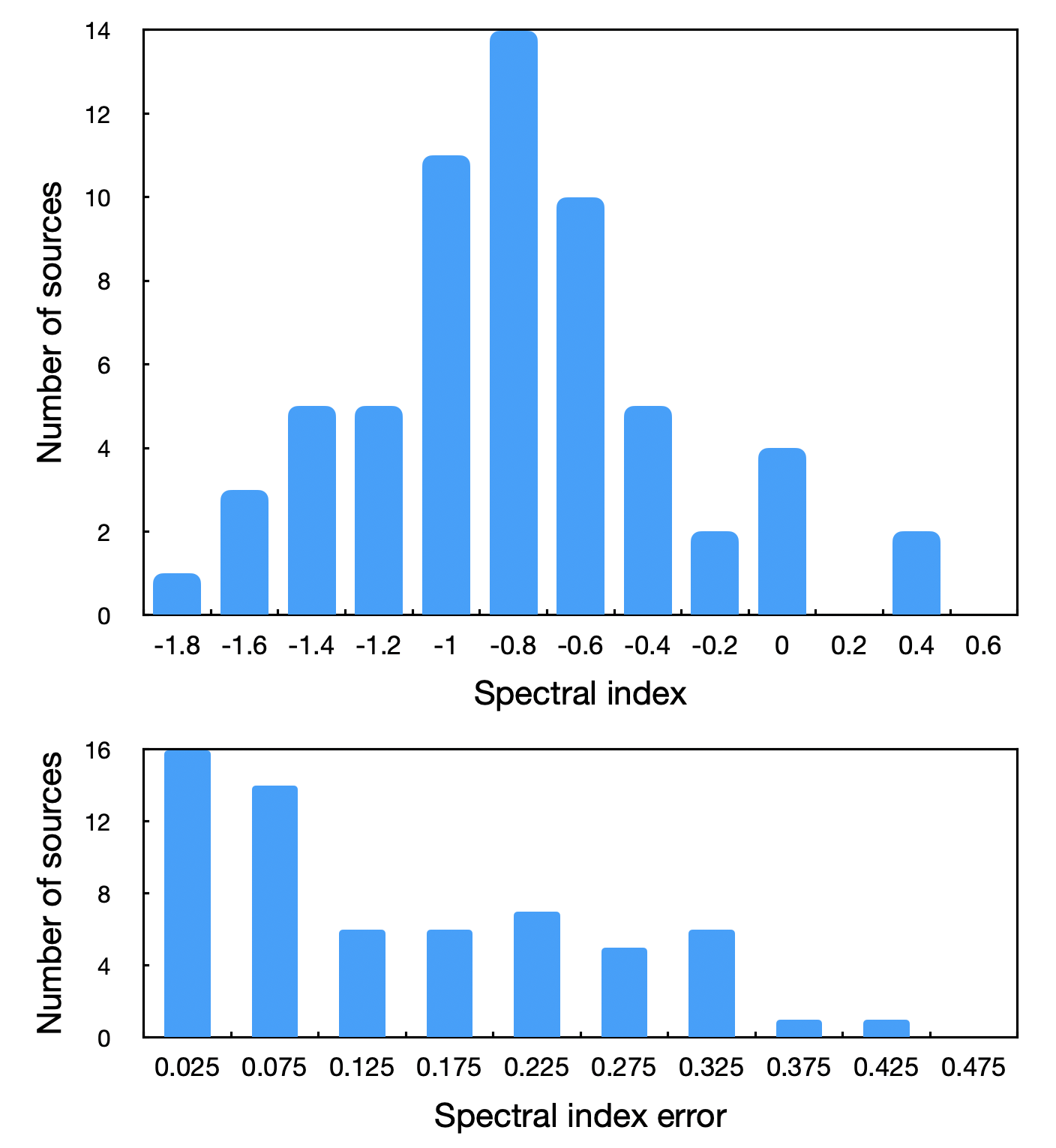}
     \caption{Histograms of the spectral index values (top panel) and their error (bottom panel) of the 62 sources detected both at the images from 323-MHz data and from 608-MHz data, built setting the same synthesised beam. }
 \label{fig-histogramspixesgmrt}
 \end{figure}

{With the aim of characterising} the sources of the catalogue, we made use of the image at 608~MHz built with the same synthesised beam as the one at full resolution at 323~MHz. We ran the PyBDSF tool to retrieve radio sources with a signal-to-noise ratio greater than 5~rms. Following a thorough examination of the goodness of the fits, we sought to identify positional coincidence between radio sources at 323~MHz and 608~MHz, ultimately identifying {62 cases}. We computed the spectral indices and present the results in Table~\ref{table:spectralindices}. 
Figure~\ref{fig-histogramspixesgmrt} illustrates the distribution of the values obtained for $\alpha$ and its error. Spectral index values run from --1.9 to +0.4. They peak at --0.8. 

In general, one would expect extragalactic sources to be distributed reasonably uniformly along all lines of sight.  
Yet the galactic plane — and thus Sco~OB1 — is characterised by the highest density of galactic sources. The combined effects of these factors makes the analysis of the provenance of the emitting sources in the region under study extremely complex. As an initial hypothesis, one can assume that the high-latitude fields are devoid of Galactic sources.
The extensive sky coverage of the RACS survey, up to ${\rm Dec} = +49^\circ$, allowed us to carry out the following experiment: determining the spectral indices of sources in two regions of the sky—one coinciding with the GMRT observations (galactic-plane field or GPF), and the other at a very high galactic latitude (high-latitude field or HLF). We present the details of the procedure in Appendix~\ref{spectralindexanalysis}. 

We note that the spectral index is an indicator of the emitting process and not uniquely of the nature of astrophysical objects. In this case, radio-emitting extragalactic sources are typically AGNs and radio galaxies, well known to be synchrotron emitters with a potentially wide range of indices, depending on the properties of the populations of relativistic electrons, with sometimes significantly steeper spectra due to efficient cooling, which steepens the electron energy distribution \citep{CalistroRivera2017,Dabhade2020}. In the Galactic framework, synchrotron emission can be produced, for example, in pulsar wind nebulae and supernova remnants. 

\begin{figure}[h!]
 \centering
    \includegraphics[width=9cm]{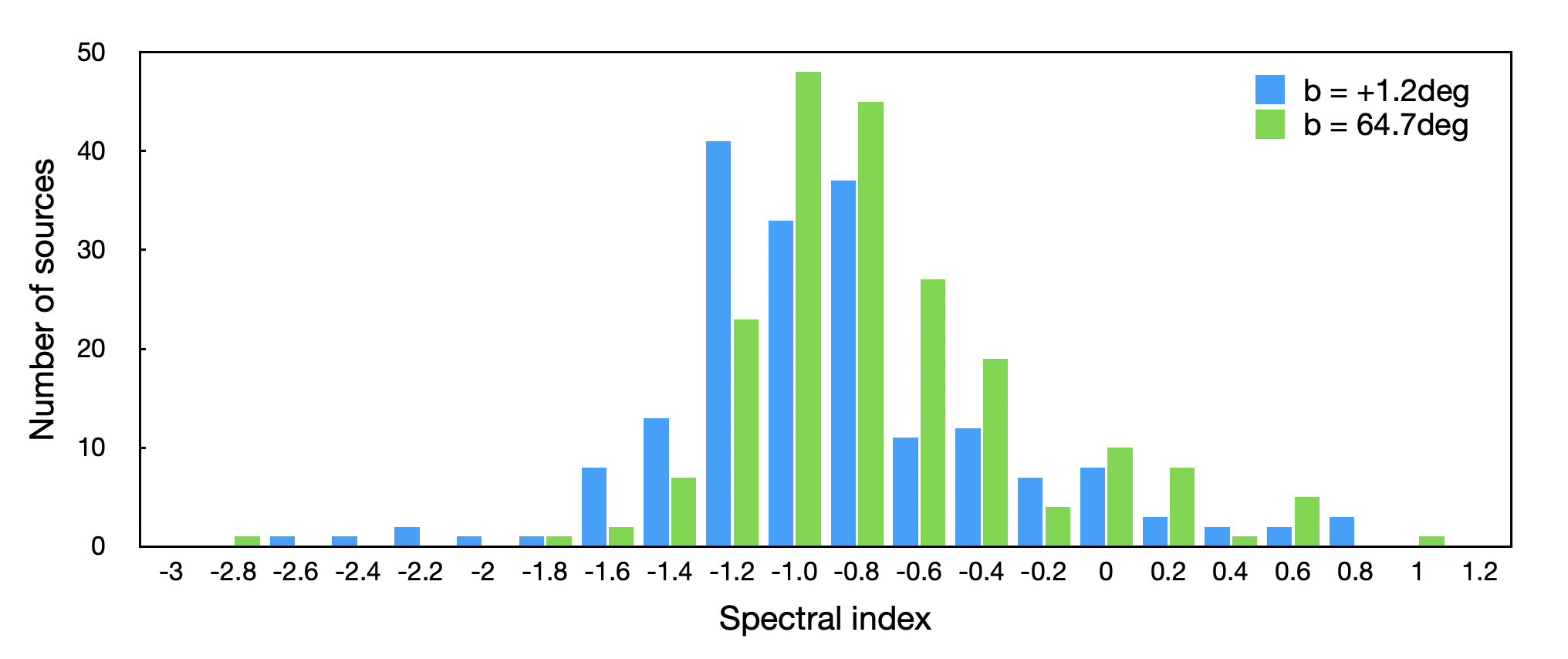}  
    \caption{Comparative histograms of the spectral index values derived from RACS-low and -mid cutouts, for sources at $b=+1.2$~deg and at $b=+64.7$~deg, for which $\alpha_{\rm error}\leq 0.5$. }
 \label{fig:alphagmrt-racsbothlats}
 \end{figure}

Figure~\ref{fig:alphagmrt-racsbothlats} shows the comparative distribution of the spectral indices derived for galactic latitudes $b=1.2^\circ$ and $b=64.7^\circ$, using the RACS images  at 887.5~MHz and 1367.5~MHz. 
The number of sources depicted is 186 on the galactic plane and 207 at high latitude (a $10\%$ difference). Among the notable features, the GPF presents two maxima, $\alpha=-1.2$ and $\alpha=-0.8$, while the HLF sources peak at $\alpha=-1.0$. The GPF spectral indices cover practically all range from $-2.7$ to $+1.0$, but the HLF ones are mostly piled up from $-1.8$ to $+0.8$. Framed by our working hypothesis, the higher negative values at GPF could suggest that they may correspond to galactic sources. In the same line, the higher positive HLF values may represent extragalactic sources. 
One of the few types of sources that could display very negative spectral indices (in particular, between $-2.7$ and $-1.9$), is galactic pulsars \citep[e.g.][]{mcewen2020}. 
The distribution of positive spectral indices at high latitudes up to $+1$ is more difficult to interpret since they are characteristic, for instance, of optically thick thermal plasma (e.g. stellar winds, compact HII regions) or partially thick thermal free-free emission and thermal jets of star-forming regions \citep[e.g.][]{guzman2010}.
 
We emphasise that the former statements must be taken with extreme caution since both the sample size is relatively small and the calculations included limiting factors. Examples of factors that can blur the results are the different local rms values derived by the PyBDSF pipeline, the cutoff of $\alpha_{\rm error} \leq 0.5$ that we applied (see Appendix~\ref{spectralindexanalysis}), differences in the $uv$-ranges of RACS-low and -mid cutouts, ill-imaged extended emission and/or slightly resolved strong sources that yield to inaccuracies in flux density determinations, etc.

%___________________________________________________ 
%  Histograms of spix and error for GMRT sources at two bands
%------------------------------------------------- 

%___________________________________________________ 
%  comparative histograms of RACS spixes at low and high lat from RACS
%------------------------------------------------- 

%%%%%%%%%%%%%%%%%%%%%%%%%%%%%%%%%%%%%%%%%%%%%%%%%%%%%%%%%%%%%%
\section{Conclusions}\label{sec:concl}

The stellar association Sco~OB1 was imaged with high angular resolution in bands centred at 323 MHz and 608 MHz using the GMRT.  Alongside public images at 887.5, 1367.5 and 1655.5 MHz, we conducted a study to identify and analyse the radio sources present. This enabled us to draw the following conclusions.

\begin{itemize}

\item We present the first catalogue of radio sources that have been observed towards Sco~OB1 with the GMRT at the frequencies of 323 MHz and 608~MHz, over areas of 2.7 and 0.7~deg$^2$, respectively. The list includes the  sources in the field of view centred in the cluster NGC 6231. The catalogue contains 274 sources at 323 MHz and 97 at 608 MHz, of which 233 and 80, respectively, have no counterparts in the SIMBAD database. 

\item The correlation between radio sources and stellar objects led to the discovery of three possible massive young stellar objects with radio emission in the megahertz range. Two of these sources exhibit indications of non-thermal emission, as evidenced by the detection at more than one band. Overall, the low number of YSO detections could be explained by a dominance of thermal emitters, which are expected to be much fainter in 323~MHz and 608~MHz in particular. The three YSOs hereby outlined therefore emerge as ideal candidates for follow-up studies aimed at characterising the nature of low-frequency radio emission from YSOs in the Sco~OB1 region. 

\item The present study reports initial detections of the so far single star WR~78 at 1.4~MHz and 1.7~MHz with hints of non-thermal emission, together with  upper limits of detection at MHz frequencies for the  early-type stars in systems WR~79 and HD~152246, which are detected at 1655~MHz. We also provide the upper limits related to the non-detection of more than 50 additional early-type stars in the field. 

\item Six out of nine pulsars were detected, five of them in more than one band. A preliminary analysis of the flux densities yielded non-thermal spectral indices. One of the pulsars shows indications of a turnover below 323~MHz. 

\item The object IGR J16558–4150 is the sole gamma-ray source to have been identified in the region under study, as per the SIMBAD database. Radio emission inside the circle encompassing its location was measured at 887.5~MHz. When combined with the flux density measured by the SCORPIO1 project, a spectral index of $-1.05\pm0.28$ was found, which encourages new observations to study the source nature.

\item  {Of the 62 sources detected at both 323 MHz and 608 MHz, a peak in the spectral index close to $-0.8$ was observed, indicating predominant non-thermal emission. This finding is consistent with the outcome of similar studies targeting star-rich regions. A comparative study of spectral indices at low and high latitudes revealed differences that allowed to hypothesise about the origin of emissions, such as those from pulsars. The results support the usefulness  of straightforward analyses in identifying Galactic populations against extragalactic backgrounds.}

\item We compared the flux densities of 134 sources that were detected on three occasions over seven days at the 323~MHz band. The analysis of inter-day flux density variability yielded 17 (13\%) putative variable sources for which the flux density difference between pairs of days is above 5$\sigma$. This number increases to 33 (25\%) in the case of a $\geq$ 3$\sigma$ difference.

\end{itemize}

The results of this study emphasise the important outcome of dedicated large field of view radio observations of OB associations and open clusters. As already demonstrated by similar studies, this has the potential to provide a wealth of results on stellar objects across various evolutionary stages at a rather modest telescope time cost. In particular, the multi-band and multi-epoch dimensions turn out to be especially important for investigating the nature of detected radio sources.

A key finding of this study is that the majority of stellar radio sources remain undetected at sub-mJy flux densities. These results reveal the limitations of current radio surveys in probing stellar populations and underscore the need for more sensitivity facilities  to fully exploit the potential of this observational strategy.

%%%%%%%%%%%%%%%%%%%%%%%%%%%%%%%%%%%%%%%%%%%%%%%%%%%%%%%%%%%%%%
\begin{acknowledgements}
The authors would like to express their gratitude to the referee for the constructive comments that contributed to enhancing the quality of the manuscript. We also thank Ramananda Santra from the National Centre for Radio Astrophysics, India, for help and fruitful discussions related to GMRT data reduction.  PB, JMP and BM acknowledge financial support from projects PID2022-136828NB-C41, and PID2025-168247NB-C41 funded by the Spanish MCIN/AEI/10.13039/501100011033.
JMP acknowledges support through the Unit of Excellence María de Maeztu awards to the Institute of Cosmos Sciences (CEX2024-001451-M). BM acknowledges financial support from an Advanced Grant from the European Research Council under the European Union’s Horizon 2020 research and innovation programme (’EuroFlash’; Grant agreement No. 101098079). 
AS is supported by the China Postdoctoral Science Foundation through the grant No. 2026M793499.
PB acknowledges support from the IT sector at IAR.
This research has made use of the SIMBAD database, the VizieR catalogue access tool, CDS, Strasbourg Astronomical Observatory, France and data obtained from Inyarrimanha Ilgari Bundara, the CSIRO Murchison Radio-astronomy Observatory. We acknowledge the Wajarri Yamaji People as the Traditional Owners and native title holders of the Observatory site. CSIRO’s ASKAP radio telescope is part of the ATNF (\url{https://ror.org/05qajvd42}). Operation of ASKAP is funded by the Australian Government (AG) with support from the National Collaborative Research Infrastructure Strategy. ASKAP uses the resources of the Pawsey Supercomputing Research Centre. Establishment of ASKAP, Inyarrimanha Ilgari Bundara, the CSIRO MRO and the Pawsey Supercomputing Research Centre are initiatives of the AG, with support from the Government of WA and the Science and Industry Endowment Fund.
This research is part of the PANTERA-Stars collaboration, an initiative aimed at fostering research activities on the topic of particle acceleration associated with stellar sources\footnote{\url{https://www.astro.uliege.be/~debecker/pantera}}.
\end{acknowledgements}

\bibliographystyle{aa}  
\bibliography{mybibliography}  

%%%%%%%%%%%%%%%%%%%%%%%%%%%%%%%%%%%%%%%%%%%%%%%%%%%%%%%%%%%%%%%
% Appendices must be placed after   \end{thebibliography}
% They will be placed automatically on a new page.
% Please note that we have included the references below in
% order to compile the document, but we ask you to:

%%%%%%%%%%%%%%%%%%%%%%%%%%%%%%%%%%%%%%%%%%%%%%%%%%%%%%%%%%%%%%%
\begin{appendix}\label{sec:appendix}

%\onecolumn

\section{The Likelihood Ratio method}
\label{sec:lrmethod}

The Likelihood Ratio (L-R) method, originally introduced by \citet{Sutherland1992}, has been widely used for source cross-identification across different wavebands (e.g. \citealt{Gruppioni1999,Ciliegi2005}). It is a positional information-based technique that we used to assess the association between the radio sources of the catalogue compiled in this work (at 323~MHz and 608~MHz, hereafter 323/608-catalogue sources or simply 323/608 sources) and different types of sources retrieved from the SIMBAD database and other catalogues consulted through the major astronomical service Vizier (hereafter other-catalogue sources or simply other sources). We present the method in detail below (see also Sect.~\ref{sec:results-ysos}). 

For each 323/608 source and each other source at angular separation $r$, the likelihood ratio is defined as 
$LR(r) = {f(r)}/{\rho}$,
where $f(r)$ is the probability density of finding the true counterpart at separation $r$, and $\rho$ is the local surface density of unrelated other-catalogue source (in arcsec$^{-2}$), estimated independently around each 323/608 source. {The surface density can be calculated by counting the number of other-catalogue source in its catalogue located inside a region of given radius centred on the 323/608 source position:  
for $N$ sources in a circular area of radius $r$, the other-catalogue source density can be  expressed as $N/(\pi r^2)$.} 
High values of $LR$ indicate that a given association is more likely to be physical than spurious, while low $LR$ values correspond to chance alignments.

Assuming independent Gaussian positional uncertainties for the 323/608 sources and the other sources, the positional probability density is modelled as a two-dimensional Gaussian, 
$f(r) = ({2\pi\sigma^2})^{-1}
\exp\,(-{r^2}/{2\sigma^2})$,
where the combined positional uncertainty $\sigma$ is obtained as the quadratic sum of the 323/608-catalog and the other-catalogue source uncertainties in right ascension and declination.

When multiple other-catalogue sources are found around the same 323/608 source, the likelihood ratio alone is insufficient to identify the most probable counterpart. We therefore computed the reliability $Rel_i$ of each other-catalogue source $i$, defined as the posterior probability that source $i$ is the true counterpart,
$Rel_i = {LR_i}/{\sum_j LR_j + (1 - Q)}$,
where the sum runs over all other-catalogue source $j$ associated with the same 323/608 source, and $Q$ is the fraction of 323/608 sources expected to possess a genuine other-catalogue counterpart \citep{Sutherland1992}. The parameter $Q$ acts as a prior on the presence of a true counterpart and depends especially on the completeness of the other-catalogue (within a 10 arcminute radius). To avoid an arbitrary choice, we estimated $Q$ self-consistently from the data by enforcing that the expected number of true associations equals $Q$ times the total number of radio sources,
$Q\,N_{\mathrm{radio}} =
\sum_k [ {\sum_j LR_{kj}} /{\sum_j (LR_{kj} + 1 - Q)}]$, 
where the outer sum runs over all 323/608 source $k$, while the inner ones cover the counterparts of a given 323/608 source. This equation can be solved numerically to obtain a data-driven estimate $\hat{Q}$.

\section{Information on the analysis of the nature of the GMRT catalogue sources}
\label{app:nature}

\subsection{Search for counterparts in public catalogues}
\label{app:B1}

For each source of the 323-MHz and 608-MHz GMRT catalogues we retrieved from VizieR \citep{ochsenbein2000} the entries of 17 catalogues, whose identifiers were individually verified. We gave priority to radio catalogues between 139 MHz and 3.1 GHz, followed by infrared, optical and X-ray catalogues. Fourteen of them returned matches and are listed in Table~\ref{tab:LR-catalogs}. The remaining three (NVSS, SUMSS and GLEAM-X DR2) returned no matches in either band, for any of the search-radius criteria we tested, because the studied region lies outside their coverage.

To avoid biasing the local density of objects at the edges of the images, for each catalogue we retrieved all the objects within a circle centred on the GMRT pointing centre (RA = $16^{\rm h}53^{\rm m}48.70^{\rm s}$, Dec =  $-41^\circ53'18.0''$), with a radius of $65.6'$ for the 323-MHz band and $47.6'$ for the 608-MHz band. These radii correspond to the radius of the image plus a margin of $10'$.

We analysed the entries at 323~MHz and 608~MHz, considering the components of composite sources separately. The input lists contain, for each entry, the position and its uncertainty in right ascension and declination. For the catalogues that do not provide individual positional uncertainties we adopted typical values (VVV $0.1''$; XMM-Newton $1.5''$; SCORPIO1, SMGPS, RACS-mid and RACS-high $1.0''$; SCORPIO-II $1.5''$), with a minimum of $0.3''$ in all cases.

\subsection{Reliability from the likelihood ratio}
\label{app:B2}

\begin{table*}[t!]
\tiny{
\caption{Databases used for cross-match and the Likelihood ratio method.}  
\label{tab:LR-catalogs} 
\centering       
%\scriptsize
\begin{tabular}{l l l l r r}   
\hline\hline               
ID & Catalog name & Ref. & Spectral range & \multicolumn{2}{c}{Number of sources}\\
   &          &      &                &  323~MHz  &  608~MHz   \\    
\hline                      
I & TIFR GMRT Sky Survey (TGSS) & (1) & 139--156\,MHz & 20 & 6 \\
II & GaLactic and Extragalactic All-sky MWA Survey (GLEAM) & (2) & 284.8--315.5\,MHz & 2 & 1 \\
III & Rapid ASKAP Continuum Survey-low (RACS-low) & (3) & 743.5--1031.5\,MHz & 106 & 21 \\
IV & SARAO MeerKAT Galactic Plane Survey (SMGPS) & (4) & 908--1656\,MHz & 192 & 92 \\
V & Rapid ASKAP Continuum Survey-mid (RACS-mid) & (5) & 1285.5--1439.5\,MHz & 187 & 56 \\
VI & Rapid ASKAP Continuum Survey-high (RACS-high) & (6) & 1511.5--1799.5\,MHz & 172 & 53 \\
VII & Stellar Continuum Originating from Radio Physics In Our galaxy (SCORPIO1) & (7) & 1.4--3.1\,GHz & 154 & 84 \\
VIII & SCORPIO-II & (8) & 1.4--3.1\,GHz & 148 & 70 \\
IX & Gaia DR3 & (9) & 330--1050\,nm & 18 & 2 \\
X & Vista Variables in the Via Lactea (VVV) & (10) & 0.88--2.15\,$\mu$m & 225 & 80 \\
XI & 2 Micron All Sky Survey (2MASS) & (11) & 1.2--2.2\,$\mu$m & 16 & 3 \\
XII & AllWISE Source Catalog & (12) & 2.8--26.0\,$\mu$m & 8 & 2 \\
XIII & Chandra Source Catalog (CSC) 2.1 & (13) & 0.1--10\,keV & 4 & 2 \\
XIV & 4XMM-Newton Serendipitous Source Catalog (4XMM-DR13) & (14) & 0.2--12\,keV & 2 & 1 \\  
\hline      
\end{tabular}
\tablefoot{The tag Number of sources represents the number of sources with $Rel \geq 0.8$ that overlap a 323-MHz or a 608-MHz source.}
\tablebib{ 
(1)~\citet{intema2017}; (2)~\citet{gleamduchesne2025}; (3)~\citet{racslowhale2021}; (4)~\citet{goedhartsmgps2024}; (5)~\citet{racsmidduchesne2024};   (6)~\citet{racshighduchesne2025}; (7) \citet{umana2015}; (8) \citet{cavallaro2018};  (9) \citet{dr3gaiacoll2023}; (10) \citet{minniti2023vvvdr4}; (11) \citet{2MASS2003}; (12) \citet{allwiseCat}; (13) \citet{evans2024}; (14) \citet{webbXMM2020}.
}}
\end{table*}

The reliability ($Rel$) of each candidate was computed with the likelihood-ratio method described in Appendix~\ref{sec:lrmethod}, applied to each of the catalogues in Table~\ref{tab:LR-catalogs}. For each radio source, the local surface density $\rho$ of the catalogue was estimated from all the objects within a circle of $10'$ radius centred on the source. The objects within $10''$ of the radio source were considered as candidates. VVV is by far the densest of the catalogues used (typical local density $\rho \approx 0.08\,{\rm arcsec}^{-2}$, about 5--10 times higher than Gaia DR3 or 2MASS), so its candidates are more likely to be chance alignments than those of the other catalogues. For each source and catalogue we kept the candidates with ${Rel} \ge 0.1$.

We considered as counterparts the associations with ${Rel} \ge 0.8$. 
We obtain 1254 source--counterpart pairs for  the 323-MHz entries, {and 473 pairs for the 608-MHz entries}. No source has two candidates with ${Rel} \ge 0.8$ in the same catalogue. The numbers in Table~\ref{tab:LR-catalogs} correspond to source--counterpart pairs and not to distinct objects, since one object of a catalogue may be associated with more than one GMRT source.

\subsection{Radio and non-radio counterparts}
\label{app:B3}

Most of the associations are detections in other radio catalogues: 981 of the 1254 pairs at 323~MHz and 383 of the 473 at 608~MHz. They confirm that the sources are real, but give no information on their nature. The non-radio counterparts (VVV, 2MASS, AllWISE, Gaia DR3, Chandra and XMM-Newton) amount to 273 pairs at 323~MHz and 90 at 608~MHz, corresponding to 322 distinct objects. Considering the entries of both bands (315 distinct entries, 67 of which appear in both {matched by position within $6''$}), 311 have at least one counterpart with ${Rel} \ge 0.8$ and 4 have none, and 268 have at least one non-radio counterpart. A positional coincidence is not, by itself, an identification.

\subsection{Search for the nature of the counterparts}
\label{app:B4}

The search was restricted to the counterparts with ${Rel} \ge 0.8$. (i)~SIMBAD \citep{simbad2000} was queried within $3''$ of each counterpart. (ii)~The non-radio counterparts were searched for in the catalogues of Gaia DR3 variability, of YSO candidates, of Hi-GAL clumps, of WISE H\,{\sc ii} regions, of WISE AGN candidates and of quasars, and in the NED references of each catalogue. (iii)~SIMBAD was also queried around each radio source, within a radius of $\max(D_{\rm maj}/2,\,5'')$, where $D_{\rm maj}$ is the deconvolved major axis of the source, and NED was queried for the entries without a non-radio counterpart. SIMBAD objects found in this way that are not counterparts with ${Rel} \ge 0.8$ are positional coincidences only, and are marked with $\dagger$ in Table~\ref{tab:counterparts-nature}.

\subsection{Results}
\label{app:B5}

%___________________________________________________
%       Counterparts of cataloged sources at 325 MHz and 610 MHz
%----------------------------------------------------
\begin{table*}[t!]
\caption{Counterparts of catalogued sources at 323\,MHz and 608\,MHz: sources with a possible nature assigned.}
\label{tab:counterparts-nature}
\centering
\scriptsize
\setlength{\tabcolsep}{2.5pt}
\begin{tabular}{llllcl}
\hline\hline
323-MHz source ID & 608-MHz source ID & Counterparts ($Rel \ge 0.8$) & SIMBAD source name & Ref. & Information on \\
{[GMRT+]} & {[GMRT+]} & [catalogue ID] & and type & & possible nature \\
\hline
\noalign{\smallskip}
J165002.9$-$421123.7 & -- & IV, X & 2MASS J16500307-4211255, LP? & 1 & star unlikely$^{\dagger}$ \\
\noalign{\smallskip}
J165155.2$-$413629.4 & J165155.2$-$413630.1 & I, III, V, VI, VII, VIII, X & PMN J1651-4136, rad & 2 & NT source \\
\noalign{\smallskip}
J165219.7$-$414947.6 & J165219.7$-$414947.2 & I, IV, V, VI, X, XIV & PMN J1652-4149, rad & 2 & NT source \\
\noalign{\smallskip}
J165245.4$-$421120.0 & J165245.4$-$421114.6 & I, IV, V, VI, VII, VIII, X & PMN J1652-4211, rad & 2 & NT source$^{\dagger}$ \\
\noalign{\smallskip}
J165254.7$-$415417.5 & J165254.8$-$415416.0 & IV, V, VI, VII, VIII, X & DOBASHI 6817, DNe & 3 & part of dark nebula? \\
\noalign{\smallskip}
J165300.5$-$420559.6 & J165300.7$-$420559.2 & IV, V, VI, VII, VIII, X & HIGALBM G343.1149+01.177, smm & 4 & NT source \\
\noalign{\smallskip}
-- & J165302.6$-$414508.8 & III, IV, V, VI, VII, VIII, X & IRAS 16495-4140, MIR & 5 & thermal source$^{\dagger}$ \\
\noalign{\smallskip}
J165323.7$-$424533.6 & -- & I, III, IV, V, VI, X & GPSR 342.653+0.706, rad & 2 & thermal source \\
\noalign{\smallskip}
J165331.3$-$423922.4 & -- & III, IV, V, VI, X & PN H 1-3, PN & 6 & planetary nebula \\
\noalign{\smallskip}
J165339.7$-$421705.4 & J165339.5$-$421704.7 & I, IV, V, VI, VII, VIII, X & PMN J1653-4217, rad & 2 & NT source, double \\
 & J165340.8$-$421705.5 & IV, VII, X &  &  &  \\
\noalign{\smallskip}
J165339.9$-$414212.8 & J165339.9$-$414213.7 & III, IV, V, VI, VII, VIII, X & Gaia DR3 5966523320138781440, star & 7 & star unlikely$^{\dagger}$ \\
\noalign{\smallskip}
J165341.6$-$415144.8 & J165341.7$-$415145.3 & III, V, VI, VII, X & XMMU J165342.0-415141, X & 8 & NT source, double$^{\dagger}$ \\
\noalign{\smallskip}
J165355.2$-$414359.8 & J165355.2$-$414400.9 & III, IV, V, VI, VII, VIII, X & PN G343.5+01.2, PN & 9 & planetary nebula \\
\noalign{\smallskip}
-- & J165439.9$-$421036.5 & IV, VII, VIII, XI & Gaia DR3 5966495518799654272, * & 10 & star$^{\dagger}$ \\
\noalign{\smallskip}
J165506.3$-$415115.1 & J165506.2$-$415114.6 & IV, VII, VIII, IX, XI, XII & 2MASS J16550629-4151137, LP? & 1 & NT source \\
\noalign{\smallskip}
J165528.7$-$421725.8 & -- & IV, V, VII, VIII & Gaia DR3 5966444258377475840, EB* & 11 & runaway EB*?$^{\dagger}$ \\
\noalign{\smallskip}
J165538.3$-$415047.0$^{\rm C}$ & -- & VII, VIII, IX, X, XI, XII & MWP2G3436170+0095417, bub & 12 & IR bubble \\
 &  &  & HIGALBM G343.6122+00.9607, smm & 4 & pre-stellar core \\
\noalign{\smallskip}
J165601.7$-$422003.7 & -- & I, III, IV, V, VI, VII, VIII, X & PMN J1656-4219, rad & 2 & NT source \\
\noalign{\smallskip}
J165654.4$-$412822.7 & -- & III, IV, V, VI, X & IRAS 16534-4123, star & 5 & star unlikely \\
\noalign{\smallskip}
J165658.1$-$421000.8 & -- & I, V, VI, VII, VIII & PMN J1657-4209, rad & 13 & extragalactic$^{\dagger}$ \\
\noalign{\smallskip}
J165659.7$-$412538.1 & -- & IV, V, X & HIGALBM G344.1057+01.0203, smm & 4 & pre-stellar core? \\
\noalign{\smallskip}
J165723.5$-$413756.4 & -- & IV, V, VI, VII, VIII, X & PN H 1-5, PN & 5 & planetary nebula \\
\noalign{\smallskip}
J165738.2$-$412053.9 & -- & IV, V, VI & Gaia DR3 5966590596499646208, * & 10 & star$^{\dagger}$ \\
\noalign{\smallskip}
\hline
\end{tabular}
\tablefoot{Source IDs are preceded by ``GMRT'' (e.g.\ GMRT J165002.9$-$421123.7). NT: non-thermal. SIMBAD identifiers and types are given as returned by SIMBAD (Wenger et al. 2000). $^{\dagger}$~The SIMBAD object lies within the extension of the radio source (search radius max($D_{\rm maj}/2$, $5''$)) but is not a counterpart with $Rel \ge 0.8$ (positional coincidence only). 
Third column: catalogues (ID as in Table~\ref{tab:LR-catalogs}) in which the source has at least one counterpart with $Rel \ge 0.8$; `--' means none. The SIMBAD name refers to a non-radio counterpart or, in some cases (e.g.\ PMN sources, planetary nebulae), to the radio source itself. $^{\rm C}$~Composite source (several components); it is listed once, with the counterparts of all its components. For the 608-MHz composite GMRT J165219.7$-$414947.2 only the component matched to the 323-MHz source is shown. 
\tablebib{ 
(1) \citet{2MASS2003}; (2) \citet{stein2021}; (3) \citet{dobashi2011}; (4) \citet{elia2017}; (5) \citet{irascat1988}; (6)~\citet{gaiapn2021}; (7) \citet{sung1998A}; (8) \citet{damiani2016};  (9) \citet{bojivcic2011}; (10) \citet{gaiadr3}; (11) \citet{mowlavi2023}; (12) \citet{jayasinghe2019}; (13) \citet{petrov2019}.
}}
\end{table*}

Table~\ref{tab:counterparts-nature} lists the 23 radio sources of the catalogues that have a SIMBAD object associated, together with their counterparts with ${Rel} \ge 0.8$, both in other radio catalogues (TGSS, GLEAM, RACS-low/mid/high, SMGPS, SCORPIO1, and SCORPIO-II) and non-radio (2MASS, AllWISE, Gaia DR3, VVV, Chandra, and XMM-Newton). Twenty of the 23 source have at least one non-radio counterpart. The other three (GMRT~J165528.7$-$421725.8, GMRT~J165658.1$-$421000.8 and GMRT~J165738.2$-$412053.9) have only radio counterparts;  the SIMBAD objects of these three sources are the eclipsing binary Gaia DR3 5966444258377475840, the radio source PMN J1657$-$4209, and the star Gaia DR3 5966590596499646208, respectively. For 9 of the 23 sources the SIMBAD object lies within the extension of the radio source but is not a counterpart with $Rel~\geq 0.8$, so the association is a positional coincidence only (marked with $\dagger$ in the table). Young stellar object candidates, pulsars, and early-type stars are not included in the table, since they are treated in the previous subsections. NED returned only infrared and X-ray entries of the same counterparts, with no galaxies, quasars, or redshifts. The case of GMRT J165658.1$-$421000.8 is listed in the second LBA Calibrator Survey \citep{petrov2019}, with a weak VLBI detection ($7 \pm 1$~mJy at 8.3~GHz, only on short baselines).

\section{Analysis of the spectral indices vs galactic latitude}
\label{spectralindexanalysis}

In this section, we describe the analysis we conducted to compare spectral indices obtained along two regions of the sky at different galactic latitudes. To carry out this task, we used RACS-low (887.5~MHz) and RACS-mid (1367.5~MHz) images. We chose this pair of databases because they cover a large portion of the sky, are publicly available, correspond to frequencies low enough that synchrotron radiation is still relevant and emission from galactic sources can be clearly detected, and form an homogeneous dataset since they were obtained with the same instrument, similar epoch and general observing conditions. Finally, the fractional bandwidth between bands is sufficient to ensure spectral indices with acceptable-bounded errors. 

At the two bands, we have downloaded the RACS image cutouts at the highest angular resolution, corresponding to two fields each 2-degrees wide, thus close in size to the images described in  Table~\ref{table:imagesinfo}. Field 1 was centred at the Sco OB1 pointing centre, which corresponds to the galactic coordinates $l=343.373489$, $b=1.195415$; Field 2 was centred at a similar longitude but a much higher latitude ($l=340.168129$, $b=64.714451$).
%= FIeld 1: 343 22 24.6, 01 11 43.5	 
% Field 2: 340.168129, 64.714451 / lb:	13:51:43.448	+06:17:42.130
To limit the surface of both fields, we used CASA-imsubimage task to crop them to a field to a true angular size in the sky of exactly $2 \times 2$~deg$^2$. Since the crop region was specified as a physical angular size (2 deg) rather than as a fixed RA/Dec coordinate interval, CASA automatically determines the RA range corresponding to this angular size, 
correctly accounting for the change in RA coverage with Dec. 
Finally, we convolved the RACS-mid images to the RACS-low resolution for both fields, using CASA task imsmooth.  

We ran the PyBDSF routine on the four cutouts, using the criterion of calculating the rms locally and discarding fits below 5 local rms.
Table~\ref{tab:flux-and-alpha-info} provide information on the resulting sources. Noise across such large images varies significantly. For this reason, source fitting with the PyBDSF application yields more realistic results if the program is forced to calculate the rms in the vicinity of the possible sources. This precludes the use of a fixed rms value in both the RACS-low and RACS-mid images.

\begin{table*}[h!]
\caption{Results of source fitting of RACS images at two galactic latitudes.}          
\label{tab:flux-and-alpha-info} 
\centering                       
\begin{tabular}{l c c c c c c}      
\hline\hline               
Region & \multicolumn{3}{c}{Number of sources} &  \multicolumn{2}{c}{$S_\nu$ interval~[mJy]}& $\alpha$ interval \\
        & RACS-low & RACS-mid &  both bands &  RACS-low & RACS-mid &  \\    
\hline                      
$b=+1.2^\circ$ & 399  & 374  & 334  & 1.3$\pm$0.4--743.9$\pm$1.5 &  0.9$\pm$0.3--588.1$\pm$1.5 & --3.6$\pm$0.9--1.9$\pm$0.6 \\ 
$b=+64.7^\circ$ & 492  & 360  & 337  &  1.0$\pm$0.3--571.0$\pm$0.8 & 0.8$\pm$0.3--358.6$\pm$0.5 & --3.8$\pm$0.4--2.5$\pm$0.7 \\  
  \hline                                   
\end{tabular}
\tablefoot{$S_\nu$ interval represents the minimum and maximum values of the integrated flux densities provided by PyBDSF as source fits.}
\end{table*}

\begin{figure*}[t]
 \centering
    \includegraphics[width=6cm]{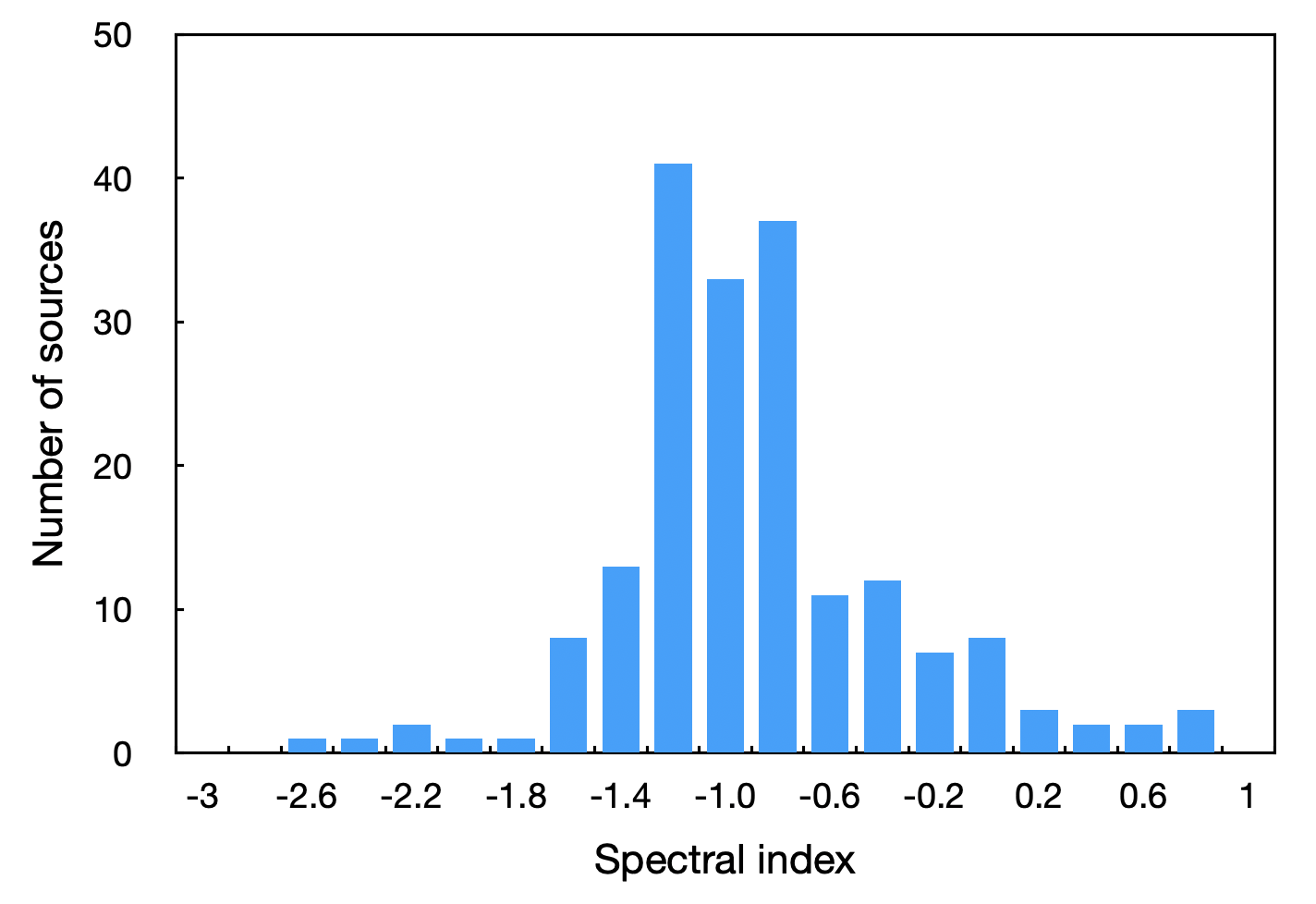}
    \includegraphics[width=5.9cm]{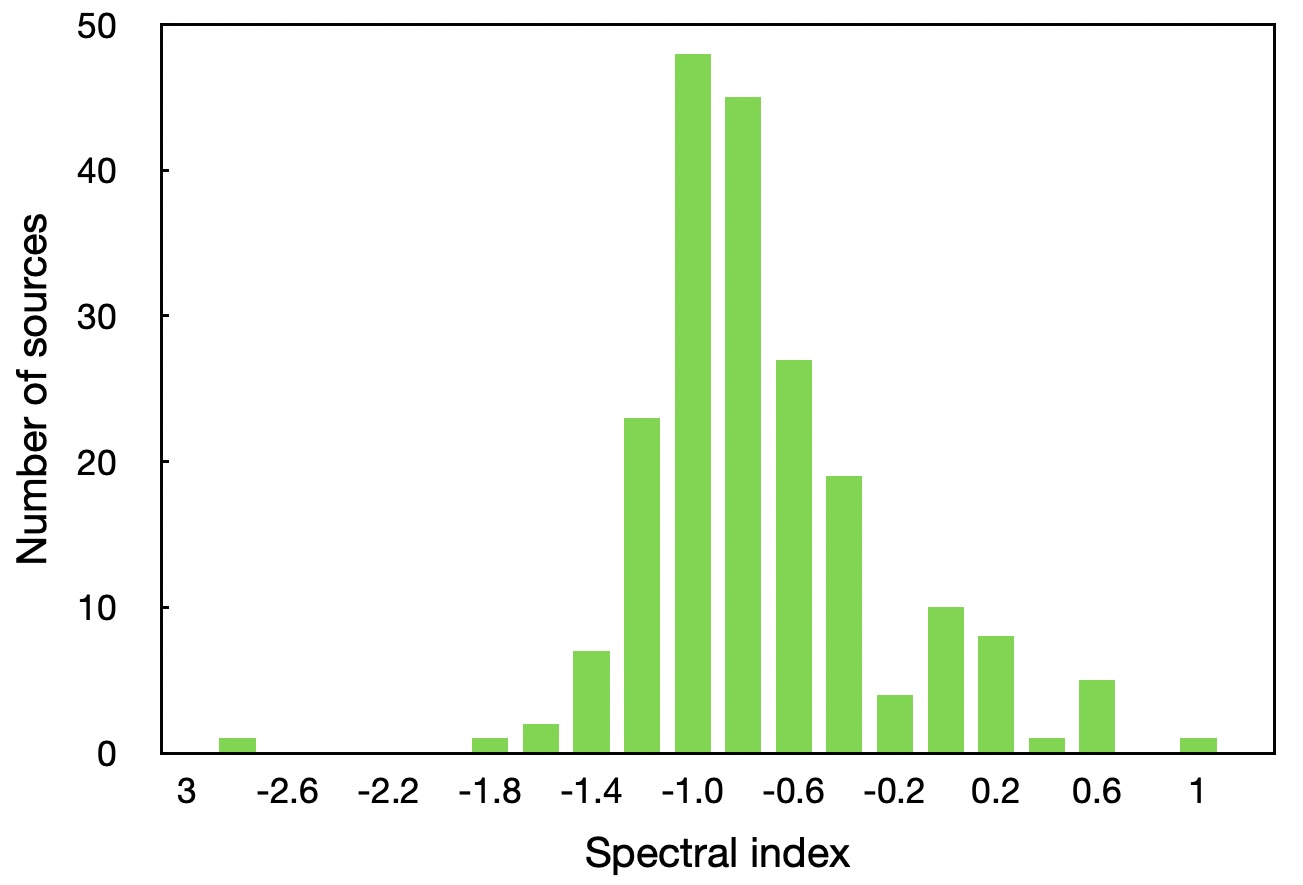}
    \includegraphics[width=5.8cm]{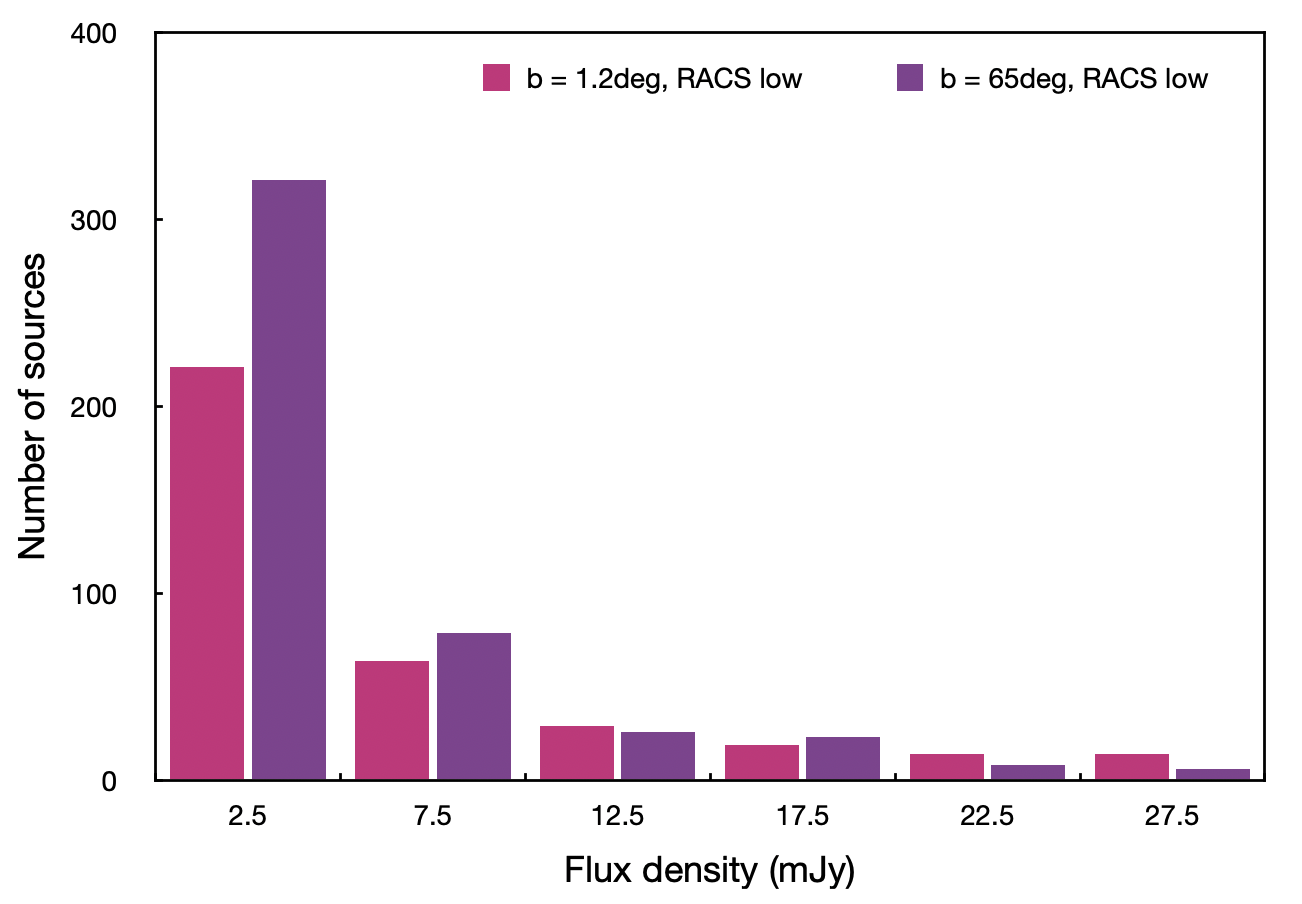}
     \caption{Left panel: Distribution of spectral index $\alpha$ of sources found in a 4-deg$^2$ area of RACS-low and RACS-mid image cutouts at $(l, b) = 343.4^\circ, +1.2^\circ$, with $\alpha_{\rm error} \leq 0.5$. Central panel: Idem at $(l, b) = 340.2^\circ, +64.7^\circ$. Right panel: Compared distribution of flux densities of sources found in RACS-low images at both latitudes, showing values  up to 30~mJy.}
 \label{fig:racs-histograms}
 \end{figure*}

Table~\ref{tab:flux-and-alpha-info} shows that for both RACS-low and RACS-mid, PyBDSF detected fainter sources at high latitudes, likely because the rms in those images is lower. This could be explained by diffuse material in the galactic plane that increases the noise, for example. 
Given the different noise levels at the two latitudes, we considered sources with flux densities equal to or greater than the minimum value for sources in the Sco OB1 region (1.3~mJy for RACS-low and 0.9~mJy for RACS-mid) to calculate the spectral indices.
We kept the sources with spectral index error lower or equal 0.5. This represented 186 on the galactic plane, and 207 at hight latitude.
The left and central panels of Figure~\ref{fig:racs-histograms} show the distribution of the spectral indices at both latitudes.

It can be appreciated that the number of RACS-low sources at high latitude is relevantly larger than that at the galactic plane. This is not the case for RACS-mid sources.  The comparative distribution of RACS-low flux densities at the two latitudes show that the main difference occurs for the weaker sources, see Fig.~\ref{fig:racs-histograms}, right panel. 
{The lower number of sources in the Galactic plane field could possibly be explained by the overall lower rms of the
high-latitude image. A statistical fluctuation in the number of
extragalactic sources may also contribute, since they are evenly
distributed only on average. This is especially relevant if the present
data are far from complete. In addition, PyBDSF might underestimate the
real noise in the low-latitude image. In that case, the comparison between the two images could be biased.}

%_____________________________________________________________
%                Images of histograms at diff latitudes
%-------------------------------------------------------------

\section{Complementary tables and figures}

In this Appendix we present additional material as follows. Table~\ref{table:earlytypestars} reunites information about the WR stars and early-type stars in the FoV of the Band-3 image. Table~\ref{tab:related-sources} list the related entries in the two catalogues built using Band-3 and Band-4 data. Table~\ref{table:spectralindices} present the spectral indices of the sources detected both from Band-3 and Band-4 data. 

\begin{figure*}[ht!]
\centering
\setlength{\tabcolsep}{2pt}
\begin{tabular}{ccc}
\includegraphics[width=0.32\textwidth]{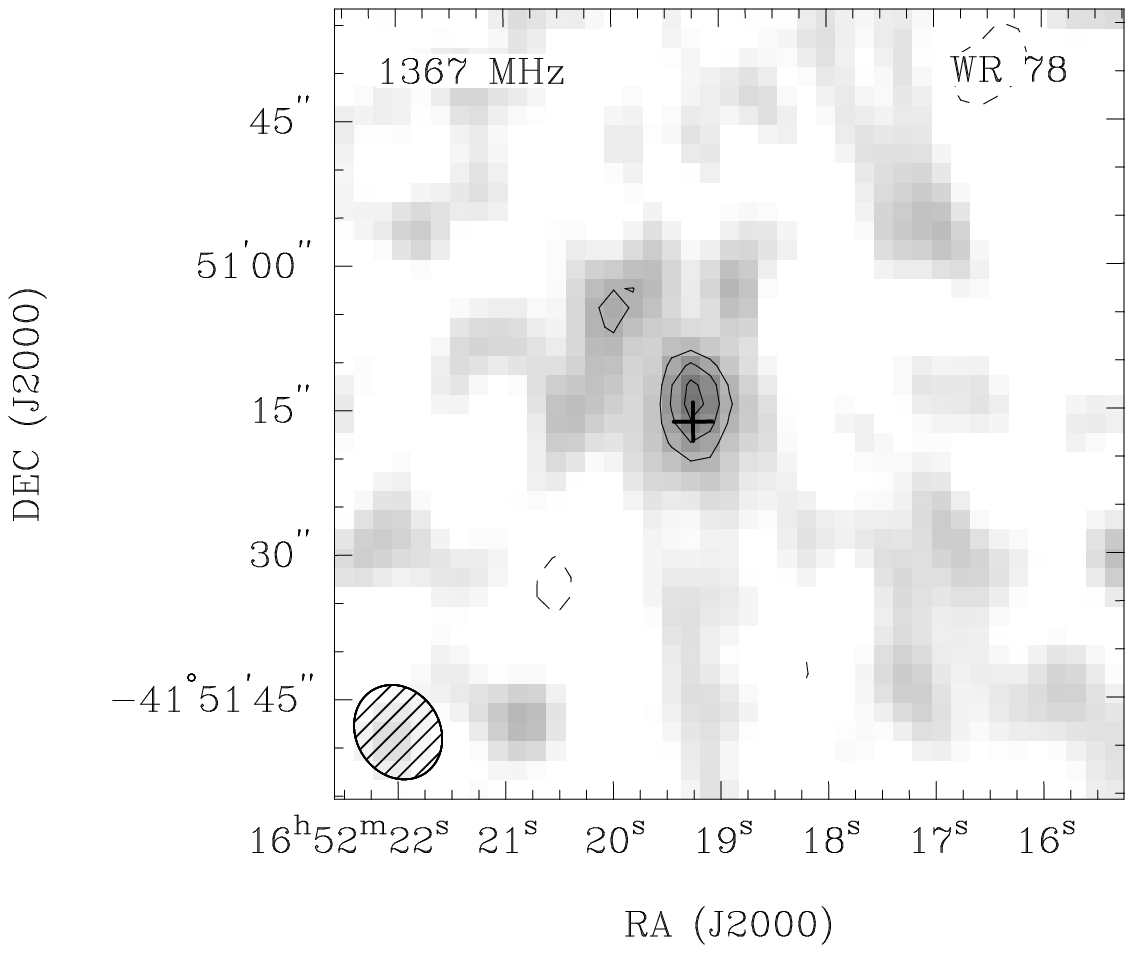} &
\includegraphics[width=0.325\textwidth]{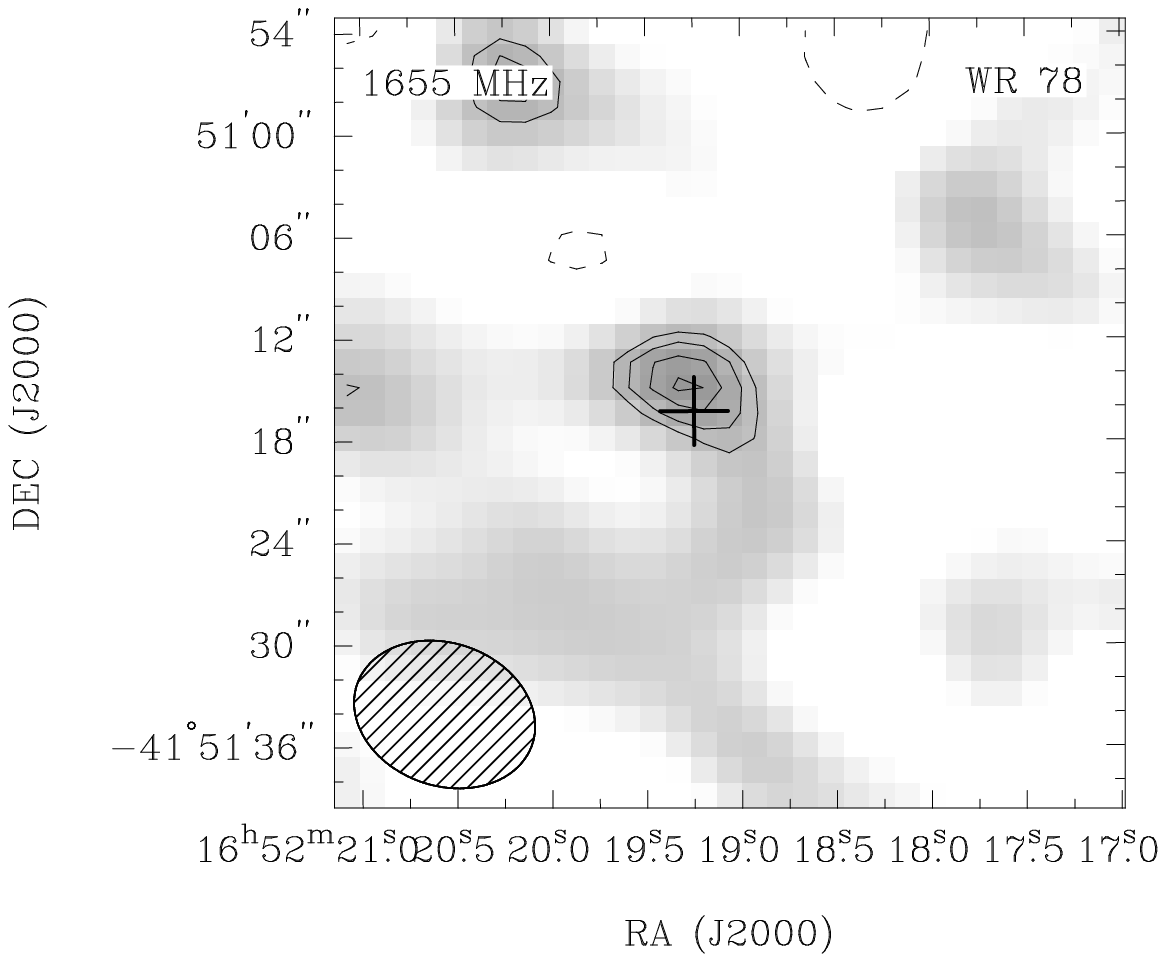} &
\includegraphics[width=0.32\textwidth]{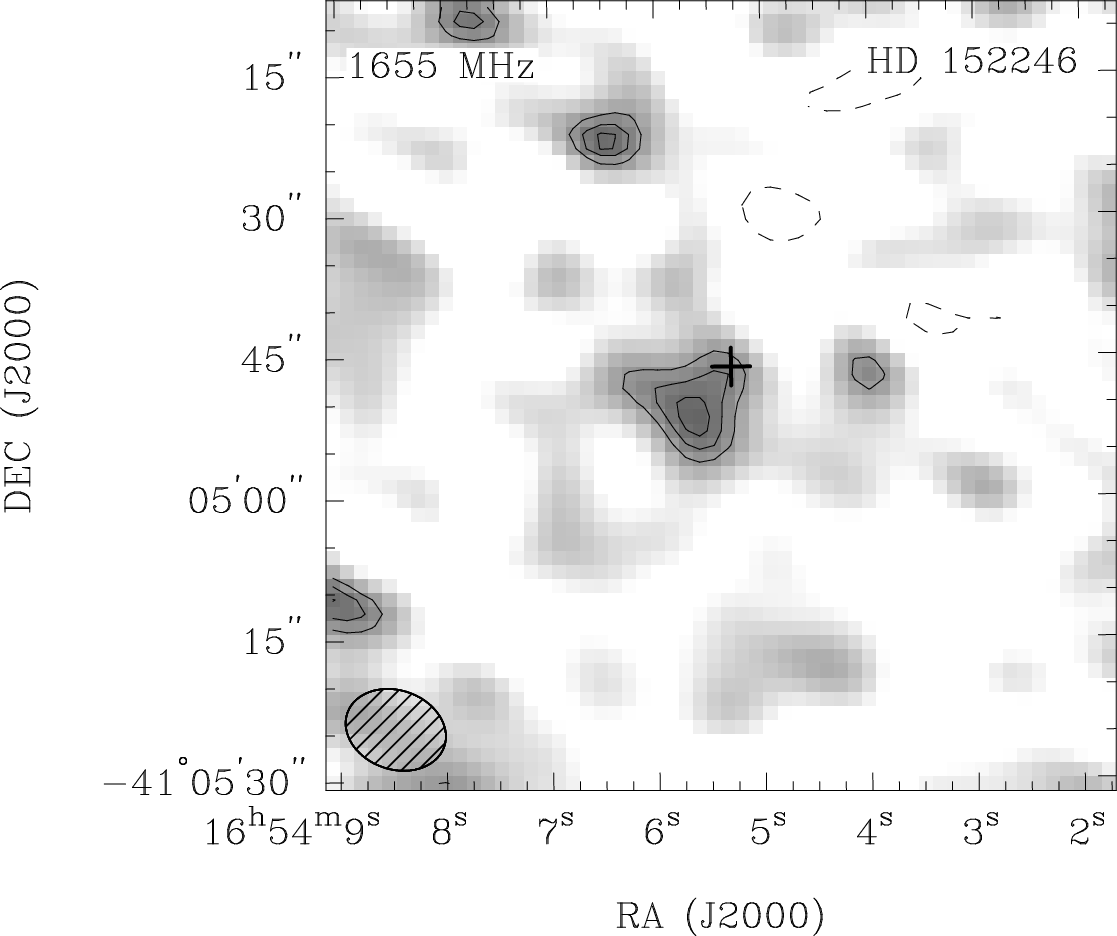} 
\end{tabular}
\begin{tabular}{ccc}
\includegraphics[width=0.32\textwidth]{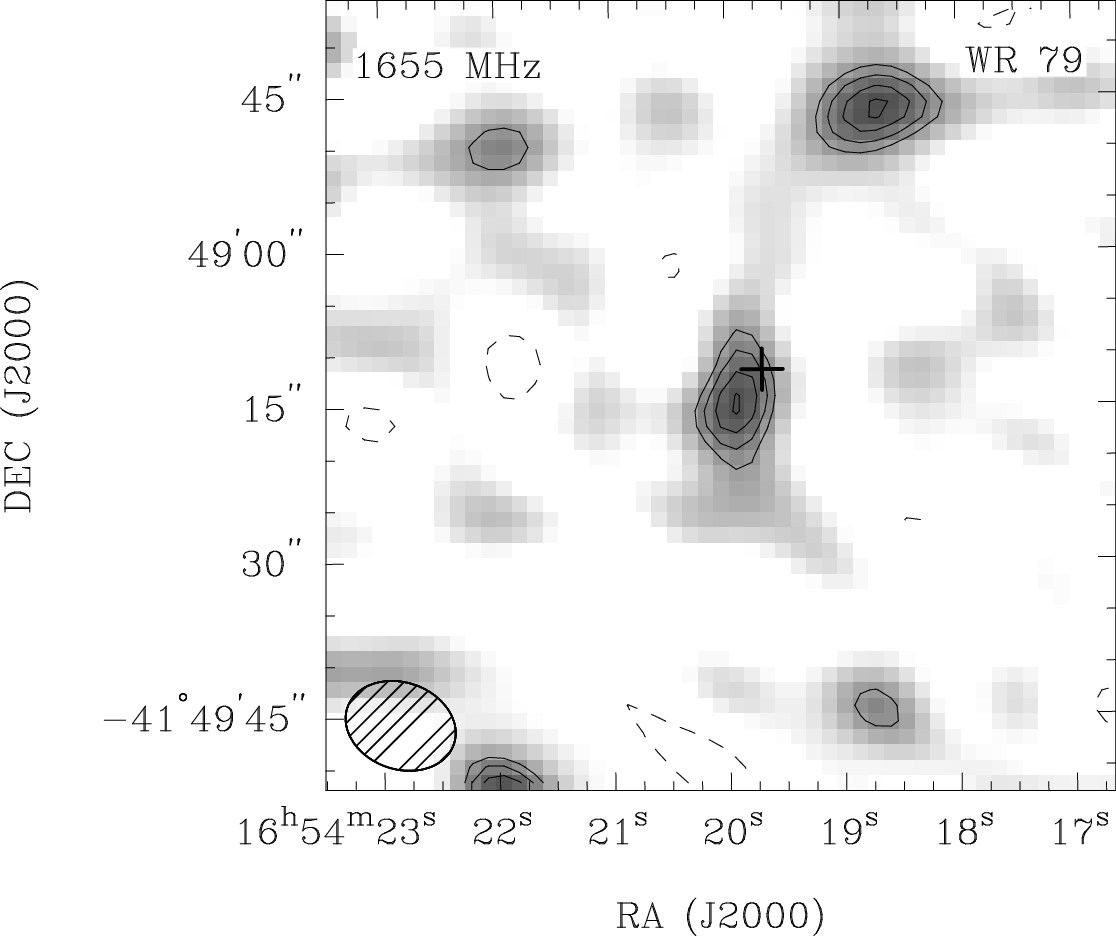} & 
\includegraphics[width=0.32\textwidth]{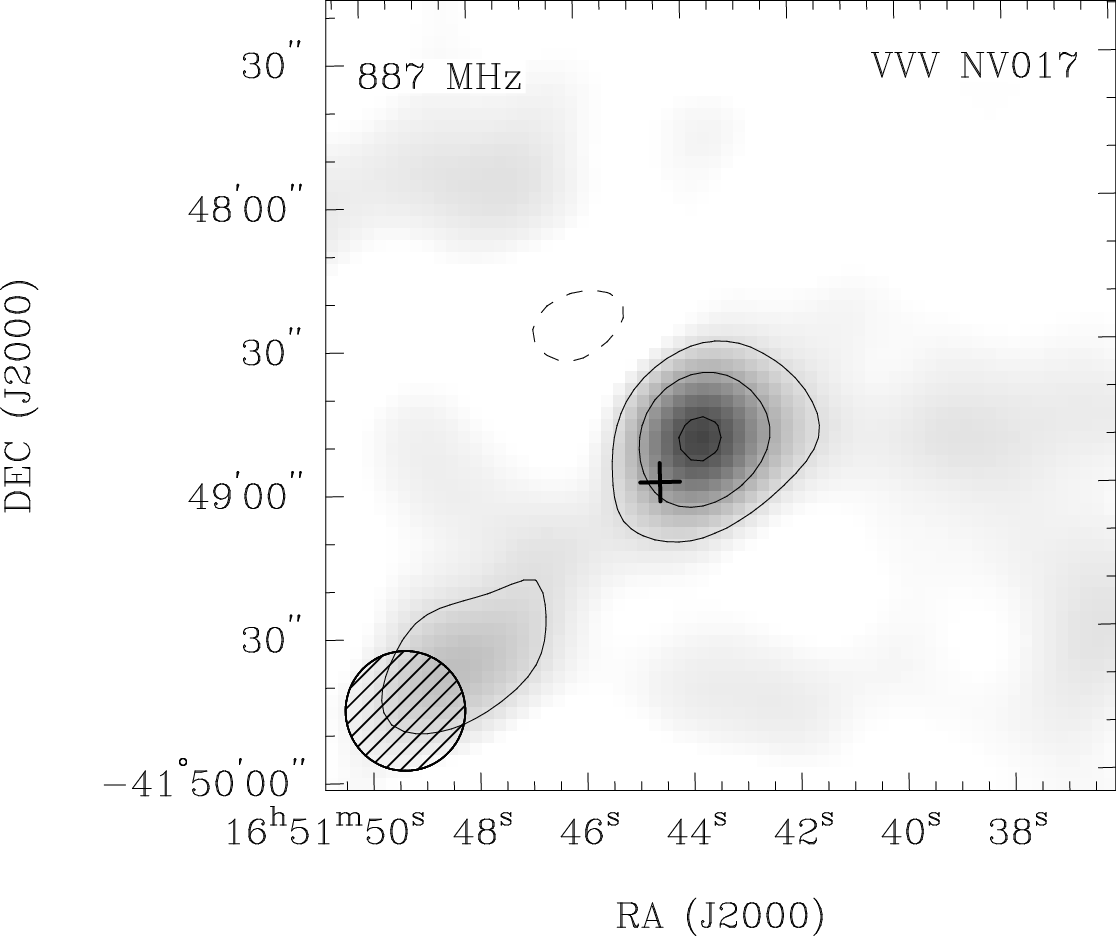} & 
\includegraphics[width=0.32\textwidth]{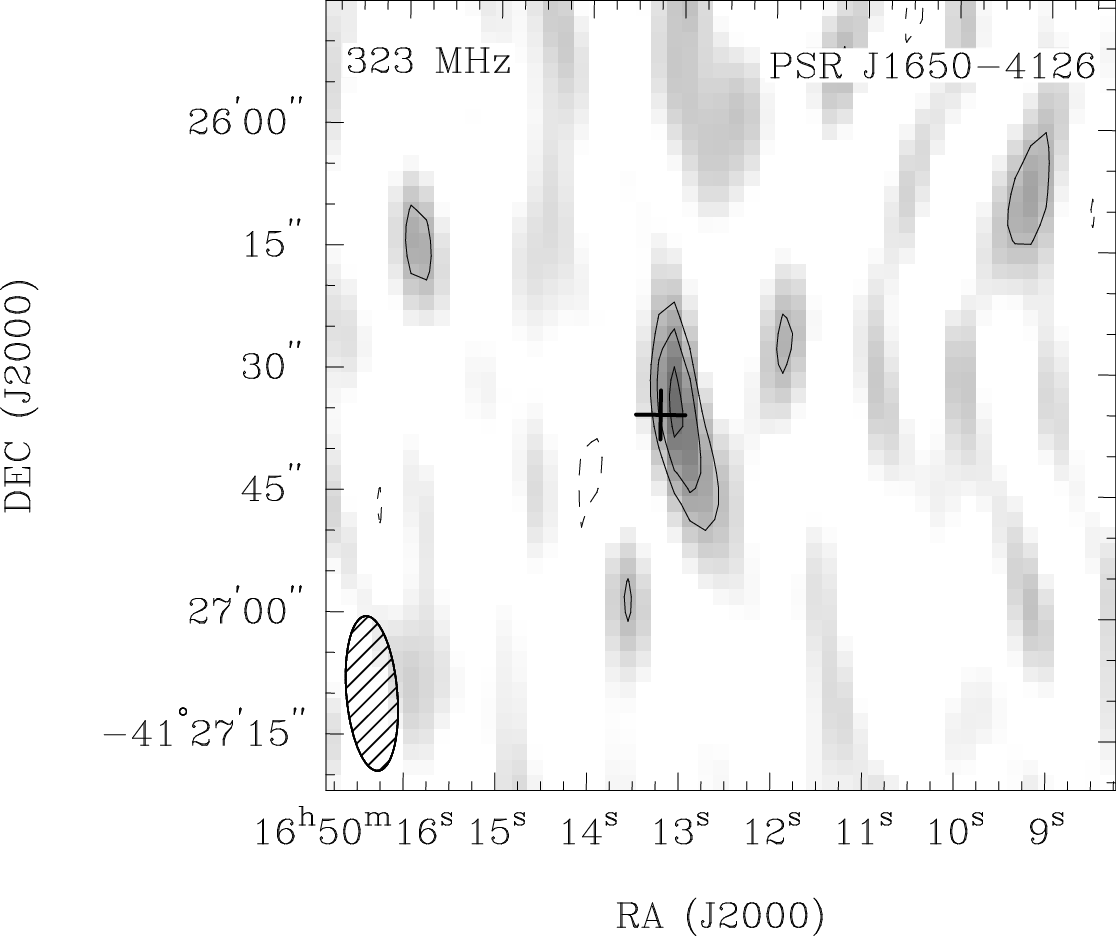} 
\end{tabular}
\begin{tabular}{ccc}
\includegraphics[width=0.32\textwidth]{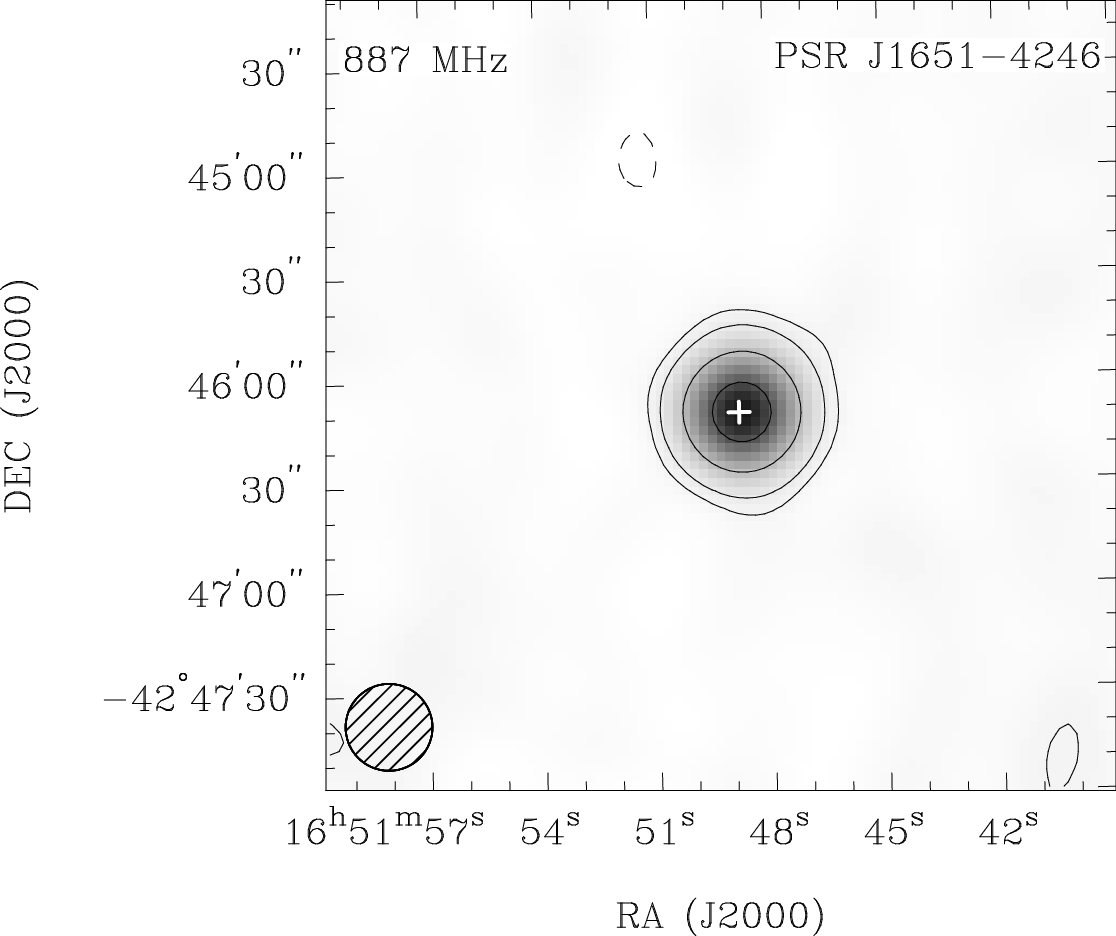} &
\includegraphics[width=0.325\textwidth]{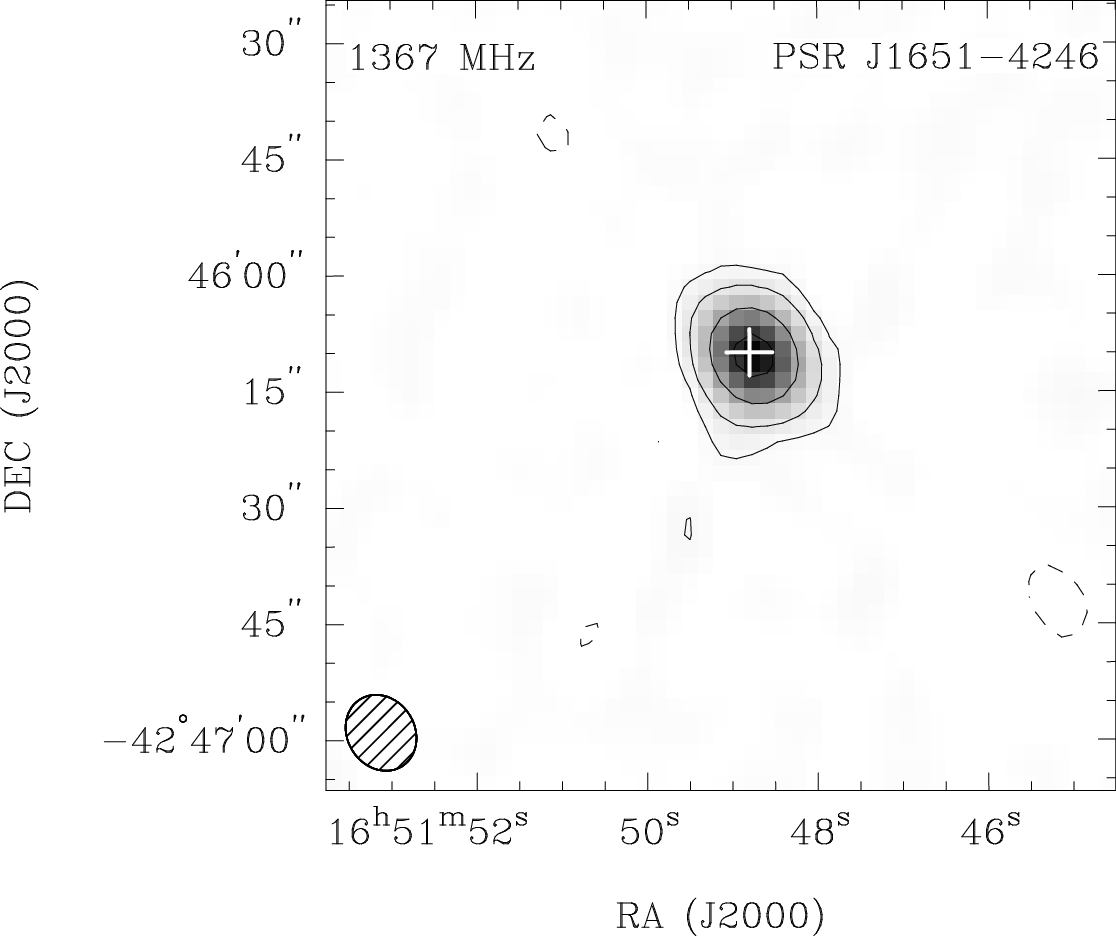} &
\includegraphics[width=0.32\textwidth]{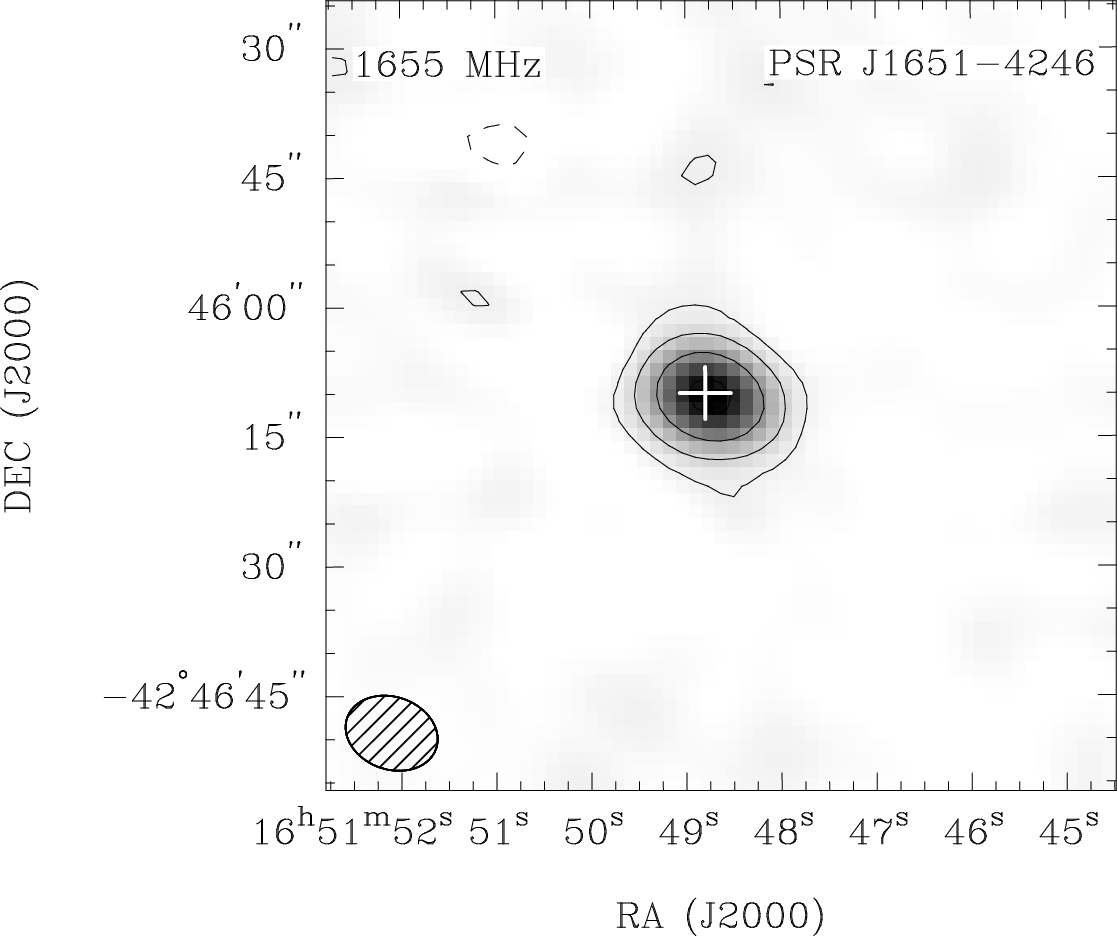} 
\end{tabular}
\begin{tabular}{ccc}
\includegraphics[width=0.32\textwidth]{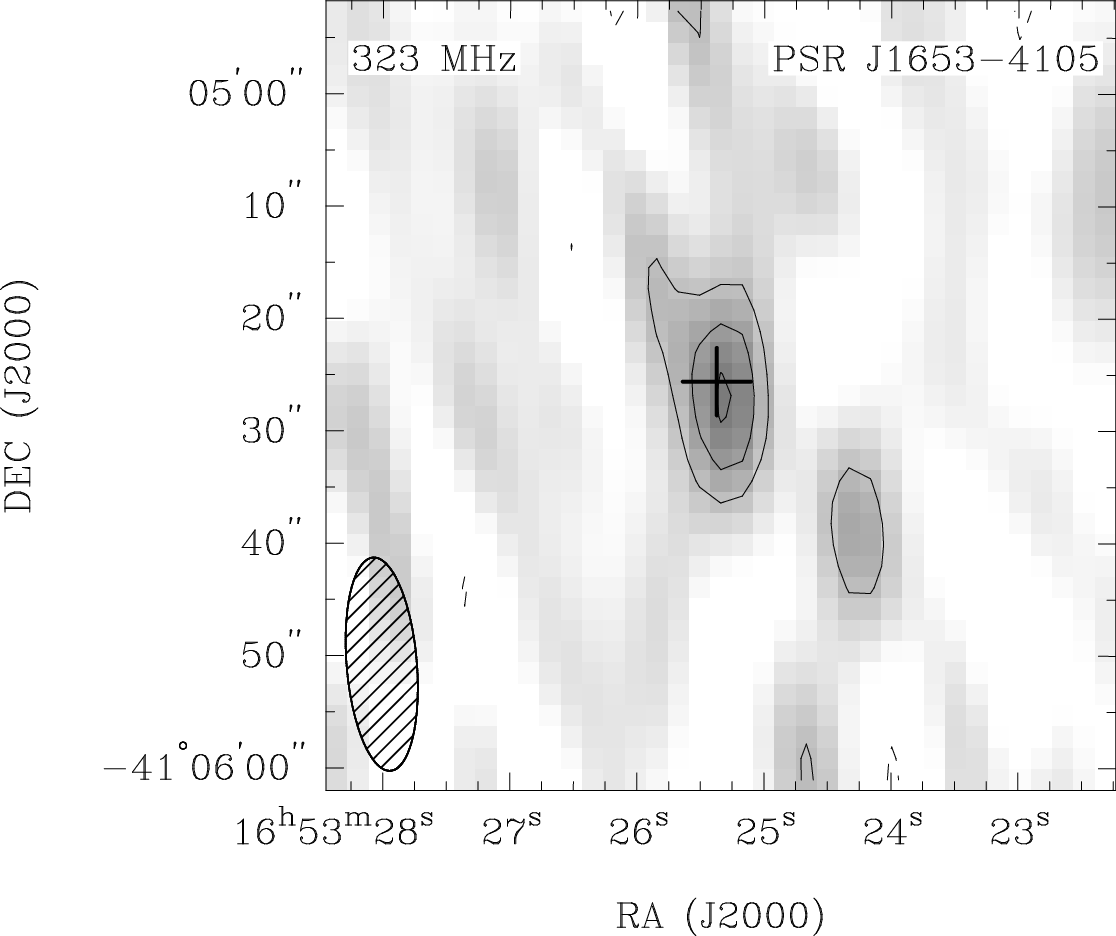} &
\includegraphics[width=0.325\textwidth]{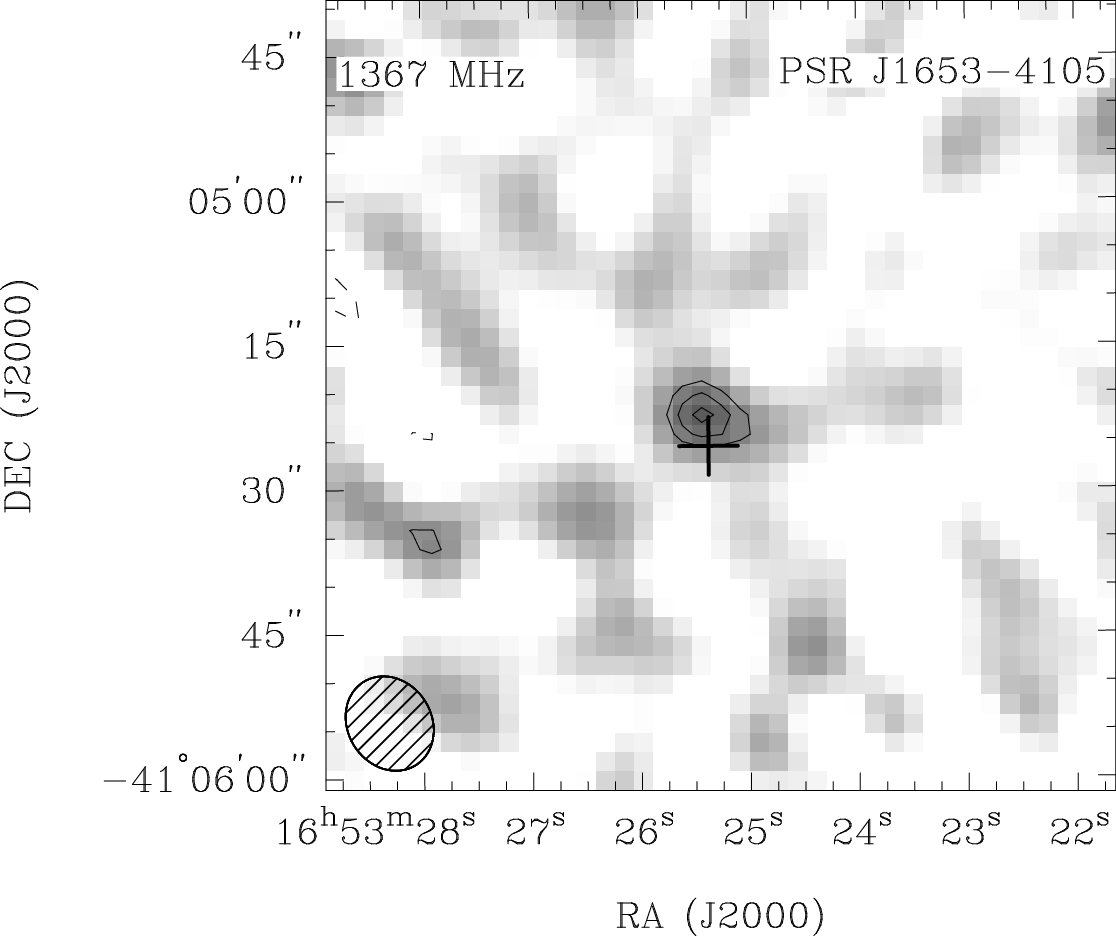} &
\includegraphics[width=0.32\textwidth]{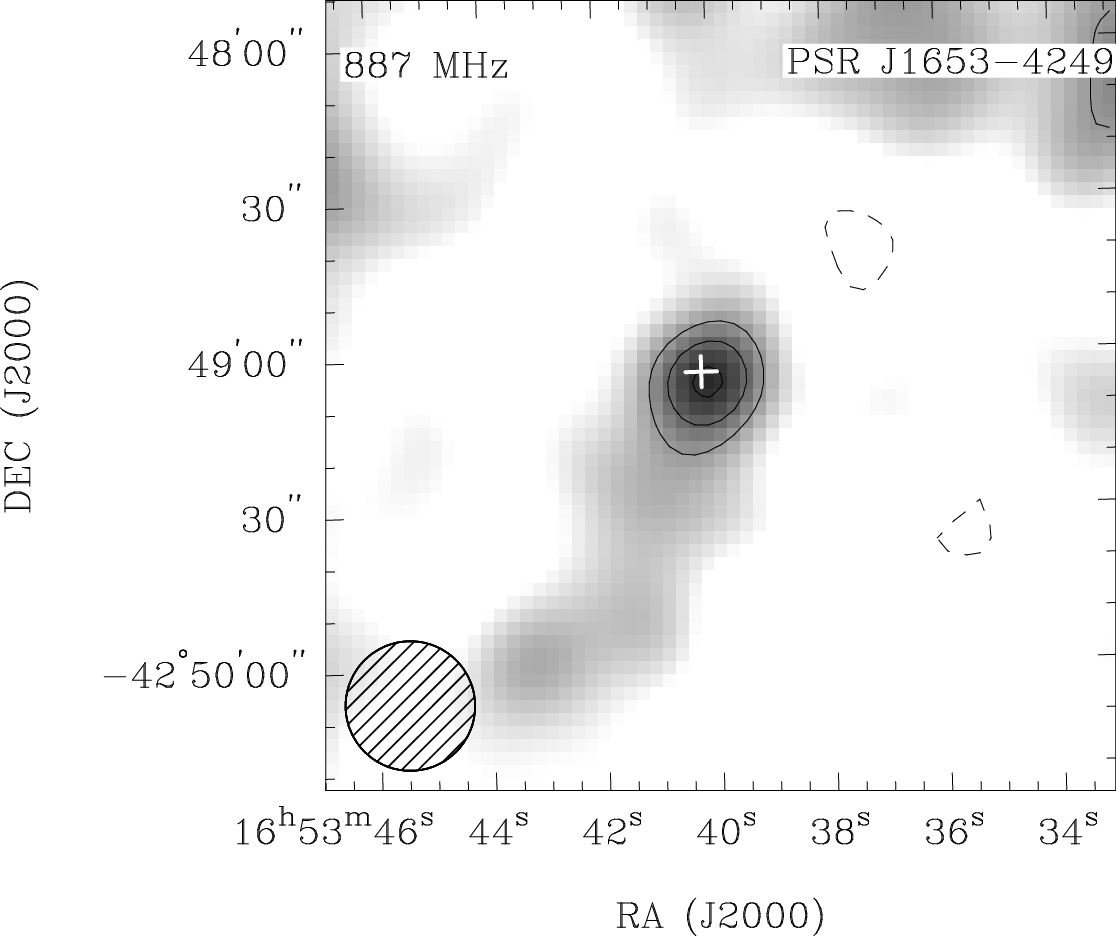} 
\end{tabular}
\caption{Radio emission of the detected objects in Table~\ref{tab:starsandplsrs}. The object (cross) name is in the top right corner, the observing band in the top left corner and the synthesised beam in the bottom left corner. First row contour levels: --0.6, 0.6, 0.8, 1 mJy~beam$^{-1}$ (left panel); --0.5, 0.5, 0.6, 0.72, 0.8 mJy~beam$^{-1}$ (middle panel); --0.4, 0.4, 0.5, 0.57 mJy~beam$^{-1}$ (right panel). Second row contour levels: --0.4, 0.4, 0.5, 0.6, 0.68 mJy~beam$^{-1}$ (left panel); --1.5, 1.5, 4, 8  mJy~beam$^{-1}$ (middle panel); --0.85, 0.85, 1.2, 1.6 mJy~beam$^{-1}$ (right panel). Third row contour levels: --1.5, 1.5, 4, 15, 40 mJy~beam$^{-1}$ (left panel); --0.55, 0.55, 2, 7, 16 mJy~beam$^{-1}$ (middle panel); --0.6, 0.6, 2, 5, 11 mJy~beam$^{-1}$ (right panel). Fourth row contour levels: --0.75, 1, 1.5, 2 Jy~beam$^{-1}$ (left panel); --0.45, 0.45, 0.55, 0.62 mJy~beam$^{-1}$ (middle panel); --1.2, 1.2, 1.8, 2.4 mJy~beam$^{-1}$ (right panel).}
\label{fig:figure1-table6}
\end{figure*}

\begin{figure*}[h]
\centering
\setlength{\tabcolsep}{2pt}
\begin{tabular}{ccc}
\includegraphics[width=0.32\textwidth]{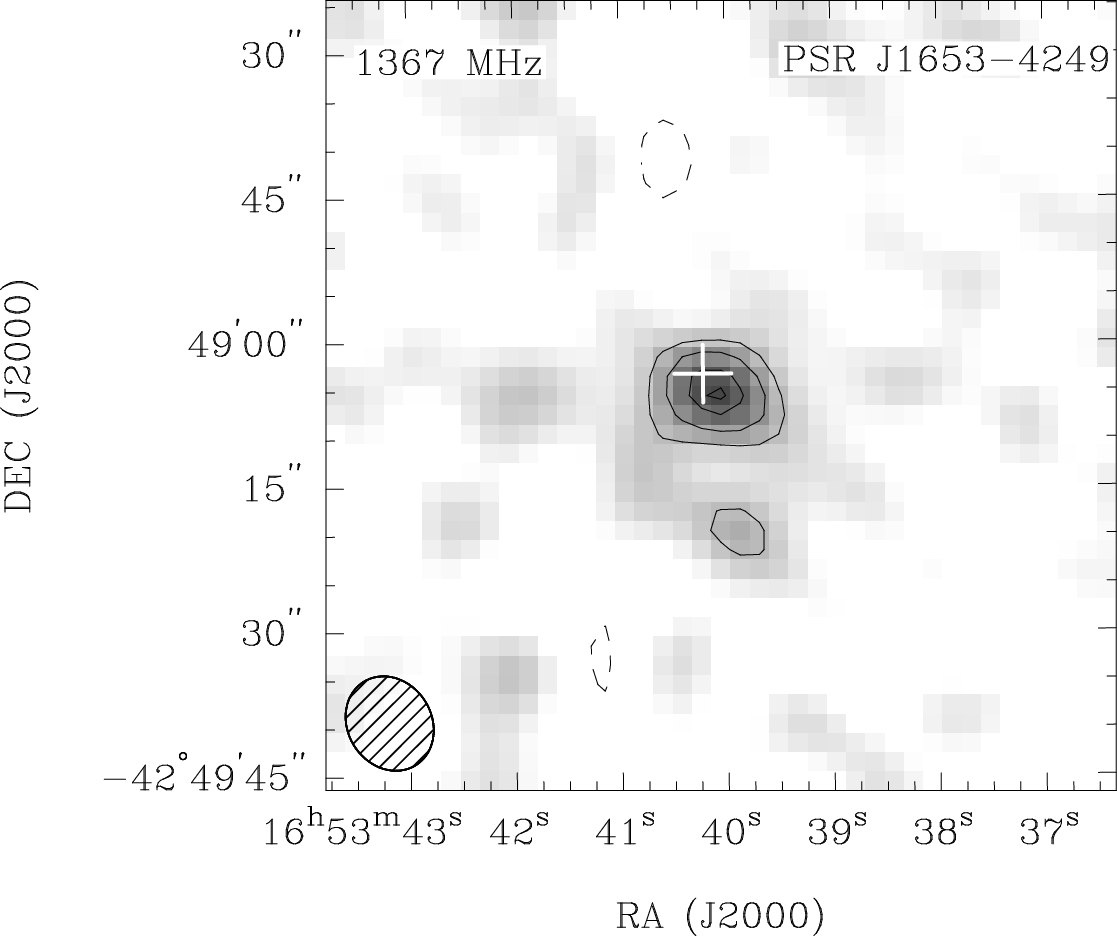} &
\includegraphics[width=0.325\textwidth]{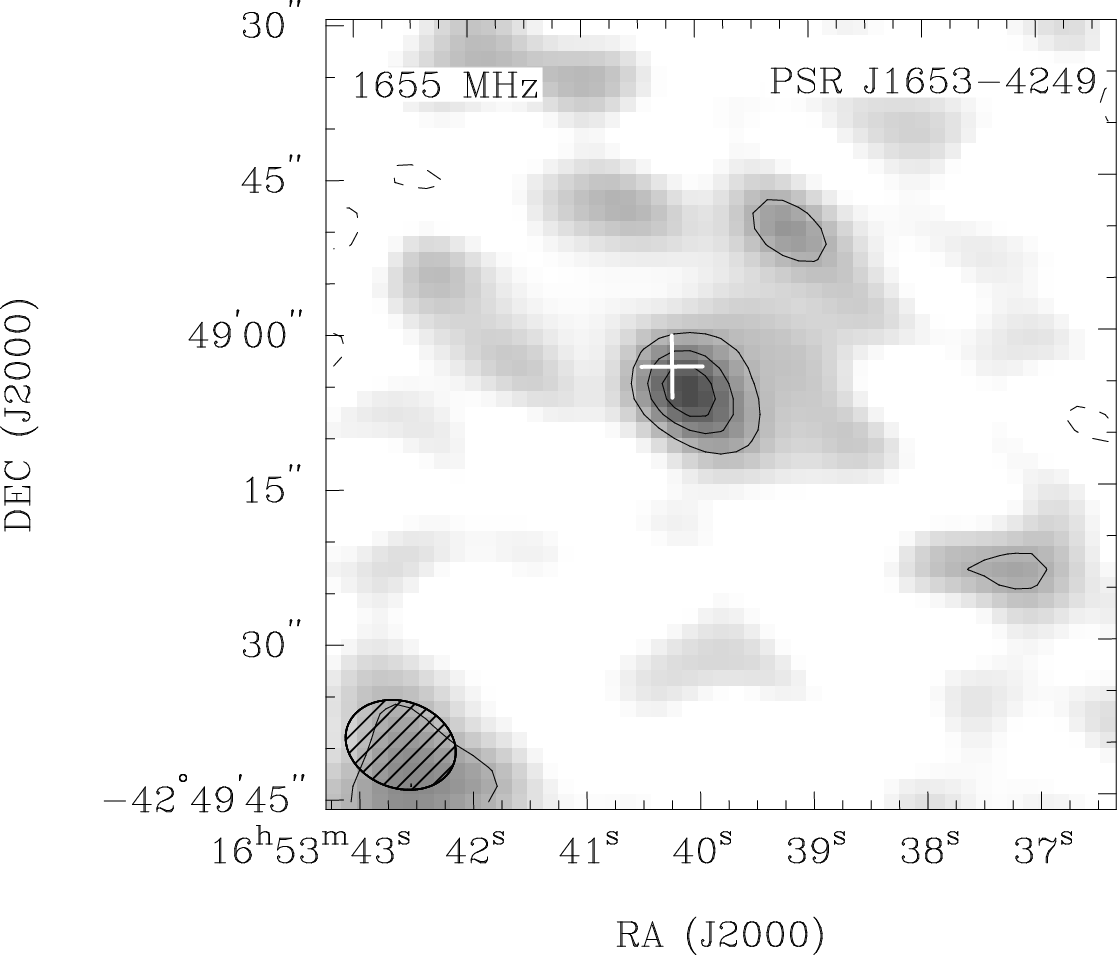} &
\includegraphics[width=0.32\textwidth]{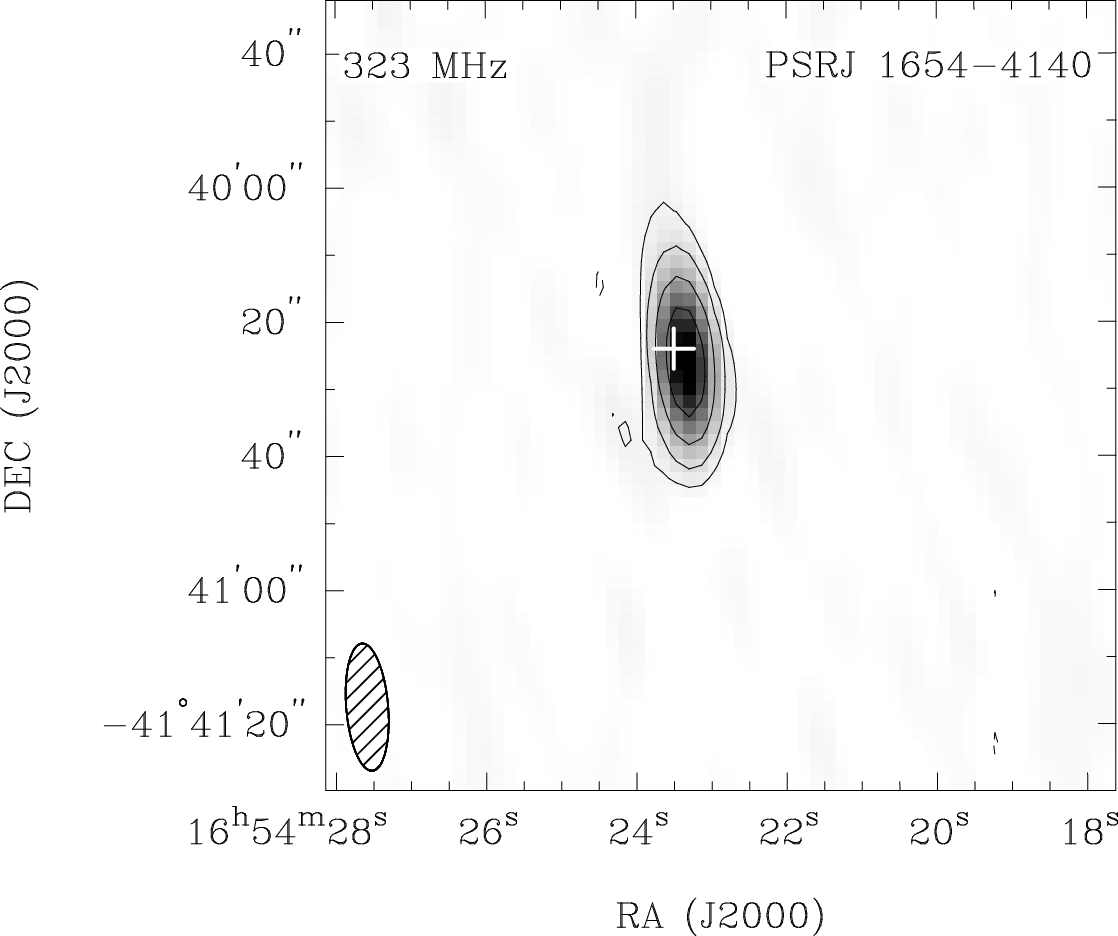} 
\end{tabular}
\begin{tabular}{ccc}
\includegraphics[width=0.32\textwidth]{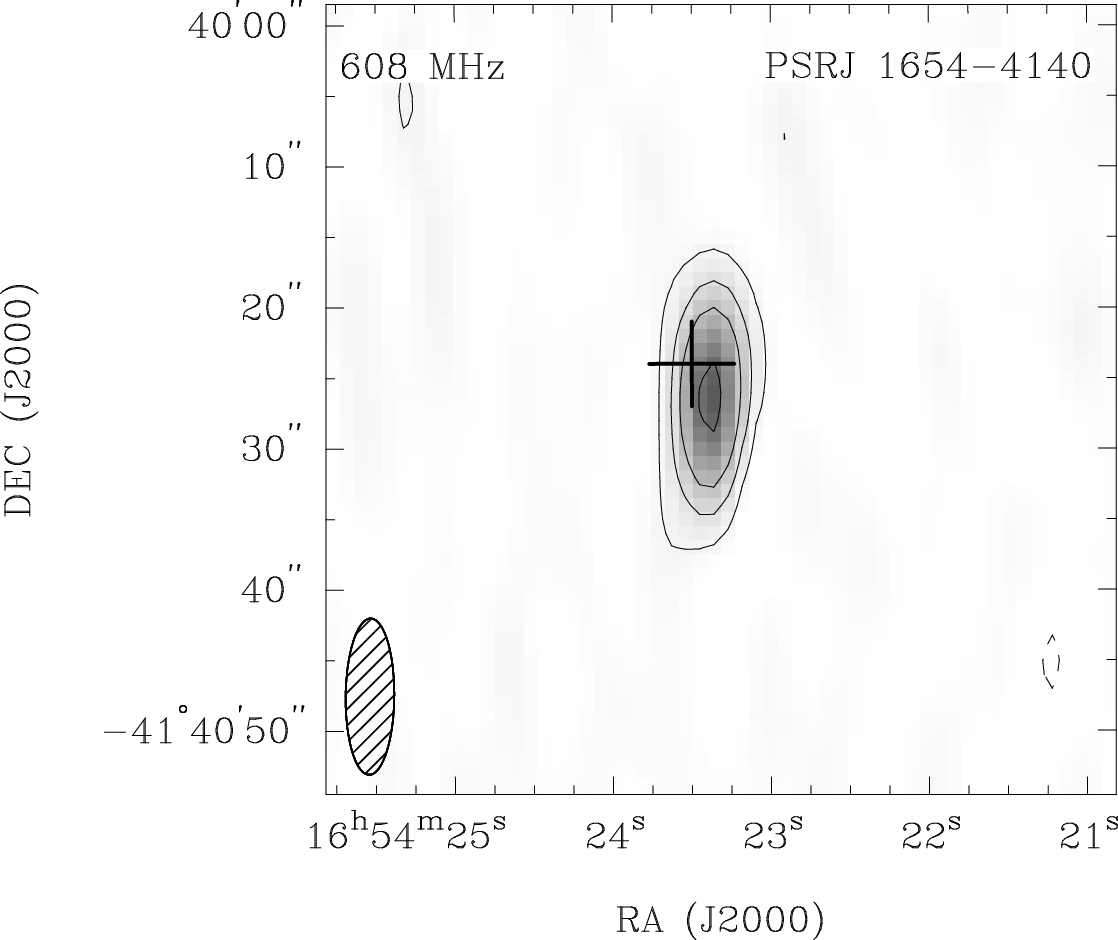} &
\includegraphics[width=0.325\textwidth]{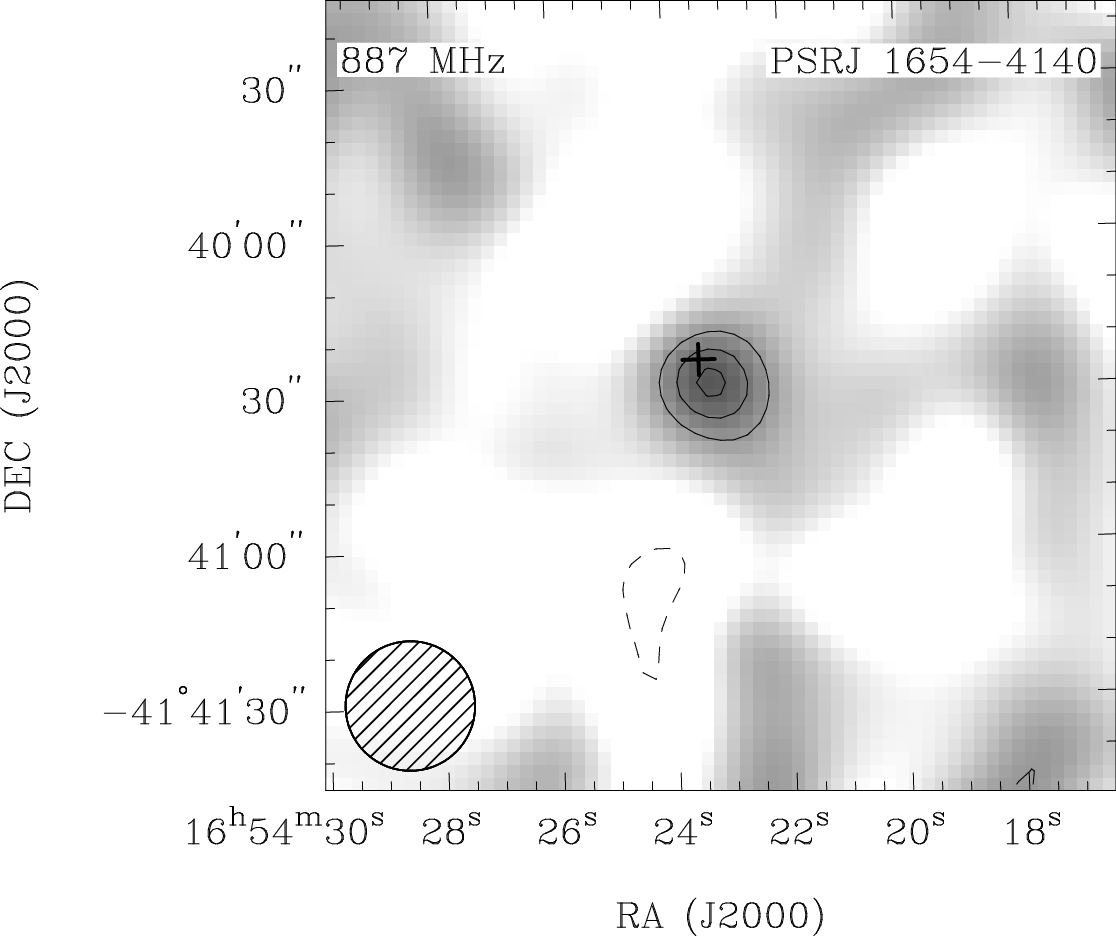} &
\includegraphics[width=0.32\textwidth]{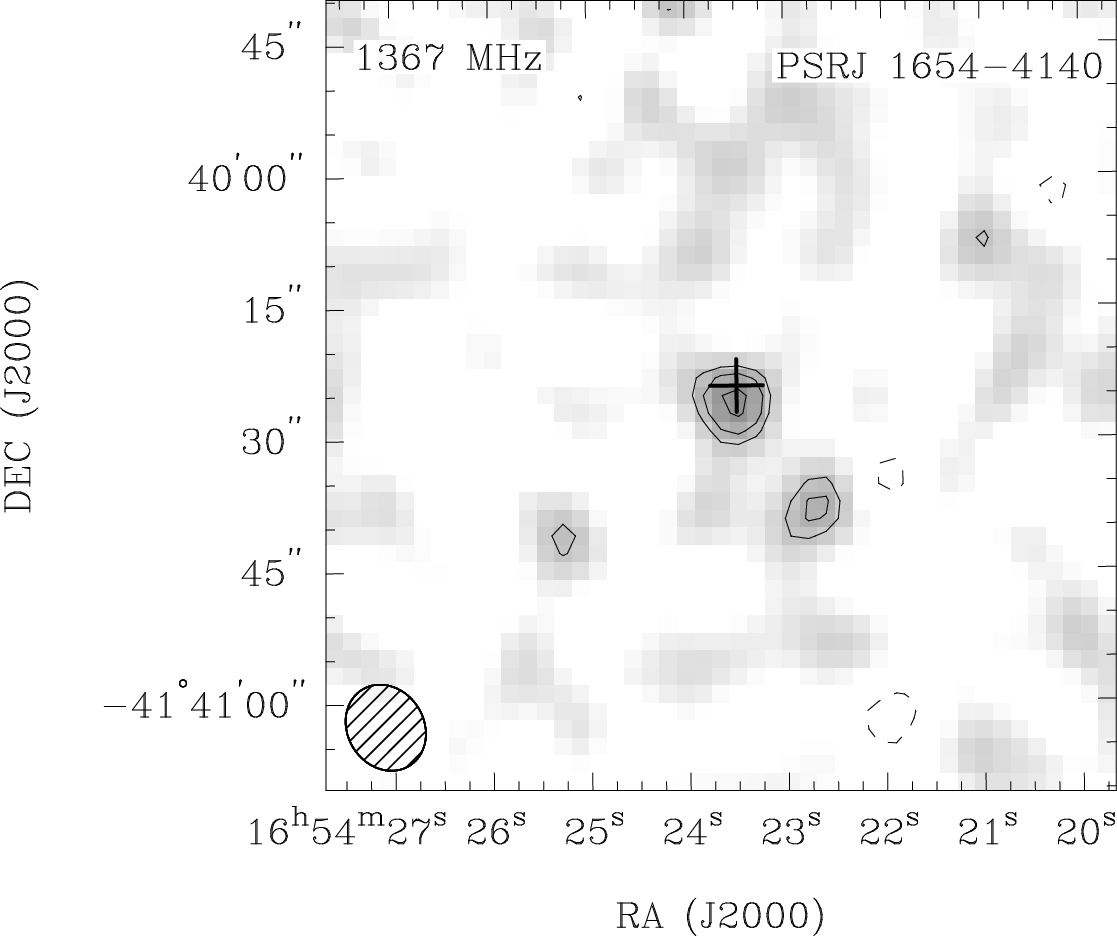} 
\end{tabular}
\begin{tabular}{ccc}
\includegraphics[width=0.32\textwidth]{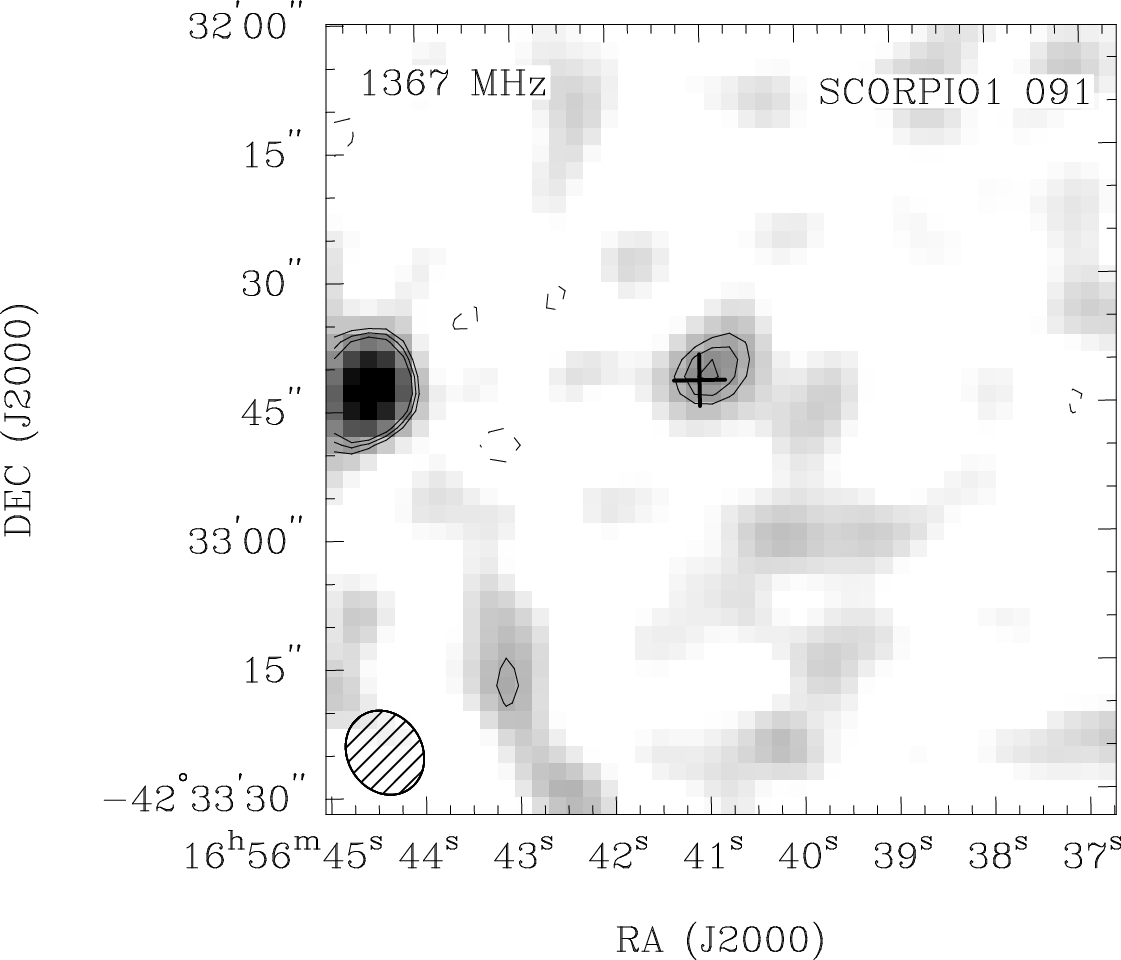} &
\includegraphics[width=0.32\textwidth]{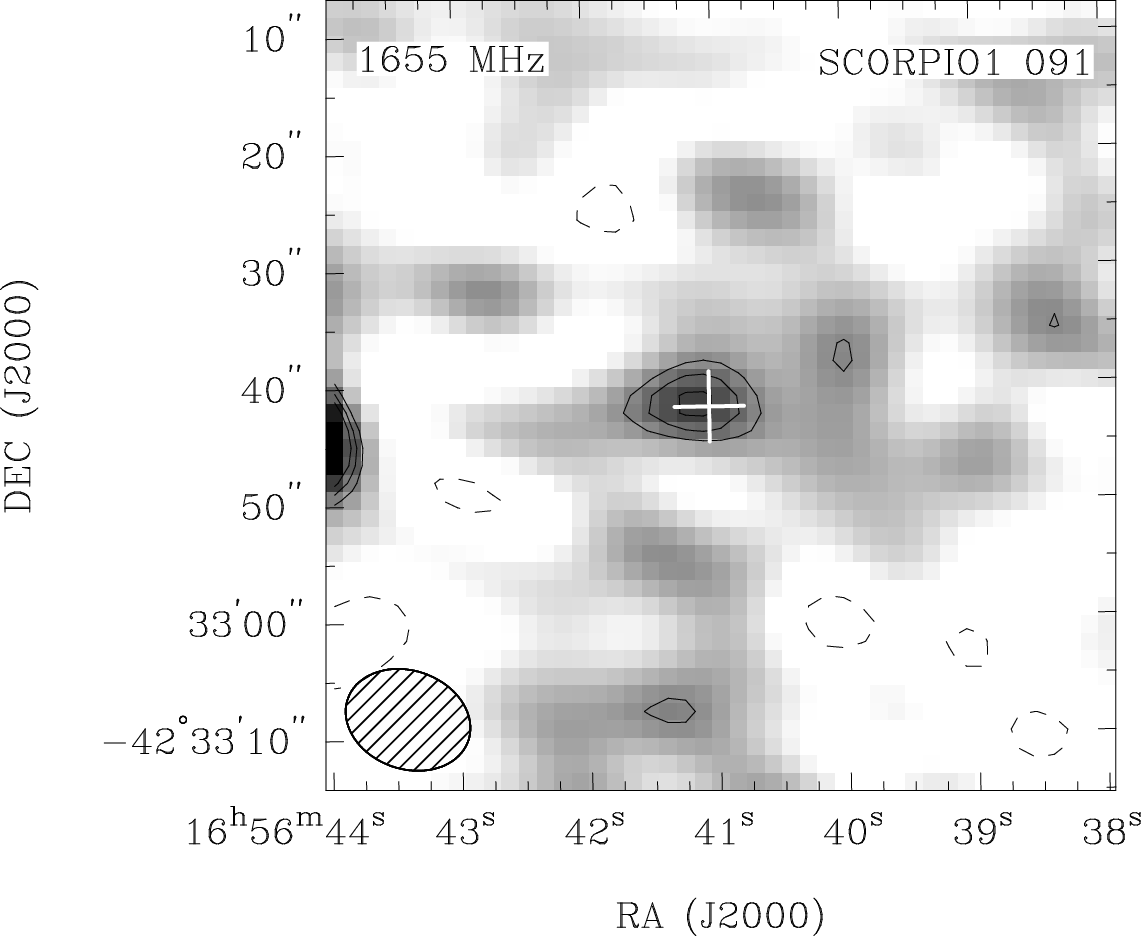} 
\end{tabular}
\caption{Idem Fig.~\ref{fig:figure1-table6}. First row contour levels: --0.5, 0.5, 0.8, 1.2, 1.4  mJy~beam$^{-1}$ (left panel); --0.35, 0.45, 0.7, 0.9 mJy~beam$^{-1}$ (middle panel);    --0.5, 0.7, 2, 5, 10  mJy~beam$^{-1}$ (right panel). Second row contour levels: --0.3, 0.3, 1, 2, 4.5  mJy~beam$^{-1}$ (left panel); --1.2, 1.2, 1.6, 1.9 mJy~beam$^{-1}$ (middle panel); --0.45, 0.45, 0.6, 0.82  mJy~beam$^{-1}$ (right panel). Third row contour levels: --0.6, 0.6, 0.75, 0.9  mJy~beam$^{-1}$ (left panel); --0.4, 0.4, 0.55, 0.7~mJy~beam$^{-1}$ (right panel).}
\label{fig:figure2-table6}
\end{figure*}

\begin{figure*}[h]
\centering
\setlength{\tabcolsep}{2pt}
\begin{tabular}{cccc}
\includegraphics[width=0.24\textwidth]{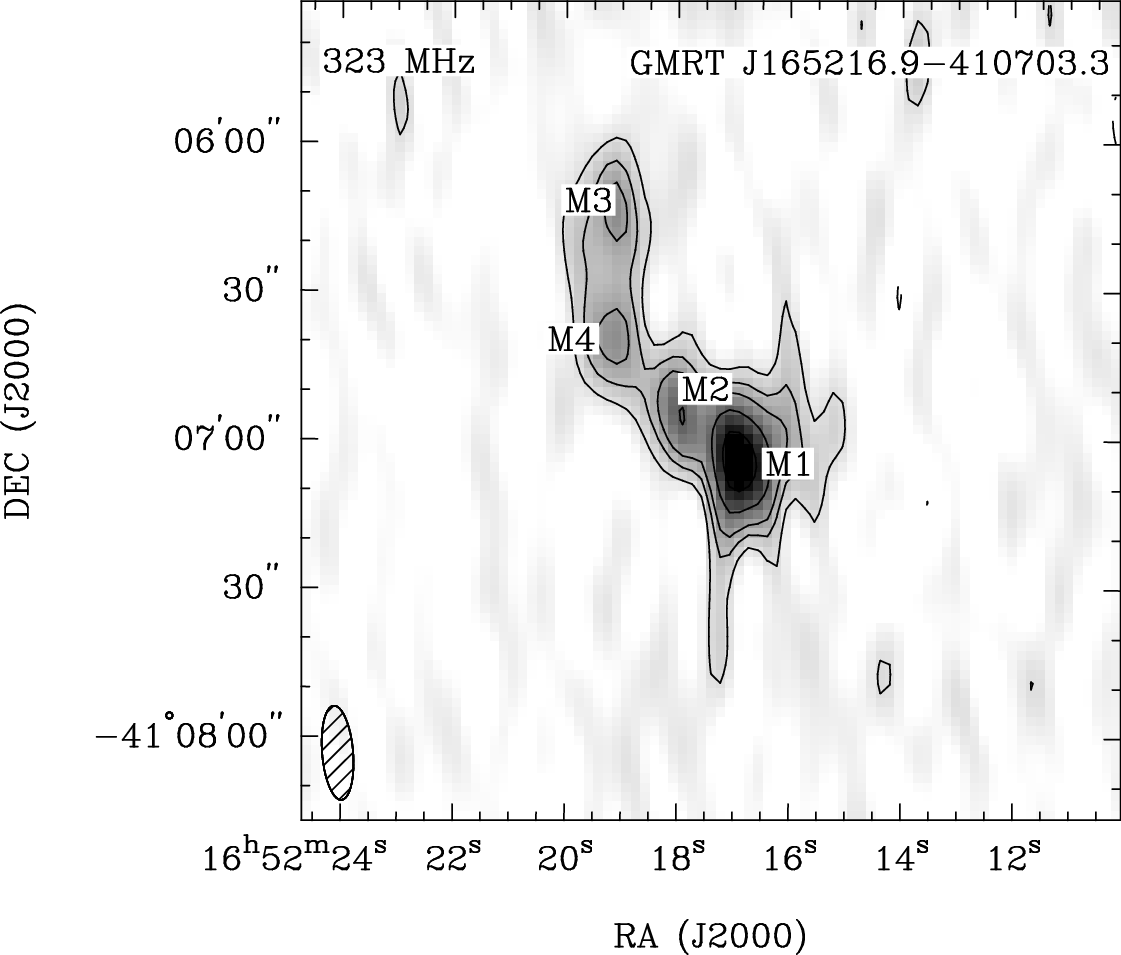} &
\includegraphics[width=0.24\textwidth]{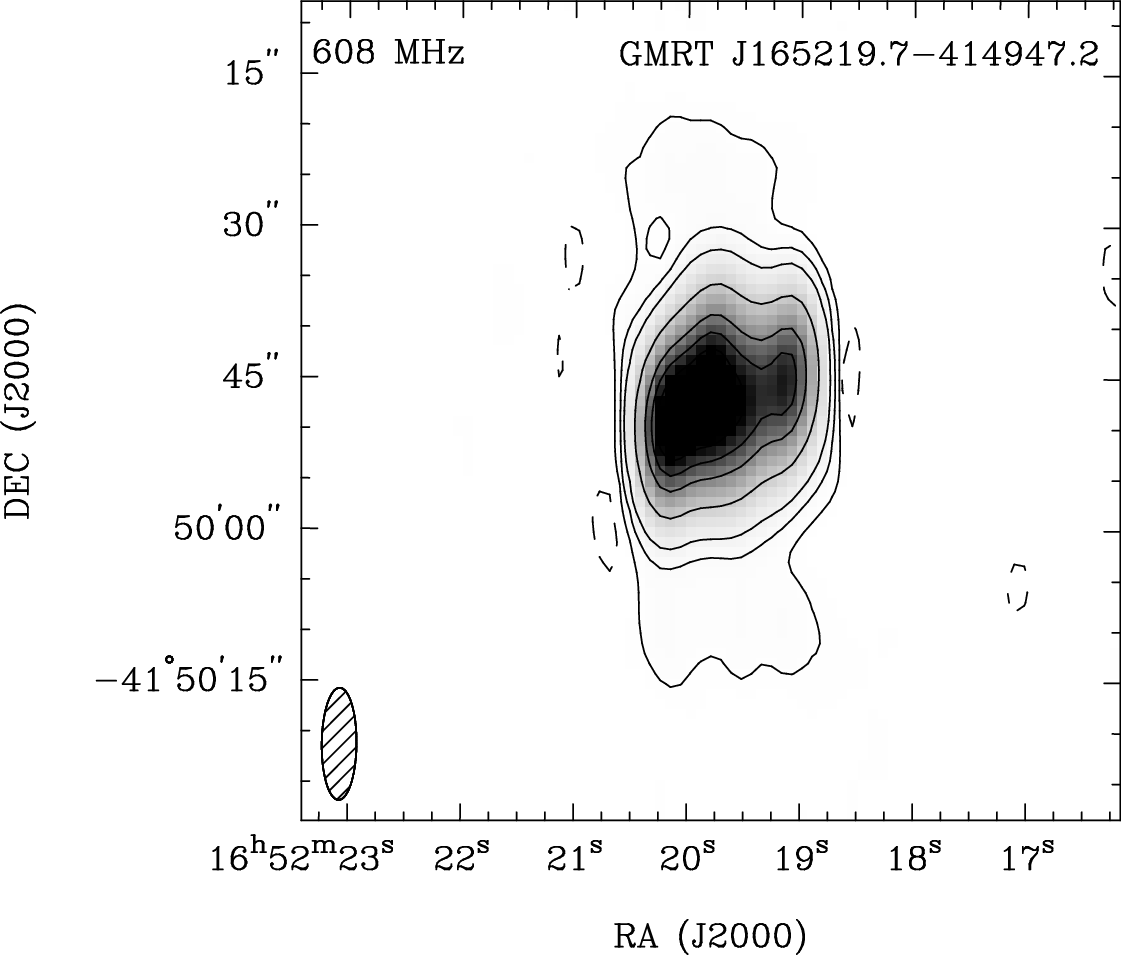} &
\includegraphics[width=0.24\textwidth]{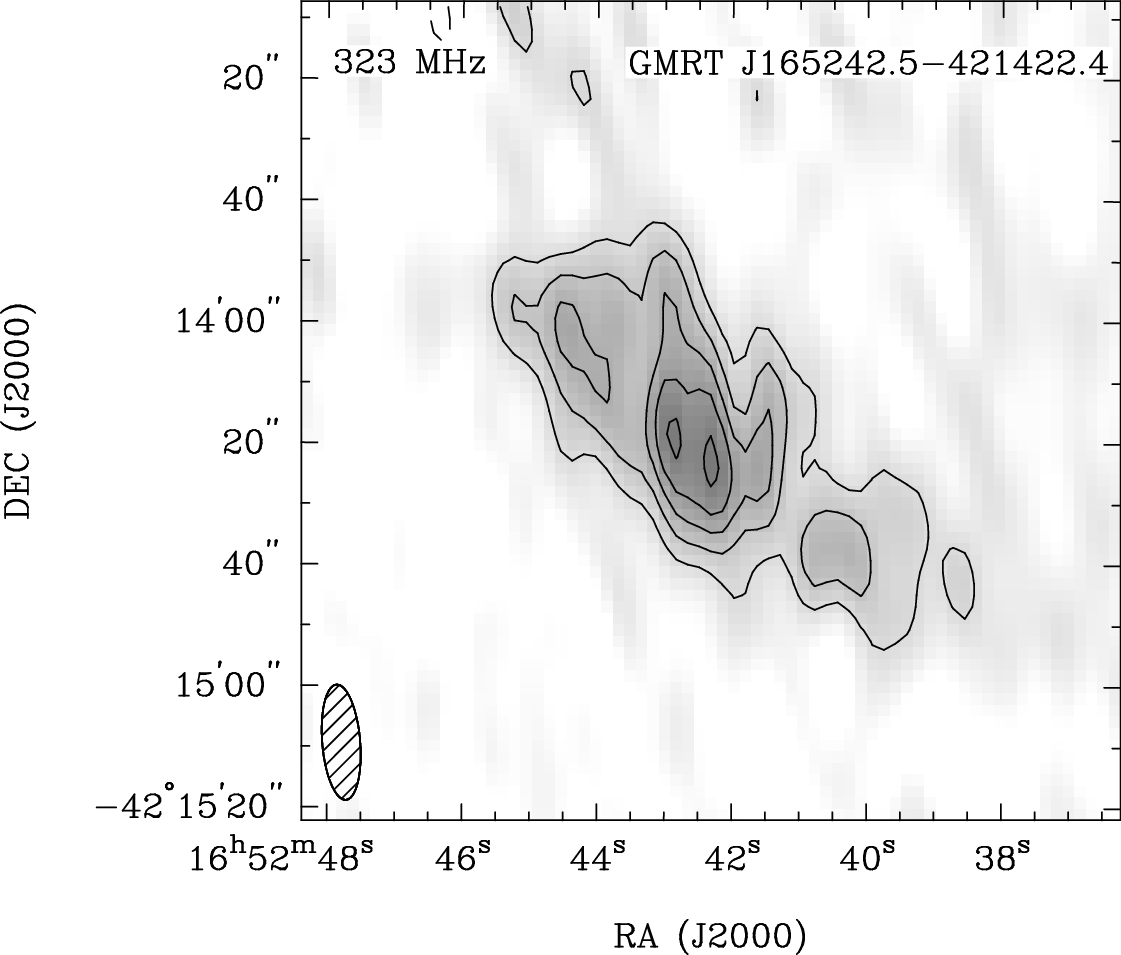} &
\includegraphics[width=0.24\textwidth]{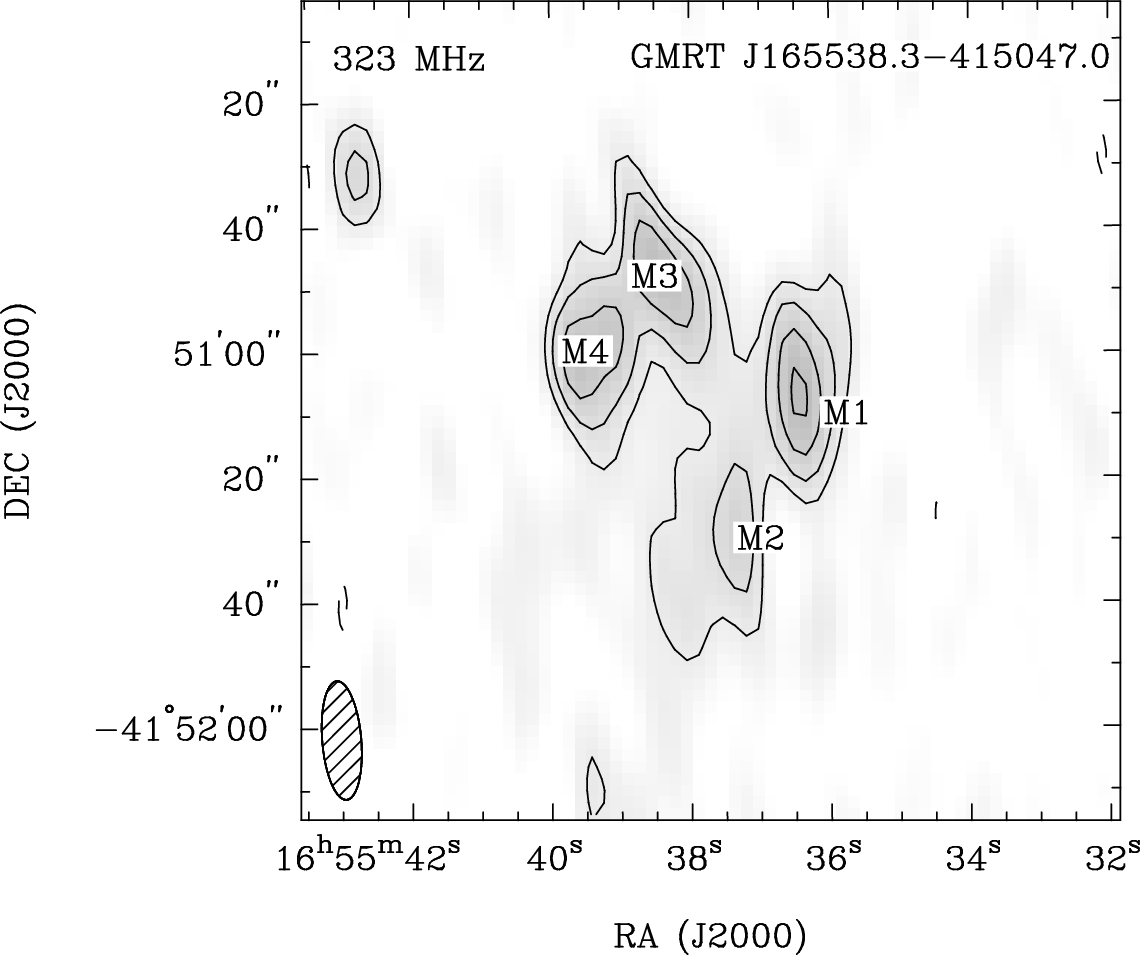} 
\end{tabular}
\caption{Radio emission of the composite sources of the catalogue.  The source name is in the top right corner, the observing band in the top left corner and the synthesised beam in the bottom left corner. From left to right, contour levels: 
--1, 1, 2, 3, 5, 7.5~mJy~beam$^{-1}$ (first panel);
--0.5, 0.5, 2, 5, 20, 50, 75, 100~mJy~beam$^{-1}$ (second panel); 
--1.1, 1.1, 1.8, 2.5, 3.2, 4~mJy~beam$^{-1}$ (third panel);
--0.6, 0.6, 1, 1.5, 2, 2.5~mJy~beam$^{-1}$ (fourth panel). The M$i$ mark the maxima (see text).}
\label{figure-composites}
\end{figure*}

Figure~\ref{fig:figure1-table6} and Fig~\ref{fig:figure2-table6} show the radio continuum emission of the objects detected in Table~\ref{tab:starsandplsrs}. Figure~\ref{figure-composites} displays the radio emission of the Band-3 and Band-4 composite sources.

%___________________________________________
%         Massive stars and pulsars
%--------------------------------------------
\begin{table*}[t!]
\tiny{
\caption{WR and early-type stars in the observed field.}
\label{table:earlytypestars}  
\centering        
\begin{tabular}{l l r r | l l r r}      
\hline\hline               
Name & SIMBAD & Spectral & rms$_{\rm 1655MHz}$ &  Name & SIMBAD & Spectral & rms$_{\rm 1655MHz}$ \\   
     & type    & type  & [mJy\,beam$^{-1}$] &  & type    & type  & [mJy\,beam$^{-1}$]\\
\hline       
NGC 6231 126   &   *  &   B1V C   & 0.20 & HD 151911   &   *  & B2II/III   & 0.21 \\
HD 326306      &   *  &   B0      & 0.16 & HD 326364   &   *  &  B1IV+     & 0.17 \\
HD 326176      &   *  &   B0      & 0.20 & LS 3772     &   *  &  OB+       & 0.19 \\
HD 326286      &   *  &   B0      & 0.20 & HD 152292   &   *  &  B2II/III  & 0.18 \\
UCAC4 239-107460&  *  &   OB      & 0.19 & HD 152268   &   *  &  B1/2Ib/II & 0.20 \\
CD-41 11027    &  **  &   O9.5V   & 0.19 & HD 152314   &  **  &  O9IV      & 0.18 \\
CD-41 11062    &  **  &   B2V     & 0.20 & HD 326296   &  **  &  B2        & 0.15 \\
V* V945 Sco    &  bC* &   B1V     & 0.20 & V* V946 Sco &  bC* &  B2IV-V    & 0.21 \\
V* V1032 Sco   &  bC* &   B2V     & 0.16 & V* V964 Sco &  bC* &  B0.5V     & 0.24 \\
V* V947 Sco    &  bC* &   B1V     & 0.20 & V* V920 Sco &  bC* &  B1V       & 0.17 \\
HD 152060      &  bC* &   B2Ve    & 0.20 & NGC 6231 314&  Be* &  Be        & 0.23 \\
HD 326327      &  Be* &   B1.5Ve  & 0.19 & NGC 6231 24 &  Be* &  Be        & 0.15 \\
WRAY 15-1560   &  Be* &   Be      & 0.18 & Cl*NGC 6231 SBL 135& Be* &  Be  & 0.19 \\ 
HD 152096      &  EB* &   B2Ib/II & 0.17 & HD 152686   &  EB* &  B1/2Ib &\dag\dag \\
HD 326324      &  Em* &   B0      & 0.25 & WRAY 15-1565&  Em* &  OB-e     & 0.20 \\
CD-41 7736     &  Pu* &   B1Vn    & 0.18 & HD 152249   &  s*b &  OC9Iab   & 0.19 \\
HD 152234      &  s*b &   B0.5Ia  & 0.17 & HD 152235   &  s*b &  B0.5Ia   & 0.22 \\
HD 152003      &  s*b &O9.7IabNwk & 0.18 & HD 152424   &  s*b &  OC9.2Ia  & 0.21 \\
*zet01 Sco     &  s*b &  B1.5Ia+  & 0.33 & HD 151804   &  s*b &  O8Iaf    & 0.18 \\
HD 152219      &  SB* &O9.5III(n) & 0.22 & HD 152200   &  SB* &  O9.7IV(n)& 0.20 \\
CD-41 11030    &  SB* &  B1V      & 0.21 & CD-41 11032 &  SB* &  B0.5V    & 0.16 \\
CD-41 11037    &  SB* &  O9IV     & 0.21 & CPD-41 7727 &  SB* &  B1V      & 0.21 \\
HD 152233      &  SB* &  O6II(f)  & 0.18 & HD 326331   &  SB* & O8IVn((f))& 0.18 \\
CPD-41 7722    &  SB* &  B1V      & 0.18 & HD 152147   &  SB* &  O9.7IbNwk& 0.27 \\
V* V1293 Sco   &  SB* &  B1.5:V   & 0.18 & HD 152247   &  SB* &  O9.2III  & 0.17 \\
V* V1295 Sco   &  SB* & B1/2Ib/II & 0.15 & HD 151515   &  SB* &  O7II(f)  & 0.20 \\
V* V1290 Sco   &  SB* &  B0III    & 0.16 & HD 152246   &  SB* &  O9IV  & \dag\dag\\
HD 152270      &  WR* &  WC7+O5-8 &\dag\dag&HD 151932  &  WR* &  WN7h  &\dag\dag \\
HD 152408      &  WR* &  WN9ha    & 0.20 & VVV NV017   &  Nova? &  ---    & \dag\dag\\
\hline            
\end{tabular}
\tablefoot{\dag\dag: see Table\,\ref{tab:starsandplsrs}. The listed objects were built from the SIMBAD database, supplemented with the GOSC Catalog \citep{goscatalog} and the consultation of the Galactic Wolf-Rayet Catalogue. Column two reports the object type exactly as it is provided in the SIMBAD database (see text). Column four presents the rms measured at the stellar position in the 1655-MHz band image for the non-detections.  }
}
\end{table*}

% ------------------------
% Related sources
%---------------------------
\begin{table*}[h!]
%\tiny{
\caption{Related entries in each of the two catalogue tables of GMRT sources in the Sco OB1 field.}
\label{tab:related-sources} 
\centering 
\begin{tabular}{l l l | l l l }    
%\begin{tabular}{l l l }     
\hline\hline
Central band & Source ID & Related source(s) ID & Central band & Source ID & Related source(s) ID\\  
             & [GMRT +]  & [GMRT +]  &     & [GMRT +]  & [GMRT +]  \\
\hline
323~MHz  & J165658.1--421000.8 & J165659.8--420844.7 & 323~MHz  & J165659.8--420844.7 & J165658.1--421000.8 \\
323~MHz  & J165642.4--422148.7 & J165637.6--422139.7 & 323~MHz  & J165607.1--410757.9 & J165607.9--410759.8 \\
323~MHz  & J165540.6--413838.7 & J165539.8--413827.2 & 323~MHz  & J165432.8--413220.2 & J165432.9--413247.6 \\
323~MHz  & J165323.7--424533.6 & J165325.0--424529.4 & 323~MHz  & J165321.6--420429.1 & J165320.5--420406.6 \\
323~MHz  & J165251.9--415015.7 & J165249.5--414949.2 &  323~MHz  & J165122.3--423859.5 & J165119.3--423850.3\\
323~MHz   &  J165251.9--415015.7 & J165120.3-423853.0 &  323~MHz   & J165116.2--413535.5 & J165115.4--412028.0 \\
&&& 323~MHz  & J165116.0--412047.6 & J165115.4--412028.0 \\
323~MHz & J165047.5--415701.6 &J165050.2--415752.4 & 323~MHz  & J165037.2--421250.6 & J165037.2--421145.1 \\
\hline
608~MHz  & J165451.7--420533.8 & J165450.5--420557.2 & 608~MHz  & J165339.5--421704.7 & J165340.8--421705.5 \\
608~MHz  & J165321.8--420429.3 & J165320.7--420408.9 & 608~MHz  & J165311.1--415924.7 & J165311.7--415946.1 \\
608~MHz  & J165252.0--415016.3 & J165249.5--414948.5 & 608~MHz  & J165245.4--421114.6 & J165245.9--421147.2 \\
608~MHz  & J165218.9--421133.0 & J165218.1--421123.6 & & &\\
\hline                                  
\end{tabular}
%}
\end{table*}
 
%___________________________________________________
%       Detected sources at GMRT Bands 3 and 4 
%----------------------------------------------------

\begin{table*}[h!]
%\tiny{
\caption{Sources detected in Band~3 with correlation with Band-4 sources, and spectral index information, derived from images with equal synthesised beam.}
\label{table:spectralindices}  
\centering        
\begin{tabular}{l r r | l r r}     
\hline\hline               
Band-3 ID & $S_{\rm 607.79MHz}$ & $\alpha$ & Band-3 ID & $S_{\rm 607.79MHz}$ & $\alpha$ \\   
          & [mJy]               &          &           & [mJy]               &          \\  
\hline
GMRT J165143.6--414852.5 & 15.03$\pm$0.57  & $-$0.53$\pm$0.07 & GMRT J165339.7--415248.9 & 1.98$\pm$0.23   & $-$1.18$\pm$0.23 \\
GMRT J165153.1--415508.1 & 3.11$\pm$0.44   & $-$0.04$\pm$0.31 & GMRT J165339.7--421705.4 & 384.84$\pm$1.90 & $-$0.33$\pm$0.01 \\
GMRT J165154.8--415010.5 & 7.96$\pm$0.46   & $-$1.63$\pm$0.10 & GMRT J165339.9--414212.8 & 8.15$\pm$0.31   & $-$1.09$\pm$0.07 \\
GMRT J165155.2--413629.4 & 638.62$\pm$1.05 & $-$0.79$\pm$0.01 & GMRT J165341.6--415144.8 & 24.99$\pm$0.35  & $-$0.92$\pm$0.03 \\
GMRT J165159.3--421046.6 & 3.66$\pm$0.55   & $-$0.35$\pm$0.27 & GMRT J165342.2--413237.3 & 2.90$\pm$0.37   & $-$0.69$\pm$0.24 \\
GMRT J165210.7--413851.4 & 3.05$\pm$0.42   & $-$0.90$\pm$0.25 & GMRT J165344.3--414701.3 & 2.40$\pm$0.23   & $-$0.82$\pm$0.20 \\
GMRT J165214.0--420102.9 & 23.18$\pm$0.33  & $-$0.54$\pm$0.03 & GMRT J165346.7--413509.8 & 5.39$\pm$0.28   & $-$1.35$\pm$0.09 \\
GMRT J165218.5--421129.4 & 41.20$\pm$1.17  & $-$0.83$\pm$0.06 & GMRT J165353.8--413523.6 & 8.78$\pm$0.34   & $-$1.66$\pm$0.07 \\
GMRT J165219.7--414947.6 & 570.0$\pm$2.0 & $-$0.91$\pm$0.01 & GMRT J165355.2--414359.8 & 14.23$\pm$0.44  & $-$0.17$\pm$0.08 \\
GMRT J165220.1--420756.1 & 4.98$\pm$0.50   & $-$1.47$\pm$0.18 & GMRT J165356.4--412757.7 & 16.43$\pm$0.47  & $-$0.61$\pm$0.05 \\
GMRT J165221.6--420530.1 & 7.57$\pm$0.65   & 0.01$\pm$0.22    & GMRT J165356.4--415455.9 & 4.21$\pm$0.24   & $-$0.67$\pm$0.13 \\
GMRT J165231.6--420723.5 & 5.68$\pm$0.40   & $-$0.54$\pm$0.15 & GMRT J165357.4--421237.3 & 6.04$\pm$0.57   & $-$0.90$\pm$0.17 \\
GMRT J165235.3--415937.2 & 7.35$\pm$0.29   & $-$0.98$\pm$0.08 & GMRT J165359.4--422020.9 & 316.18$\pm$2.11 & $-$0.36$\pm$0.01 \\
GMRT J165242.3--415155.2 & 2.72$\pm$0.26   & $-$0.92$\pm$0.19 & GMRT J165406.0--415037.9 & 1.90$\pm$0.24   & $-$0.67$\pm$0.28 \\
GMRT J165245.2--413211.5 & 3.23$\pm$0.62   & $-$0.71$\pm$0.34 & GMRT J165423.3--414025.9 & 5.31$\pm$0.27   & $-$1.81$\pm$0.08 \\
GMRT J165245.4--421120.0 & 326.58$\pm$1.47 & $-$0.52$\pm$0.01 & GMRT J165425.6--414550.0 & 3.29$\pm$0.30   & $-$1.08$\pm$0.17 \\
GMRT J165247.3--415056.0 & 22.41$\pm$0.26  & $-$0.51$\pm$0.03 & GMRT J165426.9--415615.4 & 2.56$\pm$0.29   & $-$0.82$\pm$0.22 \\
GMRT J165249.5--414949.2 & 7.13$\pm$0.52   & $-$0.67$\pm$0.15 & GMRT J165427.5--414610.2 & 21.05$\pm$0.28  & $-$1.40$\pm$0.03 \\
GMRT J165251.9--415015.7 & 15.27$\pm$0.64  & $-$1.06$\pm$0.09 & GMRT J165429.6--414923.2 & 47.60$\pm$0.29  & $-$0.92$\pm$0.02 \\
GMRT J165253.4--414102.5 & 1.50$\pm$0.27   & $-$1.06$\pm$0.33 & GMRT J165435.2--420401.1 & 1.59$\pm$0.31   & $-$1.20$\pm$0.35 \\
GMRT J165254.7--415417.5 & 5.08$\pm$0.25   & $-$1.08$\pm$0.10 & GMRT J165439.5--414955.5 & 3.02$\pm$0.36   & $-$0.45$\pm$0.23 \\
GMRT J165257.1--414116.9 & 2.76$\pm$0.30   & 0.35$\pm$0.32    & GMRT J165446.6--420058.4 & 7.49$\pm$0.29   & 0.01$\pm$0.10    \\
GMRT J165259.9--420134.4 & 22.94$\pm$0.36  & $-$0.87$\pm$0.04 & GMRT J165450.9--420547.5 & 119.34$\pm$0.87 & $-$1.33$\pm$0.01 \\
GMRT J165300.5--420559.6 & 37.91$\pm$0.41  & $-$0.77$\pm$0.02 & GMRT J165454.3--414900.5 & 1.53$\pm$0.33   & $-$0.61$\pm$0.42 \\
GMRT J165308.7--420426.0 & 24.41$\pm$0.52  & $-$0.78$\pm$0.05 & GMRT J165506.3--413209.9 & 3.46$\pm$0.50   & $-$1.43$\pm$0.26 \\
GMRT J165309.9--413326.2 & 2.49$\pm$0.46   & $-$0.20$\pm$0.35 & GMRT J165506.3--415115.1 & 1.63$\pm$0.29   & $-$1.18$\pm$0.40 \\
GMRT J165311.0--415926.0 & 9.96$\pm$0.33   & $-$1.19$\pm$0.07 & GMRT J165510.2--413101.2 & 5.29$\pm$0.82   & $-$1.63$\pm$0.27 \\
GMRT J165320.5--420406.6 & 40.24$\pm$0.61  & $-$0.78$\pm$0.04 & GMRT J165510.8--414418.4 & 4.12$\pm$0.34   & $-$0.83$\pm$0.15 \\
GMRT J165321.6--420429.1 & 54.16$\pm$0.98  & $-$0.48$\pm$0.04 & GMRT J165520.2--421343.6 & 28.47$\pm$0.96  & $-$0.95$\pm$0.06 \\
GMRT J165325.7--420315.2 & 1259.66$\pm$0.77 & $-$0.74$\pm$0.00 & GMRT J165539.8--413827.2 & 4.05$\pm$0.50   & $-$0.72$\pm$0.21 \\
GMRT J165333.6--414502.3 & 3.60$\pm$0.25   & $-$1.24$\pm$0.13 & GMRT J165542.5--420534.4 & 5.51$\pm$0.77   & $-$0.01$\pm$0.25 \\
\hline                                  
\end{tabular}
%}
\end{table*}

\end{appendix}

\end{document}